\documentclass[journal,onecolumn]{IEEEtran}

\usepackage{cite}
\usepackage{amsmath,amssymb,amsfonts,amsthm,mathtools}
\usepackage{microtype}
\usepackage{url}
\usepackage{tikz}
\usetikzlibrary{arrows.meta,positioning}
\usepackage[hidelinks]{hyperref}
\allowdisplaybreaks[2]
\usepackage{color}

\newtheorem{theorem}{Theorem}
\newtheorem{proposition}{Proposition}
\newtheorem{lemma}{Lemma}

\newtheorem{define}{Definition}
\theoremstyle{remark}
\newtheorem{remark}{Remark}

\newcommand{\cX}{\mathcal X}
\newcommand{\cY}{\mathcal Y}
\newcommand{\cS}{\mathcal S}
\newcommand{\cT}{\mathcal T}
\newcommand{\E}{\mathbb E}

\newcommand{\ind}{\mathrel{\perp\!\!\!\perp}}
\newcommand{\WA}{\mathrm{WA}}
\newcommand{\BT}{\mathrm{BT}}

\newcommand{\AW}{A_{\WA}}
\newcommand{\BW}{B_{\WA}}
\newcommand{\AB}{A_{\BT}}
\newcommand{\BB}{B_{\BT}}

\newcommand{\Pold}{p^{\mathrm{old}}}
\newcommand{\Pnew}{p^{\mathrm{new}}}
\newcommand{\Iold}{I_{\mathrm{old}}}
\newcommand{\Inew}{I_{\mathrm{new}}}
\newcommand{\Hnew}{H_{\mathrm{new}}}
\newcommand{\Hold}{H_{\mathrm{old}}}

\begin{document}

\title{Rate Region of Two-Terminal Source Coding at Low Distortions}

\author{Jun Chen, Haoyu Sun, Yinfei Xu\thanks{The authors are ordered alphabetically.}\\[1.5ex]
  {\normalsize\itshape Dedicated to the memory of Toby Berger}
  \thanks{Jun Chen is with the Department of Electrical and Computer Engineering, McMaster University, Hamilton, ON L8S 4K1, Canada (e-mail: chenjun@mcmaster.ca).
		}
  \thanks{Haoyu Sun and Yinfei Xu are with the School of Information Science and Engineering, Southeast University, Nanjing 210096, China (e-mail: hysun@seu.edu.cn; yinfeixu@seu.edu.cn).
		}
        }

\maketitle

\begin{abstract}
We characterize the rate region of the two-terminal source coding
problem at low distortions for \emph{regular source--distortion
triples}, consisting of finite-alphabet memoryless source pairs
with full-support joint distributions and finite-valued,
nonnegative distortion measures on the respective source
alphabets that vanish precisely on the diagonal. We prove that
there exists a positive threshold, depending only on the source
distribution and the distortion measures, such that the
Berger--Tung inner bound and the Wagner--Anantharam outer bound
coincide whenever both nonnegative distortion constraints lie
below this threshold, thereby characterizing the operational
rate region. The converse compares the weighted sum-rate
optimizations associated with these two bounds. Through
perturbation and subgradient analysis, we show that the
relaxation of the auxiliary-variable constraints in the outer
bound does not improve the optimum at sufficiently small
distortions. This comparison holds uniformly over all normalized
nonnegative supporting weights, including the regime in which
one weight tends to zero and a distortion constraint may become
inactive.
\end{abstract}


\section{Introduction}
\label{sec:introduction}

Multiterminal source coding concerns the compression of correlated
sources observed at separate encoders and reconstructed at a common
decoder. Each encoder observes only its own source component,
whereas the decoder can exploit the statistical dependence among
the components. The objective is to characterize the compression
rates required to satisfy prescribed reconstruction distortion
constraints. In the lossless setting, the Slepian--Wolf theorem
characterizes the achievable rate region and shows that separate
encoding can attain the same minimum sum rate as joint
encoding~\cite{SW1973}. The lossy setting is substantially more
challenging because the descriptions must preserve information
useful for reconstructing multiple correlated source components,
subject to potentially different distortion requirements.

The Berger--Tung coding scheme~\cite{Berger1978,Tung1978} is a
fundamental approach to this problem. It combines local
quantization with random binning: each encoder selects a
quantization codeword and transmits its bin index, and the decoder
uses the correlation between the descriptions to recover the
codewords and form the reconstructions. The resulting inner bound
admits a single-letter characterization in terms of auxiliary
random variables and time-sharing. Determining when this bound
coincides with the operational rate region remains a central
question in multiterminal rate-distortion theory.

Several complete characterizations are available at lossless
boundaries or under additional structural assumptions. Beyond
the fully lossless setting, Berger and
Yeung~\cite{BergerYeung1989} characterized the two-terminal rate
region when one source must be reproduced losslessly and the
other is subject to a distortion constraint. This result describes
a boundary of the general two-distortion problem. The related
setting in which one source is available directly at the decoder
as side information is characterized by the Wyner--Ziv
theorem~\cite{WynerZiv1976}.

High-resolution analysis provides another important perspective.
For continuous sources and difference distortion measures
satisfying appropriate regularity conditions, Zamir and
Berger~\cite{ZamirBerger1999} established a multiterminal
Shannon lower bound that becomes asymptotically tight as the
distortions vanish. Their achievability argument uses lattice
quantization followed by Slepian--Wolf coding. Berger and
Zamir~\cite{BergerZamir1999} also studied a semi-continuous
version of the Berger--Yeung problem, in which one continuous
source is reconstructed at asymptotically high resolution while
the other source is subject to a general distortion constraint.

Quadratic Gaussian models admit several stronger characterizations.
Oohama~\cite{Oohama1997} solved the scalar Gaussian one-help-one
problem, in which only one source is subject to a reconstruction
constraint. In the indirect setting, the rate region of the scalar
quadratic Gaussian CEO problem was characterized by Prabhakaran
et al.~\cite{PrabhakaranTseRamchandran2004} and
Oohama~\cite{Oohama2005}. Building on these developments,
Wagner et al.~\cite{WagnerTavildarViswanath2008} characterized
the entire rate region of the scalar quadratic Gaussian
two-encoder problem and established the optimality of Gaussian
Berger--Tung test channels.

For Gaussian models with more terminals or vector observations,
exact results are available under suitable conditions. Wang
et al.~\cite{WangChenWu2010} derived sum-rate lower bounds and
sufficient conditions for their coincidence with the Berger--Tung
upper bound, including a low-distortion regime for every positive
definite source covariance matrix. Yang
et al.~\cite{YangZhangXiong2013} enlarged the known class of
sum-rate tight Gaussian problems through a new sufficient
condition. Wang and Chen~\cite{WangChen2013,WangChen2014}
subsequently established weighted-sum-rate converses for vector
Gaussian two-terminal and multiterminal problems, with matching
Berger--Tung bounds in high-resolution regimes and, for direct
source coding, in weak-dependence regimes under the conditions
specified in those works.

The distortion measure and the structure of the source observations
can also permit complete characterizations. Courtade and
Weissman~\cite{CourtadeWeissman2014} proved the optimality of
the Berger--Tung inner bound for the two-encoder problem under
logarithmic loss for arbitrary finite-alphabet memoryless sources,
and characterized the corresponding multiterminal CEO problem.
Their results exploit the entropy structure of logarithmic loss
and its probability-valued reconstructions. Other exact results
rely on conditional independence. Gel'fand and
Pinsker~\cite{GelfandPinsker1979} characterized the rate region
for lossless reconstruction of a remote source from separately
encoded observations that jointly determine the source and are
conditionally independent given it. Gastpar~\cite{Gastpar2004}
characterized the multiple-source Wyner--Ziv problem when the
sources are conditionally independent given the decoder side
information. Wagner and Anantharam~\cite{Wagner2008-1} also
established a matching sum-rate characterization for a binary
erasure CEO model.

Converse arguments are essential to these characterizations.
The classical Berger--Tung outer bound replaces the joint
factorization required by the inner bound with weaker Markov
constraints~\cite{Berger1978,Tung1978}. %Establishing tightness
%therefore requires showing that the additional freedom allowed
%by the converse does not improve the relevant rate objective.
Wagner and Anantharam~\cite{Wagner2008-1} introduced a stronger
general outer bound through auxiliary remote sources that render
the observations conditionally independent. Their construction
retains additional structure inherited from separate encoding,
subsumes the classical Berger--Tung outer bound, and is strictly
tighter in some examples. A complementary approach was developed
by Kang and Ulukus~\cite{KangUlukus2011}, whose spectral
data-processing inequality imposes necessary dependence
constraints on the encoder descriptions. For Gaussian models,
entropy power inequalities, estimation-theoretic arguments, and
extremal inequalities provide further tools for deriving and
evaluating converses~\cite{Oohama1997,Oohama2005,WangChenWu2010,
WangChen2013,WangChen2014}.

In this paper, we establish an exact low-distortion characterization
of the rate region for two-terminal coding of regular
source--distortion triples. The setting allows arbitrary
finite-alphabet memoryless source pairs with full-support joint
distributions and distortion measures satisfying the regularity
assumptions specified in the problem formulation.
Theorem~\ref{thm:main} shows that there exists a positive distortion
threshold, depending only on the source distribution and the
distortion measures, below which the Berger--Tung inner bound
and the Wagner--Anantharam outer bound coincide with the
operational rate region. The same threshold applies to all
nonnegative distortion pairs in this neighborhood, including
the zero-distortion boundaries.

The uniformity of this conclusion is essential. An asymptotically
vanishing gap does not imply exact equality at any positive
distortion. Similarly, matching the sum rate, or matching each
fixed weighted sum rate below a threshold that depends on the
weights, does not establish equality of the entire rate region
throughout a common distortion neighborhood. Our result provides
such a neighborhood without requiring an explicit evaluation of
the optimizing Berger--Tung test channels.

Our proof strategy is directly inspired by the Gaussian
multiterminal source coding arguments of Wang
et al.~\cite{WangChenWu2010} and Wang and
Chen~\cite{WangChen2013,WangChen2014}. These works relate the
optimization associated with Gaussian Berger--Tung coding to
convex semidefinite relaxations arising in the converse.
The Gaussian test channels impose specific relations among
error covariance matrices, whereas the converse permits
semidefinite inequalities. Tightness is established by
constructing optimality certificates showing that this
enlargement does not improve the objective at sufficiently
small distortions. The guiding principle is therefore to prove
exactness of the relaxation throughout a low-distortion
neighborhood.

We pursue the same principle in the finite-alphabet setting by
comparing the weighted rate-distortion optimizations associated
with the Berger--Tung inner bound and the Wagner--Anantharam
outer bound. The technical implementation is different.
The Gaussian arguments exploit covariance parametrizations,
semidefinite optimality conditions, and extremal inequalities.
Here, the comparison is carried out directly at the level of
auxiliary descriptions and their conditional distributions.
We construct suitable remote sources and use averaging and
perturbation arguments to relate the relaxed descriptions to
admissible Berger--Tung test channels. Subgradient analysis
provides supporting distortion penalties, and convex duality
connects these penalized comparisons to the constrained
rate region. These arguments serve as a variational counterpart
of the Gaussian optimality certificates.

A central difficulty is to make the comparison uniform as one
supporting weight tends to zero. This issue also arises in the
Gaussian approach: the high-resolution threshold for the direct
multiterminal supporting-hyperplane result
in~\cite{WangChen2014} can depend on the rate weights.
In the present problem, diminishing weights can cause a
distortion constraint to become inactive, so the proof must
accommodate degenerating distortion multipliers. We address
this difficulty by controlling the effects of auxiliary
refinement and averaging on both rate and distortion.
The analysis distinguishes information relevant to dependence
between the sources from information needed only for local
reconstruction. This distinction also allows different source
symbols to induce identical conditional distributions of the
other source. Together with the analysis for weights bounded
away from zero, these estimates yield a common low-distortion
threshold for all supporting directions.

The resulting theorem establishes exact agreement between the
Berger--Tung inner bound and the Wagner--Anantharam outer bound
throughout a fixed distortion neighborhood for every regular
source--distortion triple in the two-terminal finite-alphabet
setting. The threshold is established existentially, and no
particular source law or distortion measure is imposed beyond
the stated regularity assumptions.

\emph{Notation:}
Random variables and their realizations are denoted by uppercase and lowercase letters, respectively, and their alphabets by calligraphic letters. We write $X^n=(X_1,\ldots,X_n)$ and use $p_X$, $p_{XY}$, and $p_{Y|X}$ for marginal, joint, and conditional probability mass functions; subscripts are omitted when the variables are clear. Conditional distributions and conditional expectations
are considered only on conditioning events of positive
probability. Unless otherwise specified, summations
involving conditional quantities are restricted to
supported conditioning states. The notation $X\leftrightarrow S\leftrightarrow Y$ means that $X$ and $Y$ are conditionally independent given $S$. We write $P\{\cdot\}$ and $\mathbb E[\cdot]$ for probability and expectation, $H(\cdot)$ and $I(\cdot;\cdot|\cdot)$ for entropy and conditional mutual information, and $D(p\Vert q)$ for relative entropy. All logarithms are natural, so information quantities and rates are measured in nats. The conventions $0\log 0=0$ and $p\log(p/0)=+\infty$ for $p>0$ are used. The Euclidean and Frobenius norms are denoted by $\|\cdot\|_2$ and $\|\cdot\|_{\mathrm F}$, respectively. The symbol $\coloneqq$ denotes a definition. $\overline{A}$ denotes the closure of set $A$.

\section{Problem Formulation and Main Result}
\label{sec:problem-bounds}

\subsection{Source Model and Operational Rate Region}

Let $(X,Y)$ be a memoryless source pair taking values in finite
alphabets $\mathcal X$ and $\mathcal Y$, with a full-support
joint probability mass function:
\begin{equation}
 p_{XY}(x,y)>0,
 \qquad (x,y)\in\mathcal X\times\mathcal Y.
 \label{eq-full-support}
\end{equation}
We assume $|\mathcal X|\geq 2$ and $|\mathcal Y|\geq 2$,
since a singleton source alphabet reduces the problem to
point-to-point rate-distortion coding. The reconstruction
alphabets coincide with the corresponding source alphabets.
The single-letter distortion measures
$d_X:\mathcal X\times\mathcal X\to[0,\infty)$ and
$d_Y:\mathcal Y\times\mathcal Y\to[0,\infty)$ are finite-valued
and satisfy
\begin{equation}
\begin{aligned}
 d_X(x_1,x_2)=0
 &\iff x_1=x_2,
 \qquad x_1,x_2\in\mathcal X,\\
 d_Y(y_1,y_2)=0
 &\iff y_1=y_2,
 \qquad y_1,y_2\in\mathcal Y.
\end{aligned}
 \label{eq:distortion-diagonal}
\end{equation}
Throughout this paper, a triple $(p_{XY},d_X,d_Y)$ satisfying
these support and distortion conditions is called a
\emph{regular source--distortion triple}. These regularity conditions are inspired by analogous
assumptions used in high-resolution rate--distortion analyses
based on probabilistic graphical
models~\cite{ChenEtezadiKhisti2017,CaiChenKhisti2026}.

\begin{figure}[t]
\centering
\includegraphics[width=.4\linewidth]{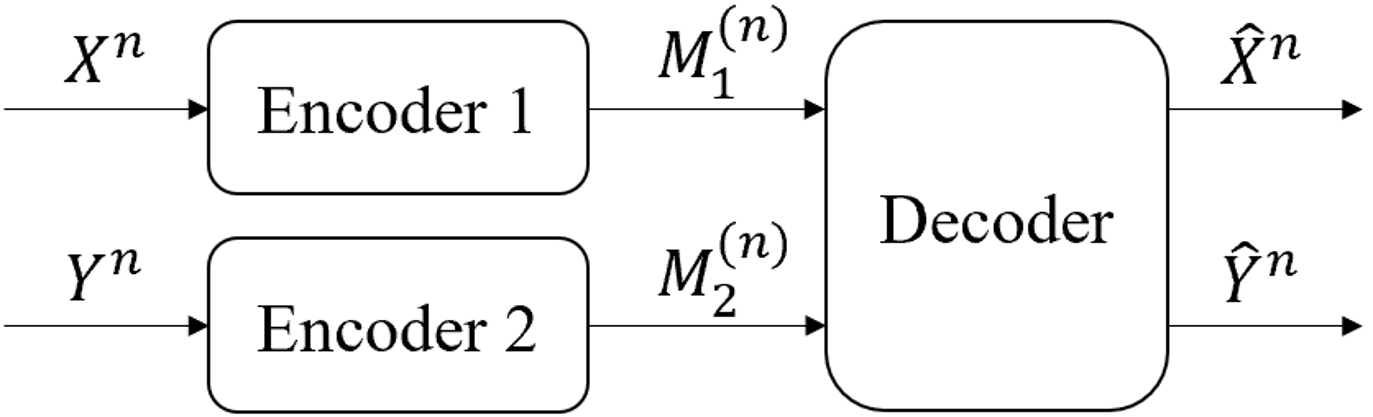}
\caption{Two-terminal source coding problem.}
\label{twoterminal}
\end{figure}

Let $\{(X_i,Y_i)\}_{i\in\mathbb Z^+}$ be independent copies
of $(X,Y)$, and write $X^n=(X_1,\ldots,X_n)$ and
$Y^n=(Y_1,\ldots,Y_n)$. As shown in Fig.~\ref{twoterminal},
encoders~1 and~2 separately encode their respective observation
blocks into indices sent over noiseless links to a common decoder.
A blocklength-$n$ code consists of two encoding functions
\begin{equation}
\begin{aligned}
 \varphi_1^{(n)}&:\mathcal X^n\to\mathcal M_1^{(n)},\\
 \varphi_2^{(n)}&:\mathcal Y^n\to\mathcal M_2^{(n)},
\end{aligned}
 \label{eq:operational-encoders}
\end{equation}
where $\mathcal M_1^{(n)}$ and $\mathcal M_2^{(n)}$ are finite
index sets, and a decoding function
\begin{equation}
 \psi^{(n)}:
 \mathcal M_1^{(n)}\times\mathcal M_2^{(n)}
 \to\mathcal X^n\times\mathcal Y^n.
 \label{eq:operational-decoder}
\end{equation}
The encoder outputs and reconstruction blocks are
\begin{equation}
\begin{aligned}
 M_1&=\varphi_1^{(n)}(X^n),\qquad
 M_2=\varphi_2^{(n)}(Y^n),\\
 (\hat X^n,\hat Y^n)&=\psi^{(n)}(M_1,M_2).
\end{aligned}
 \label{eq:operational-reconstructions}
\end{equation}

\begin{define}
A nonnegative rate-distortion tuple $(R_1,R_2,D_X,D_Y)$ is
\emph{strictly achievable} if, for some positive integer $n$,
there exists a blocklength-$n$ code satisfying
\begin{equation}
 \frac{1}{n}\log|\mathcal M_i^{(n)}|\leq R_i,
 \qquad i=1,2,
 \label{eq:operational-rate-constraints}
\end{equation}
and
\begin{equation}
\begin{aligned}
 \frac{1}{n}\sum_{i=1}^n
 \mathbb E[d_X(X_i,\hat X_i)]&\leq D_X,\\
 \frac{1}{n}\sum_{i=1}^n
 \mathbb E[d_Y(Y_i,\hat Y_i)]&\leq D_Y.
\end{aligned}
 \label{eq:operational-distortion-constraints}
\end{equation}
Let $\mathcal{RD}$ denote the set of strictly achievable tuples
and $\overline{\mathcal{RD}}$ its closure. For prescribed
distortion constraints $(D_X,D_Y)$, the operational rate region is
\begin{equation}
 \mathcal R(D_X,D_Y)
 \coloneqq
 \bigl\{(R_1,R_2):
 (R_1,R_2,D_X,D_Y)\in\overline{\mathcal{RD}}\bigr\}.
 \label{eq:operational-rate-region}
\end{equation}
\end{define}

For later use, define the minimum and maximum off-diagonal
distortions by
\begin{equation}
\begin{aligned}
 d_{X,-}&\coloneqq\min_{x_1\ne x_2}d_X(x_1,x_2),
 &d_{Y,-}&\coloneqq\min_{y_1\ne y_2}d_Y(y_1,y_2),\\
 d_{X,+}&\coloneqq\max_{x_1\ne x_2}d_X(x_1,x_2),
 &d_{Y,+}&\coloneqq\max_{y_1\ne y_2}d_Y(y_1,y_2).
\end{aligned}
 \label{eq:distortion-extrema}
\end{equation}
Regularity ensures that
\begin{equation}
 0<d_{X,-}\leq d_{X,+}<\infty,
 \qquad
 0<d_{Y,-}\leq d_{Y,+}<\infty.
 \label{eq:distortion-extrema-positive}
\end{equation}

\subsection{Berger--Tung Inner Bound}

The Berger--Tung coding scheme combines separate quantization
with binning and yields the following single-letter achievable
rate-distortion region~\cite{Berger1978,Tung1978}.

\begin{define}\label{def:bt-bound}
Let $\Gamma_{\mathrm{BT}}$ be the collection of tuples
$\gamma=(U,V,Q,\hat x,\hat y)$, where $U$, $V$, and $Q$ are
finite-alphabet auxiliary random variables with joint law
\begin{equation}
 p_{XYUVQ}(x,y,u,v,q)
 =p_{XY}(x,y)p_Q(q)p_{U|XQ}(u\mid x,q)p_{V|YQ}(v\mid y,q),
 \label{eq:bt-factorization}
\end{equation}
and
\begin{equation}
\begin{aligned}
 \hat x&:\mathcal U\times\mathcal V\times\mathcal Q\to\mathcal X,\\
 \hat y&:\mathcal U\times\mathcal V\times\mathcal Q\to\mathcal Y
\end{aligned}
 \label{eq:bt-reconstruction-functions}
\end{equation}
are deterministic reconstruction functions.

For each
$\gamma\in\Gamma_{\mathrm{BT}}$, let
$\mathcal{RD}_{\mathrm{BT}}(\gamma)$ be the set of nonnegative
tuples $(R_1,R_2,D_X,D_Y)$ satisfying
\begin{equation}
\begin{aligned}
 R_1&\geq I(X;U\mid V,Q),\\
 R_2&\geq I(Y;V\mid U,Q),\\
 R_1+R_2&\geq I(X,Y;U,V\mid Q),
\end{aligned}
 \label{eq:bt-rate-constraints}
\end{equation}
and
\begin{equation}
\begin{aligned}
 \mathbb E[d_X(X,\hat x(U,V,Q))]&\leq D_X,\\
 \mathbb E[d_Y(Y,\hat y(U,V,Q))]&\leq D_Y.
\end{aligned}
 \label{eq:bt-distortion-constraints}
\end{equation}
Define
\begin{equation}
 \mathcal{RD}_{\mathrm{BT}}
 \coloneqq
 \bigcup_{\gamma\in\Gamma_{\mathrm{BT}}}
 \mathcal{RD}_{\mathrm{BT}}(\gamma)
 \label{eq:bt-rd-region}
\end{equation}
and
\begin{equation}
 \mathcal R_{\mathrm{BT}}(D_X,D_Y)
 \coloneqq
 \bigl\{(R_1,R_2):
 (R_1,R_2,D_X,D_Y)\in
 \overline{\mathcal{RD}}_{\mathrm{BT}}\bigr\}.
 \label{eq:bt-rate-region}
\end{equation}
\end{define}

The variable $Q$ permits time-sharing among pairs of local test
channels. The reconstruction functions may use both descriptions
and the time-sharing variable.

\begin{remark}\label{rem:bt-cardinality}
For finite source and reconstruction alphabets and finite-valued
distortion measures, $\mathcal{RD}_{\mathrm{BT}}$ is unchanged
if the auxiliary alphabets are restricted to satisfy
\begin{equation}
 |\mathcal U|\leq|\mathcal X|+4,\qquad
 |\mathcal V|\leq|\mathcal Y|+4,\qquad
 |\mathcal Q|\leq 6.
 \label{eq:bt-cardinality}
\end{equation}
Under~\eqref{eq:bt-cardinality}, the channel parameters range
over a compact set, and only finitely many reconstruction
functions are possible. Continuity of the mutual information
and distortion quantities therefore implies that
$\overline{\mathcal{RD}}_{\mathrm{BT}}
=\mathcal{RD}_{\mathrm{BT}}$. Thus, the closure in the
definition is retained for convenience but is not needed.
\end{remark}

\begin{proposition}[Berger--Tung inner bound]\label{th-BT}
For every nonnegative distortion pair $(D_X,D_Y)$,
\begin{equation}
 \mathcal R_{\mathrm{BT}}(D_X,D_Y)
 \subseteq\mathcal R(D_X,D_Y).
 \label{eq:bt-inclusion}
\end{equation}
\end{proposition}

\subsection{Wagner--Anantharam Outer Bound}

Wagner and Anantharam~\cite{Wagner2008-1} derived a single-letter
outer bound for multiterminal source coding using a remote
source that renders the observations conditionally independent.
We use the following specialization to the two-terminal problem.

\begin{define}\label{def:wa-bound}
Let $\chi$ denote the collection of finite-alphabet remote-source
augmentations $S$ with joint laws $p_{SXY}$ whose $(X,Y)$
marginal is $p_{XY}$ and for which $X$ and $Y$ are conditionally
independent given $S$. For each fixed $S\in\chi$, let
$\Gamma_{\mathrm{WA}}$ be the collection of tuples
$\gamma=(W,U,V,Q,\hat x,\hat y)$, where the auxiliary random
variables are finite-valued and have joint law
\begin{equation}
\begin{aligned}
 &p_{SXYWUVQ}(s,x,y,w,u,v,q)\\
 &\qquad=p_{SXY}(s,x,y)p_{WQ}(w,q)
 p_{U|XWQ}(u\mid x,w,q)p_{V|YWQ}(v\mid y,w,q),
\end{aligned}
 \label{eq:wa-factorization}
\end{equation}
and $\hat x$ and $\hat y$ are deterministic functions with the
domains and codomains in~\eqref{eq:bt-reconstruction-functions}.
The dependence of $\Gamma_{\mathrm{WA}}$ on the fixed
augmentation $S$ is suppressed in the notation, because we only consider the Markov coupling as mentioned in \cite{Wagner2008-1} and the same family of auxiliary tuples is coupled to each $S$.

For each such tuple, let $\mathcal{RD}_{\mathrm{WA}}(S,\gamma)$
be the set of nonnegative tuples $(R_1,R_2,D_X,D_Y)$ satisfying
\begin{equation}
\begin{aligned}
 R_1&\geq I(S;U\mid V,Q)+I(X;U\mid S,W,Q),\\
 R_2&\geq I(S;V\mid U,Q)+I(Y;V\mid S,W,Q),\\
 R_1+R_2&\geq I(S;U,V\mid Q)
 +I(X;U\mid S,W,Q)+I(Y;V\mid S,W,Q),
\end{aligned}
 \label{eq:wa-rate-constraints}
\end{equation}
and the distortion constraints in~\eqref{eq:bt-distortion-constraints},
evaluated under~\eqref{eq:wa-factorization}. Define
\begin{equation}
 \mathcal{RD}_{\mathrm{WA}}(S)
 \coloneqq
 \bigcup_{\gamma\in\Gamma_{\mathrm{WA}}}
 \mathcal{RD}_{\mathrm{WA}}(S,\gamma),
 \label{eq:wa-fixed-augmentation}
\end{equation}
\begin{equation}
 \mathcal{RD}_{\mathrm{WA}}
 \coloneqq
 \bigcap_{S\in\chi}\mathcal{RD}_{\mathrm{WA}}(S),
 \label{eq:wa-rd-region}
\end{equation}
and
\begin{equation}
 \mathcal R_{\mathrm{WA}}(D_X,D_Y)
 \coloneqq
 \bigl\{(R_1,R_2):
 (R_1,R_2,D_X,D_Y)\in
 \overline{\mathcal{RD}}_{\mathrm{WA}}\bigr\}.
 \label{eq:wa-rate-region}
\end{equation}
\end{define}

The variable $W$ permits dependence between the local description
channels after it is averaged out. Unlike $Q$, it is not an
argument of the reconstruction functions. Moreover, the
auxiliary tuple in~\eqref{eq:wa-fixed-augmentation} may depend
on the chosen augmentation $S$; the intersection
in~\eqref{eq:wa-rd-region} requires the rate-distortion tuple to
satisfy the bound for every such augmentation.

\begin{proposition}[Wagner--Anantharam outer bound]\label{th-WA}
For every nonnegative distortion pair $(D_X,D_Y)$,
\begin{equation}
 \mathcal R(D_X,D_Y)
 \subseteq\mathcal R_{\mathrm{WA}}(D_X,D_Y).
 \label{eq:wa-inclusion}
\end{equation}
\end{proposition}

\subsection{Main Result}
\label{sec:main-result}

Our main result shows that the two single-letter bounds coincide
throughout a neighborhood of zero distortion and therefore
characterize the entire operational rate region in this
neighborhood. A single positive distortion threshold applies
uniformly to all supporting directions, including directions
in which one rate has zero weight, and the conclusion includes
the zero-distortion boundaries. The proof is given in
Section~\ref{sec:converse}.

\begin{theorem}\label{thm:main}
For every regular source--distortion triple $(p_{XY},d_X,d_Y)$,
there exists a constant $D_0>0$, depending only on this triple,
such that, for every $(D_X,D_Y)\in[0,D_0)^2$,
\begin{equation}
 \mathcal R_{\mathrm{BT}}(D_X,D_Y)
 =\mathcal R_{\mathrm{WA}}(D_X,D_Y)
 =\mathcal R(D_X,D_Y).
 \label{eq-th-main-theorem}
\end{equation}
\end{theorem}

\section{Proof of Theorem~\ref{thm:main}}
\label{sec:converse}

We prove Theorem~\ref{thm:main} by showing that the
Berger--Tung inner bound and the Wagner--Anantharam outer bound
coincide whenever both distortion constraints are sufficiently
small. We first formulate the comparison in terms of supporting
lines and penalized objectives, and then describe how the
auxiliary-variable comparisons and subgradient estimates fit
together.

\subsection{Supporting Lines of the Rate Region}
\label{subsec:supporting-lines}

For each fixed distortion pair, the regions
$\mathcal R_{\mathrm{BT}}(D_X,D_Y)$,
$\mathcal R(D_X,D_Y)$, and
$\mathcal R_{\mathrm{WA}}(D_X,D_Y)$ are nonempty, closed,
convex, and upward closed. Convexity follows from time-sharing.
These properties imply that each region is determined by its
minimum weighted sum rates over nonnegative supporting weights.

We first consider directions in which the weight on $R_1$
does not exceed the weight on $R_2$. Rescaling the latter
weight to one gives an objective of the form $rR_1+R_2$,
where $r\in[0,1]$. Define
\begin{equation}
 F(r;D_X,D_Y)
 \coloneqq
 \inf_{(R_1,R_2)\in\mathcal R(D_X,D_Y)}
 \{rR_1+R_2\}
 \label{eq:operational-support}
\end{equation}
and
\begin{equation}
 F_*(r;D_X,D_Y)
 \coloneqq
 \inf_{(R_1,R_2)\in\mathcal R_*(D_X,D_Y)}
 \{rR_1+R_2\},
 \qquad *\in\{\mathrm{BT},\mathrm{WA}\}.
 \label{eq-F-BT}
\end{equation}
The remaining supporting directions are treated by interchanging
the two terminals, together with their distortion measures and
constraints. Propositions~\ref{th-BT} and~\ref{th-WA} imply
\begin{equation}
 F_{\mathrm{WA}}(r;D_X,D_Y)
 \leq F(r;D_X,D_Y)
 \leq F_{\mathrm{BT}}(r;D_X,D_Y).
 \label{eq:support-sandwich}
\end{equation}
Our goal is to find a positive threshold $D_0$, independent of
$r$, such that
\begin{equation}
 F_{\mathrm{BT}}(r;D_X,D_Y)
 =F_{\mathrm{WA}}(r;D_X,D_Y)
 =F(r;D_X,D_Y)
 \label{eq:main-thm}
\end{equation}
for every $r\in[0,1]$ and every
$(D_X,D_Y)\in[0,D_0)^2$. By~\eqref{eq:support-sandwich},
it suffices to establish
\begin{equation}
 F_{\mathrm{WA}}(r;D_X,D_Y)
 \geq F_{\mathrm{BT}}(r;D_X,D_Y)
 \label{eq:proof-support-comparison}
\end{equation}
throughout this range.

The following property supplies the convexity and continuity
needed for the subgradient analysis and the treatment of
zero-distortion boundaries.

\begin{lemma}\label{lem-FBT}
For every $r\in[0,1]$, the function
$F_{\mathrm{BT}}(r;D_X,D_Y)$ is finite, continuous, and convex
in $(D_X,D_Y)$ on $\mathbb R_+^2$, and is nonincreasing in
each distortion coordinate.
\end{lemma}

\begin{proof}
The proof of Lemma~\ref{lem-FBT} is given in
Appendix~\ref{app-lem-FBT}.
\end{proof}

\subsection{Penalized Objectives and Proof Strategy}
\label{subsec:penalized-strategy}

To compare the two bounds, we introduce nonnegative distortion
penalties $\lambda$ and $\mu$ and, for $r\in[0,1]$, define
\begin{equation}
 J_*(r,\lambda,\mu)
 \coloneqq
 \inf_{(R_1,R_2,\Delta_X,\Delta_Y)\in\mathcal{RD}_*}
 \{rR_1+R_2+\lambda\Delta_X+\mu\Delta_Y\},
 \qquad *\in\{\mathrm{BT},\mathrm{WA}\}.
 \label{eq:proof-penalized-support}
\end{equation}
These functionals describe supporting hyperplanes of the joint
rate-distortion regions. For a fixed remote-source augmentation
$S\in\chi$, also define
\begin{equation}
 J_{\mathrm{WA},S}(r,\lambda,\mu)
 \coloneqq
 \inf_{(R_1,R_2,\Delta_X,\Delta_Y)\in
       \mathcal{RD}_{\mathrm{WA}}(S)}
 \{rR_1+R_2+\lambda\Delta_X+\mu\Delta_Y\}.
 \label{eq:proof-fixed-remote-support}
\end{equation}

For a BT tuple
$\gamma_{\mathrm{BT}}=(U,V,Q,\hat x,\hat y)$, the minimum
weighted sum rate for $r\in[0,1]$ is attained at the corner
$(R_1,R_2)=(I(X;U\mid Q),I(Y;V\mid U,Q))$.
Writing $\hat X=\hat x(U,V,Q)$ and
$\hat Y=\hat y(U,V,Q)$, define
\begin{equation}
 B_r^{\BT}(U,V;Q)
 \coloneqq rI(X;U\mid Q)+I(Y;V\mid U,Q)
 \label{eq:proof-bt-information-cost}
\end{equation}
and
\begin{equation}
 \mathcal L_{\mathrm{BT}}(\gamma_{\mathrm{BT}})
 \coloneqq B_r^{\BT}(U,V;Q)
 +\lambda\mathbb E[d_X(X,\hat X)]
 +\mu\mathbb E[d_Y(Y,\hat Y)].
 \label{eq:proof-bt-penalized-cost}
\end{equation}
Consequently,
\begin{equation}
 J_{\mathrm{BT}}(r,\lambda,\mu)
 =\inf_{\gamma_{\mathrm{BT}}\in\Gamma_{\mathrm{BT}}}
   \mathcal L_{\mathrm{BT}}(\gamma_{\mathrm{BT}}).
 \label{eq:proof-bt-cost-infimum}
\end{equation}

For a WA tuple
$\gamma_{\mathrm{WA}}=(W,U,V,Q,\hat x,\hat y)$ associated
with the fixed augmentation $S$, let
\begin{equation}
\begin{aligned}
 B_{r,S}^{\WA}(U,V,W;Q)
 \coloneqq{}&r\bigl(I(S;U\mid Q)+I(X;U\mid S,W,Q)\bigr)\\
 &+I(S;V\mid U,Q)+I(Y;V\mid S,W,Q).
\end{aligned}
 \label{eq:l4-information-cost}
\end{equation}
Since $rR_1+R_2=r(R_1+R_2)+(1-r)R_2$ for $r\in[0,1]$,
the sum-rate and second individual-rate constraints
in~\eqref{eq:wa-rate-constraints} give
\begin{equation}
 rR_1+R_2\geq B_{r,S}^{\WA}(U,V,W;Q).
 \label{eq:proof-wa-weighted-lower-bound}
\end{equation}
Define the corresponding penalized cost by
\begin{equation}
 \mathcal L_{\mathrm{WA},S}(\gamma_{\mathrm{WA}})
 \coloneqq B_{r,S}^{\WA}(U,V,W;Q)
 +\lambda\mathbb E[d_X(X,\hat X)]
 +\mu\mathbb E[d_Y(Y,\hat Y)],
 \label{eq:proof-wa-penalized-cost}
\end{equation}
where $\hat X$ and $\hat Y$ again denote the reconstructions
induced by the tuple. It follows that
\begin{equation}
 \inf_{\gamma_{\mathrm{WA}}\in\Gamma_{\mathrm{WA}}}
 \mathcal L_{\mathrm{WA},S}(\gamma_{\mathrm{WA}})
 \leq J_{\mathrm{WA},S}(r,\lambda,\mu).
 \label{eq:proof-wa-cost-infimum}
\end{equation}
The dependence of the costs $\mathcal L$ on $(r,\lambda,\mu)$
is suppressed. We also write $\mathcal L_{\mathrm{WA}}$ in
place of $\mathcal L_{\mathrm{WA},S}$ when the augmentation
is fixed and clear from the context.

For suitable $(r,\lambda,\mu)$, the central step is to choose
an augmentation $S$ and transform every admissible WA tuple
$\gamma_{\mathrm{WA}}$ into a BT tuple
$\gamma_{\mathrm{BT}}$ satisfying
\begin{equation}
 \mathcal L_{\mathrm{BT}}(\gamma_{\mathrm{BT}})
 \leq\mathcal L_{\mathrm{WA},S}(\gamma_{\mathrm{WA}}).
 \label{eq:proof-tuple-comparison}
\end{equation}
Together with~\eqref{eq:proof-bt-cost-infimum},
\eqref{eq:proof-wa-cost-infimum}, and the intersection
in~\eqref{eq:wa-rd-region}, this gives
\begin{equation}
 J_{\mathrm{BT}}(r,\lambda,\mu)
 \leq J_{\mathrm{WA},S}(r,\lambda,\mu)
 \leq J_{\mathrm{WA}}(r,\lambda,\mu).
 \label{eq:proof-penalized-comparison}
\end{equation}
The reverse inequality
$J_{\mathrm{WA},S}(r,\lambda,\mu)
\leq J_{\mathrm{BT}}(r,\lambda,\mu)$ follows because every
BT tuple is admissible for the fixed-$S$ WA bound with constant
$W$ and has the same rate constraints. Thus, the tuple
comparison establishes equality of the penalized optima.

The transformation in~\eqref{eq:proof-tuple-comparison} combines
auxiliary refinement, which localizes the reconstruction
channels, with separate averaging of the local channels over
$W$. We establish the required comparison in three parameter
regimes. Proposition~\ref{prop:compact-weight} treats weights
$r$ bounded away from zero when both distortion multipliers
are sufficiently large. For small $r$,
Proposition~\ref{prop:endpoint-ratio} applies when $\lambda/r$
and $\mu$ are sufficiently large, using a class augmentation
of the form~\eqref{eq:lifted-augmentation}. When the conditional
distributions $p_{Y|X}(\cdot\mid x)$ are pairwise distinct,
Proposition~\ref{prop:bounded-multiplier} also covers bounded
values of $\lambda$, including zero, provided that $r$ is
sufficiently small and $\mu$ is sufficiently large. This last
regime accommodates a first-terminal distortion constraint
that may be inactive.

Subgradient analysis then connects these comparisons to the
prescribed distortion constraints. For subgradients
$(-\lambda,-\mu)$ of $F_{\mathrm{BT}}(r;\cdot,\cdot)$,
Lemma~\ref{lemma-lambdamu-D} shows that small distortions force
$\mu$ to be large uniformly over $r\in(0,1]$, and force
$\lambda$ to be large uniformly when $r$ is bounded away
from zero. When distinct source symbols induce identical
conditional distributions of $Y$, the within-class resampling
argument in Lemma~\ref{lem-ratio} supplies the additional
control of $\lambda/r$ needed for
Proposition~\ref{prop:endpoint-ratio}. Together, these estimates
yield a positive distortion threshold, independent of $r$,
below which a suitable subgradient and augmentation satisfy
the hypotheses of one of the comparison propositions.

Finally, convex duality converts equality of the penalized
objectives into equality of the supporting-line values
defined in~\eqref{eq-F-BT}, yielding~\eqref{eq:main-thm}.
Continuity extends the comparison to $r=0$, interchanging the
terminals covers the remaining supporting directions, and
closedness handles the zero-distortion boundaries. The detailed
arguments below implement these steps and complete the proof
of Theorem~\ref{thm:main}.

\subsection{Auxiliary Lemmas}

The following lemmas provide the remote-source construction and the local information estimates used in the comparison propositions.

\begin{lemma}\label{lem-remote}
For any finite-alphabet random variables $(X,Y)$ with a full-support joint PMF and any $\delta>0$, we can construct a random variable $S$ on the alphabet $\mathcal X$ such that
\begin{enumerate}
    \item $p(s,x,y)>0$ for $x\in\mathcal X$, $s\in\mathcal X$ and $y\in\mathcal Y$;
    \item $X\leftrightarrow S\leftrightarrow Y$ forms a Markov chain;
    \item $p_{S|X}(\cdot|x_1)\neq p_{S|X}(\cdot|x_2)$ for $x_1\neq x_2$;
    \item $\max_{x,y}P(S\neq X|X=x,Y=y)<\delta$.
\end{enumerate}
\end{lemma}
\begin{proof}
    See Appendix \ref{app-lem-remote} for a detailed proof.
\end{proof}

\begin{lemma}\label{lem-flag}
Let $S,Z,F$ be discrete random variables with finite alphabets and assume
\begin{equation}
 p_{S|Z}(s|z)\ge\theta>0,\quad
    \forall s\in\mathcal{S},\
    \forall z\in\mathcal{Z}\text{ with }p_Z(z)>0.\label{eq-lem-flag-1}
\end{equation}
For any function $f_0:\mathcal Z\to\mathcal F$,
\begin{equation}
 I(S;F\mid Z)\le C_\theta P\{F\ne f_0(Z)\},
 \text{ where } C_\theta=1+\log\frac1\theta.
\end{equation}
\end{lemma}

\begin{proof}
    See Appendix \ref{app-lem-flag} for a detailed proof.
\end{proof}

\begin{lemma}\label{lem-loc}
Fix a strictly positive joint law $p_{SXY}$
satisfying $X-S-Y$. For every $\delta>0$ and
$\varepsilon\in(0,1)$, there exists a finite
constant
\[
    \mu_0=\mu_0(p_{SXY},d_Y,\delta,\varepsilon),
\]
independent of $r\in[0,1]$, $\lambda\geq 0$,
and the auxiliary alphabet sizes, such that,
for every $\mu\geq\mu_0$, each WA tuple
\[
    \gamma_{\mathrm{WA}}
    =(W,U,V,Q,f(U,V,Q),g(U,V,Q))
\]
can be modified into
\[
    \gamma_{\mathrm{WA}}'
    =(W,U,(V,F,B),Q,f(U,V,Q),B),
\]
with the following properties:
\begin{enumerate}
    \item
    $F$ takes values in
    $\mathcal{Y}\cup\{\star\}$ and is a
    deterministic function of $(Y,V,W,Q)$.
    Moreover,
    $B=b(V,F,W,Q)\in\mathcal{Y}$ is the new
    reconstruction of $Y$.

    \item
    The conditional law of $B$ given
    $(Y,W,Q)$ satisfies
    \begin{equation}
        \sum_{b:b\neq y}
        p_{B|YWQ}(b|y,w,q)
        \leq\delta
        \label{eq:localization-forward-Y}
    \end{equation}
    for every supported $(w,q)$ and every
    $y\in\mathcal{Y}$.

    \item
    For every supported $(v,f,b,w,q)$,
    \begin{equation}
        p_{Y|VFBWQ}(b|v,f,b,w,q)
        \geq 1-\varepsilon.
        \label{eq:localization-posterior-Y}
    \end{equation}

    \item
    The modified WA tuple satisfies
    \begin{equation}
        L_{\mathrm{WA},S}
        (\gamma_{\mathrm{WA}}')
        \leq
        L_{\mathrm{WA},S}
        (\gamma_{\mathrm{WA}}).
        \label{eq:localization-cost}
    \end{equation}
\end{enumerate}
The symmetric statement for the modification
of $U$ and the reconstruction of $X$ holds
with a finite constant
\[
    \lambda_0
    =\lambda_0(p_{SXY},d_X,\delta,\varepsilon),
\]
independent of $r\in[0,1]$, $\mu\geq 0$,
and the auxiliary alphabet sizes.
In particular, the modified first auxiliary
is $U'=(U,F_X,A)$, where
$A=a(U,F_X,W,Q)\in\mathcal{X}$, and
\begin{equation}
    p_{X|U'WQ}(a|u',w,q)
    \geq 1-\varepsilon
\end{equation}
for every supported $(u',w,q)$, with $a$
being the reconstruction component of $u'$.
\end{lemma}

\begin{proof}
    See Appendix \ref{app-lem-loc} for a detailed proof.
\end{proof}

\begin{lemma}
\label{lem-KLbound}
Let $\mathcal A$ be a fixed finite alphabet, $p$ and $q$ be two probability distributions on $\mathcal A$. There exist constants
$c>0$ and $\epsilon_0>0$, depending only on $|\mathcal A|$, such that
the following statements hold.

\begin{enumerate}
    \item If there exists an $a\in\mathcal A$, such that
    \[
        p(a)\geq 1-\epsilon,
        \qquad 0<\epsilon\leq\epsilon_0,
    \]
    the Kullback-Leibler divergence of $p$ and $q$ can be lower bounded by
    \begin{equation}
        D(q\Vert p)
        \geq
        c\log\frac{1}{\epsilon}
        \|q-p\|_2^2.
        \label{eq:global-kl-coercivity}
    \end{equation}

    \item If there exists an $a\in\mathcal A$, such that
    \[
        p(a)\geq1-\epsilon,
        \qquad
        q(a)\geq1-\epsilon,
        \qquad 0<\epsilon\leq\epsilon_0,
    \]
    then the stronger bound
    \begin{equation}
        D(q\Vert p)
        \geq
        \frac{c}{\epsilon}\|q-p\|_2^2
        \label{eq:local-kl-coercivity}
    \end{equation}
    holds, after changing $c$ if necessary.
\end{enumerate}
Here $D(q\Vert p)$ denotes the Kullback-Leibler divergence,
and $\|\cdot\|_2$ is the Euclidean norm.
\end{lemma}

\begin{proof}
    See Appendix \ref{app-lem-KLbound} for a detailed proof.
\end{proof}

For the next lemma, fix a strictly positive joint law $p_{SXY}$ with
$X-S-Y$. We first take constant $Q$ and consider the WA law
\begin{equation}\label{eq:l6-original-law}
 p_{SXY}(s,x,y)p_W(w)p_{U|XW}(u|x,w)K_w(b|y),
 \qquad B\in\cY,
\end{equation}
with a reconstruction $A=A(U)\in\cX$. Define
\begin{equation}\label{eq:l6-definitions}
 \begin{aligned}
 q_u&=p_{X|U=u},\qquad q_{uw}=p_{X|U=u,W=w},\qquad q_a=p_{X|A=a},\\
 \overline K(b|y)&=\sum_wp_W(w)K_w(b|y),\\
 V_U&=\E\|q_U-q_A\|_2^2,\qquad
 V_W=\E\|q_{UW}-q_U\|_2^2,\\
 V_B&=\sum_wp_W(w)\|K_w-\overline K\|_F^2.
 \end{aligned}
\end{equation}
Here $\|v\|_2^2=\sum_i v(i)^2$ and
$\|D\|_F^2=\sum_{i,j}D(i,j)^2$. The vector $q_A$ is the
conditional distribution of $X$ at the observed value of $A$.
Define a second joint law by
\begin{equation}\label{eq:l6-comparison-law}
 p_{SXY}(s,x,y)p_{U|X}(u|x)\overline K(b|y),\qquad
 p_{U|X}(u|x)=\sum_wp_W(w)p_{U|XW}(u|x,w).
\end{equation}
Denote its second output by $\bar B$ and keep $A=A(U)$. Quantities
containing $\bar B$ use \eqref{eq:l6-comparison-law}; other quantities
use \eqref{eq:l6-original-law}. Both laws give the same marginal
distribution of $(X,U,A)$. The information expression
$B_{r,S}^{\WA}$ is defined in \eqref{eq:l4-information-cost}.

\begin{lemma}
\label{lem-average}
For the fixed positive augmentation, there are
positive $a_*,b_*,c_*$, finite $C$, and positive
$\varepsilon_0,\delta_0$ such that the following
holds uniformly over $0\le r\le1$.
Suppose that
\begin{equation}\label{eq:averaging-conditions}
\begin{aligned}
q_u(A(u))&\ge1-\varepsilon,\\
\sum_{b:b\ne y}K_w(b|y)&\le\delta,
\end{aligned}
\end{equation}
where the first inequality holds for every supported
$u$, and the second holds for every $y\in\mathcal{Y}$
and every supported $w$.
If $0<\varepsilon\leq\varepsilon_0$ and
$0<\delta\leq\delta_0$, then
\begin{equation}\label{eq:averaging-inequality}
\begin{aligned}
&B_{r,S}^{\WA}(U,B,W)
-\bigl\{rI(X;A)+I(Y;\bar B|A)\bigr\}\\
&\ge
\left(\frac{a_*r}{\varepsilon}-C\right)V_U
+b_*r\log(1/\varepsilon)V_W\\
&\quad+
\left(\frac{c_*}{\delta}-C\right)V_B
-C\sqrt{V_B(V_U+V_W)}.
\end{aligned}
\end{equation}
The constants are independent of
$r,\varepsilon,\delta$ in these ranges
and of all auxiliary alphabet sizes.
\end{lemma}

\begin{proof}
    See Appendix \ref{app-lem-average} for a detailed proof.
\end{proof}

\subsection{ $J_{\mathrm{WA},S}(r,\lambda,\mu)=J_{\mathrm{BT}}(r,\lambda,\mu)$ When Weight $r$ Is Bounded Away From Zero}

Now, we establish the equality $J_{\mathrm{BT}}(r,\lambda,\mu)=J_{\mathrm{WA},S}(r,\lambda,\mu)$ under different conditions of the weights. The first proposition tackles the case in which the weight $r$ is bounded away from zero.

\begin{proposition}\label{prop:compact-weight}
\iffalse
For every $r_*>0$, there are finite $\lambda_*\geq0$, $\mu_*\geq0$ and a source augmentation $S$, such that
\begin{equation}
 J_{\mathrm{WA},S}(r,\lambda,\mu)=J_{\mathrm{BT}}(r,\lambda,\mu),\text{ for any } r\in[r_*,1], \lambda\ge\lambda_*, \mu\ge\mu_*.
\end{equation}
\fi

For every $r_*>0$ with $r_*\le1$, there exist a finite-alphabet positive augmentation $S$ and finite thresholds $\lambda_*,\mu_*\ge0$ such that
\begin{equation}\label{eq:proposition}
 J_{\WA,S}(r,\lambda,\mu)=J_{\BT}(r,\lambda,\mu)
\end{equation}
for every $r\in[r_*,1]$, $\lambda\ge\lambda_*$, and $\mu\ge\mu_*$. 
% This proposition requires full support but no distinctness assumption on the conditional-law rows.
\end{proposition}

\medskip\noindent\textbf{Sketch of the Proof.}\par
\begin{figure}[!htbp]
\centering
\begin{tikzpicture}[
 >=Stealth,
 every node/.style={font=\footnotesize},
 channel/.style={draw,rounded corners=2pt,align=center,
                 text width=7cm,inner xsep=8pt,inner ysep=7pt},
 flowarrow/.style={->,thick},
 node distance=1cm]
\node[channel] (wa0) {
 \textbf{Original WA tuple}\\[3pt]
 $\gamma_{\WA}^{(0)}=(W,U,V,\varnothing,f(U,V),g(U,V))$
};
\node[channel,below=of wa0] (wa1) {
 % \textbf{Refined WA tuple}\\[3pt]
 $\gamma_{\WA}^{(1)}=(W,U',V',\varnothing,\hat x_1,\hat y_1)$
};
\node[channel,below=of wa1] (wa2) {
 % \textbf{Reduced WA tuple}\\[3pt]
 $\gamma_{\WA}^{(2)}=(W,U',B,\varnothing,\hat x_2,\hat y_2)$
};
\node[channel,below=of wa2] (bt) {
 \textbf{Constructed BT tuple}\\[3pt]
 $\gamma_{\BT}=(\AB,\BB,\varnothing,\hat x_{\BT},\hat y_{\BT})$
};
\draw[flowarrow] (wa0) --
 node[right=5pt,align=left,font=\scriptsize]
 {\textbf{Lemma~\ref{lem-loc}}\\Refine $V$, then $U$} (wa1);
\draw[flowarrow] (wa1) --
 node[right=5pt,align=left,font=\scriptsize]
 {Data processing \\Replace $V'$ by $B=\hat y_1(V')$} (wa2);
\draw[flowarrow] (wa2) --
 node[right=5pt,align=left,font=\scriptsize]
 {\textbf{Lemma~\ref{lem-average}} \\Average the two channels separately;\\compare information costs} (bt);
\end{tikzpicture}
\caption{The successive WA-to-BT transformations
in the proof of Proposition \ref{prop:compact-weight}.
The underlying source variables are omitted,
and the time-sharing variable is taken to
be constant. The arrows indicate the
results used at each step.}
\label{fig:prop1-wa-bt-flow}
\end{figure}
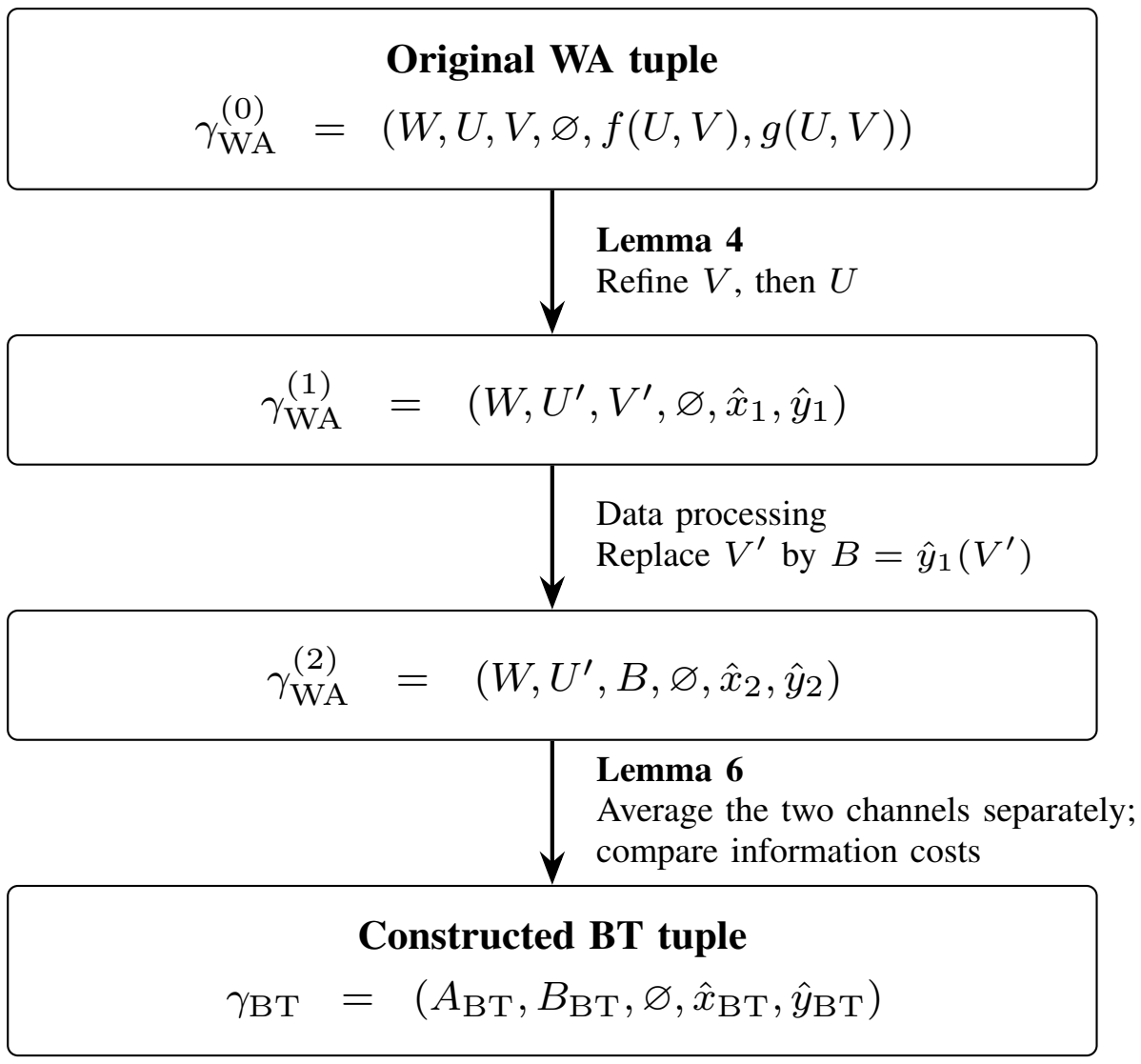

We compare the weighted rate-distortion term of an arbitrary WA tuple with that of a specially constructed BT tuple. First, we choose the remote source and penalty thresholds uniformly over $r\in[r_*,1]$. We then refine the two WA auxiliaries using Lemma~\ref{lem-loc} and replace the second auxiliary by its reconstruction. Next we average the two reconstruction kernels \emph{separately} over $W$, preserving both distortions. Finally the averaging lemma controls the information-cost difference. As shown in Fig. \ref{fig:prop1-wa-bt-flow}, the target is to derive
\begin{equation}\label{eq:target-cost-chain}
 \mathcal L_{\BT}(\gamma_{\mathrm{BT}})\le \mathcal L_{\WA}(\gamma_{\mathrm{WA}}^{(2)})\le \mathcal L_{\WA}(\gamma_{\mathrm{WA}}^{(1)})\le \mathcal L_{\WA}(\gamma_{\mathrm{WA}}^{(0)}).
\end{equation}

\begin{proof}
We establish the equivalence between the WA and BT optimization problems through a constructive argument. Specifically, we refine and reduce an arbitrary WA channel, construct a BT product channel that preserves the distortion terms, and use an information-theoretic comparison to show that the BT objective is no larger, thereby proving equality of the two optimal values.

\medskip\noindent\textit{Step 1: Choice of the augmentation and parameters.}\par\nopagebreak[4]
Fix $r_*\in(0,1]$ and a strictly positive augmentation $S$ with
$X-S-Y$, whose existence follows from Lemma~\ref{lem-remote}.
Let $a_*,b_*,c_*,C,\varepsilon_0,\delta_0$ be the constants in
Lemma~\ref{lem-average}. Choose $0<\delta\le\delta_0$ so that
$\gamma:=c_*/\delta-C>0$. Then choose
$0<\varepsilon\le\varepsilon_0$ sufficiently small that
\begin{equation}\label{eq:choice-coefficients}
\begin{aligned}
 \alpha&:=\frac{a_*r_*}{\varepsilon}-C>0, &
 \beta&:=b_*r_*\log\frac1\varepsilon>0,\\
 \kappa&:=\min\{\alpha,\beta\}>0, &
 \gamma&\ge\frac{C^2}{2\kappa}.
\end{aligned}
\end{equation}

This choice is possible since
$\kappa\to\infty$ as $\varepsilon\downarrow0$
with $\delta$ fixed.
Having fixed $\delta$ and $\varepsilon$,
apply Lemma 4 and its symmetric statement
with these prescribed parameters to obtain
the finite thresholds
\begin{align}
    \lambda_*
    &:=\lambda_0
    (p_{SXY},d_X,\delta,\varepsilon),
    \notag\\
    \mu_*
    &:=\mu_0
    (p_{SXY},d_Y,\delta,\varepsilon).
\end{align}
These thresholds are independent of
$r\in[r_*,1]$ and of the WA auxiliary
alphabet sizes.

For $\lambda\geq\lambda_*$ and
$\mu\geq\mu_*$, successive applications
of Lemma 4 at the $Y$ and $X$ terminals
do not increase the weighted rate-distortion
term. The resulting reconstructions
$A=\hat{x}_1(U')$ and $B=\hat{y}_1(V')$
satisfy
\begin{align}
    \sup_{w,y}
    \Pr\{B\neq y|Y=y,W=w\}
    &\leq\delta,
    \notag\\
    p_{X|U',W}(\hat{x}_1(u')|u',w)
    &\geq1-\varepsilon
\end{align}
for every supported $(u',w)$.
Averaging the latter inequality over
$W$ given $U'=u'$ gives
\begin{align}
    p_{X|U'}(\hat{x}_1(u')|u')
    &=\sum_w p(w|u')
    p_{X|U',W}(\hat{x}_1(u')|u',w)
    \notag\\
    &\geq1-\varepsilon.
\end{align}
Consequently, the refined WA tuple satisfies
\begin{align}
    \sup_{w,y}
    \Pr\{B\neq y|Y=y,W=w\}
    &\leq\delta,
    \notag\\
    p_{X|U'}(\hat{x}_1(u')|u')
    &\geq1-\varepsilon
    \label{eq:local-errors}
\end{align}
for every supported $u'$.
All these bounds are understood conditionally
on each supported time-sharing value $Q=q$,
with the same thresholds and constants.

\medskip\noindent\textit{Step 2: Refinement and reduction of the WA channel.}\par\nopagebreak[4]
Fix $r\in[r_*,1]$, $\lambda\ge\lambda_*$, $\mu\ge\mu_*$,
and an arbitrary WA tuple. For now condition on a supported $Q=q$
and suppress $q$. The source law is still $p_{SXY}$, and
$p_W=p_{W|Q=q}$. Denote this original WA tuple as $\gamma_{\WA}^{(0)}$.
Apply Lemma~\ref{lem-loc} first at the $Y$ terminal and then at
the $X$ terminal. This gives a refined WA tuple
$\gamma_{\WA}^{(1)}\coloneqq(W,U',V',\varnothing,\hat x_1,\hat y_1)$ whose reconstructions use one auxiliary variable each
\begin{equation}\label{eq:refined-reconstructions}
 A=\hat x_1(U'),\qquad B=\hat y_1(V'),
\end{equation}
satisfying~\eqref{eq:local-errors} and with
$\mathcal L_{\WA}(\gamma_{\WA}^{(1)})\le \mathcal L_{\WA}(\gamma_{\WA}^{(0)})$.
Here $\hat x_1$ does not use the second auxiliary variable, and $\hat y_1$ does not use the first; the unused arguments are omitted. The old auxiliaries remain recoverable as stated in the lemma.

Next replace $V'$ by its reconstruction $B$, whose valid
second-terminal kernel is
\begin{equation}\label{eq:reduced-b-kernel}
 p_{B|YW}(b|y,w)
 =\sum_{v':\hat y_1(v')=b}p_{V'|YW}(v'|y,w).
\end{equation}
Both reconstructions and hence both distortions remain unchanged.
Since $B$ is a function of $V'$, the chain rule gives
\begin{equation}\label{eq:v-reduction-information}
\begin{aligned}
 &B_{r,S}^{\WA}(U',V',W)-B_{r,S}^{\WA}(U',B,W)=I(S;V'|U',B)
   +I(Y;V'|S,W,B)\ge0.
\end{aligned}
\end{equation}
The reduced reconstruction functions are
\[
 \hat x_2(u',b)=\hat x_1(u'),\qquad \hat y_2(u',b)=b.
\]
Thus the reduced WA tuple $\gamma_{\WA}^{(2)}\coloneqq(W,U',B,\varnothing,\hat x_2,\hat y_2)$ satisfies
\begin{equation}\label{eq:reduced-chain}
 \mathcal L_{\WA}(\gamma_{\WA}^{(2)})\le \mathcal L_{\WA}(\gamma_{\WA}^{(1)})\le \mathcal L_{\WA}(\gamma_{\WA}^{(0)}).
\end{equation}
We retain $U'$ in the information cost: replacing it by $A$
need not decrease the weighted WA objective when $r<1$.

\medskip\noindent\textit{Step 3: Construction of the BT product channel.}\par\nopagebreak[4]
Let $p_{A|XW}$ be the conditional law induced by $A=\hat x_1(U')$.
Define the \emph{separately averaged} reconstruction kernels
\begin{equation}\label{eq:bt-kernels-fixedq}
\begin{aligned}
 p_{\AB|X}(a|x)
 &=\sum_wp_W(w)p_{A|XW}(a|x,w),\\
 p_{\BB|Y}(b|y)
 &=\sum_wp_W(w)p_{B|YW}(b|y,w),
\end{aligned}
\end{equation}
and generate a new BT tuple $\gamma_{\BT}$ with law
\begin{equation}\label{eq:bt-constructed-law}
 p_{\BT}(x,y,a,b)
 =p_{XY}(x,y)p_{\AB|X}(a|x)p_{\BB|Y}(b|y).
\end{equation}
The two kernels are averaged separately. The resulting joint law
need not be the $(X,Y,A,B)$ marginal of the WA law.
Nevertheless, the source-reconstruction marginals agree
\begin{equation}\label{eq:source-reconstruction-marginals}
 p_{X,\AB}=p_{X,A},\qquad
 p_{Y,\BB}=p_{Y,B}.
\end{equation}
Consequently,
\begin{equation}\label{eq:distortions-preserved}
\begin{aligned}
 \E_{\BT}d_X(X,\AB)&=\E_{\WA}d_X(X,A),\\
 \E_{\BT}d_Y(Y,\BB)&=\E_{\WA}d_Y(Y,B).
\end{aligned}
\end{equation}
Therefore $\mathcal L_{\BT}(\gamma_{\BT})-\mathcal L_{\WA}(\gamma_{\WA}^{(2)})$ depends only on the
information terms.

\medskip\noindent\textit{Step 4: Information comparison and conclusion.}\par\nopagebreak[4]
Put
\begin{equation}\label{eq:information-difference}
 \mathcal D:=B_{r,S}^{\WA}(U',B,W)
 -rI(X;\AB)-I(Y;\BB|\AB).
\end{equation}
When $S$ appears in a BT term, use the same joint law $p_{SXY}$
and the product channel in~\eqref{eq:bt-constructed-law}.
As shown by the chain-rule decomposition in the proof of
Lemma~\ref{lem-average}, this difference has the four-term form
\begin{equation}\label{eq:divergence-decomposition}
\begin{aligned}
 \mathcal D
 ={}&rI(X;U'|A)
    +rI(X;W|S,U')\\
 &+\bigl[I(Y;B|S,W)-I(Y;\BB|S)\bigr]\\
 &+\bigl[I(S;B|U')-I(S;\BB|\AB)\bigr].
\end{aligned}
\end{equation}
The posterior and forward-channel bounds in~\eqref{eq:local-errors}
allow Lemma~\ref{lem-average} to be applied to the reduced channel.
For $r\ge r_*$, its inequality and~\eqref{eq:choice-coefficients}
yield
\begin{equation}\label{eq:divergence-bound}
\begin{aligned}
 \mathcal D
 &\ge\alpha V_U+\beta V_W+\gamma V_B
       -C\sqrt{V_B(V_U+V_W)}\\
 &\ge\kappa(V_U+V_W)+\gamma V_B
       -C\sqrt{V_B(V_U+V_W)},
\end{aligned}
\end{equation}
where $V_U,V_W,V_B\ge0$ are defined in~\eqref{eq:l6-definitions},
applied with $U=U'$ and the reconstructions $(A,B)$ above.
One application of Young's inequality gives
\begin{equation}\label{eq:single-young}
 C\sqrt{V_B(V_U+V_W)}
 \le\frac\kappa2(V_U+V_W)+\frac{C^2}{2\kappa}V_B.
\end{equation}
It follows that
\begin{equation}\label{eq:young-absorption}
 \mathcal D\ge\frac\kappa2(V_U+V_W)
  +\left(\gamma-\frac{C^2}{2\kappa}\right)V_B\ge0.
\end{equation}
Together with~\eqref{eq:distortions-preserved} and
\eqref{eq:reduced-chain}, this proves, for the fixed $q$,
\begin{equation}\label{eq:final-cost-chain}
 \mathcal L_{\BT}(\gamma_{\mathrm{BT}})\le \mathcal L_{\WA}(\gamma_{\mathrm{WA}}^{(2)})\le \mathcal L_{\WA}(\gamma_{\mathrm{WA}}^{(1)})\le \mathcal L_{\WA}(\gamma_{\mathrm{WA}}^{(0)}).
\end{equation}
The construction and parameter choices are uniform in $q$,
so averaging over $Q$ establishes the same inequality with time-sharing.

Taking the infimum over all original WA channels and using the
inclusion of the BT region in the WA region for the fixed $S$,
we conclude that
\begin{equation}\label{eq:final-equality}
 J_{\BT}(r,\lambda,\mu)
 \le\inf_{\gamma\in\Gamma_{\WA}}\mathcal L_{\WA,S}(\gamma)
 \le J_{\WA,S}(r,\lambda,\mu)
 \le J_{\BT}(r,\lambda,\mu).
\end{equation}
All inequalities are therefore equalities for the stated
$r,\lambda,\mu$. This proves the proposition.

\end{proof}

\subsection{$J_{\mathrm{WA},S}(r,\lambda,\mu)=J_{\mathrm{BT}}(r,\lambda,\mu)$ When Ratio $\lambda/r\geq K$}\label{subsec-ratio}

The next comparison proposition states that, if the weight $r$ is not bounded away from zero, we can also find the desired remote source $S$ when $\lambda/r\geq K$ for a sufficiently large fixed
K and $\mu$ is sufficiently large.

Define the conditional-law class $T=T(X)$, which satisfies $T(x)=T(x')$ if and only if the conditional law $p_{Y|X}(\cdot|x)$ and $p_{Y|X}(\cdot|x')$ are the same. Let $\mathcal T$ denote its alphabet. Since the source $(X,Y)$ is dependent, $|\mathcal T|\ge2$. Using Lemma \ref{lem-remote} with $X\leftarrow T$, we can construct a remote source $S$ with strictly positive PMF $p_{S,T,Y}(s,t,y)$ with the Markov chain $T\leftrightarrow S\leftrightarrow Y$. Then
\begin{equation}\label{eq:lifted-augmentation}
 p_{SXY}(s,x,y)=p_{SXTY}(s,x,T(x),y)=p_{STY}(s,T(x),y)p_{X|T}(x|T(x)),
\end{equation}
$X\leftrightarrow T\leftrightarrow S\leftrightarrow Y$ forms a Markov chain, $p_{S,X,Y}(s,x,y)>0$ and $p(s|x,y)=p(s|T(x),y)$.

Fix the remote source $S$ constructed
above throughout this subsection.
The approximation parameter in Lemma \ref{lem-remote}
is denoted by $\tau$ to distinguish it
from the channel radius $\delta$ used below. For constant $Q$, denote
\begin{equation}\label{eq:p2-information-definition}
 \begin{split}
 B_{r,S}^{\mathrm{WA}}(U,V,W)
 \coloneqq rI(S;U)+rI(X;U|S,W)+I(S;V|U)+I(Y;V|S,W).
 \end{split}
\end{equation}

\begin{lemma}\label{lem-two-scale}
Consider the class augmentation defined above,
for which $X-T-S-Y$ forms a Markov chain
and $T=T(X)$.
Consider a WA tuple
$(W,Z,B,\varnothing,A,B)$ with joint law
\begin{equation}\label{eq:l7-law}
    p_{SXY}(s,x,y)p_W(w)
    p_{Z|X,W}(z|x,w)
    p_{B|Y,W}(b|y,w),
\end{equation}
where $W$ is a deterministic function of $Z$
and $A=A(Z)\in\mathcal{X}$. Denote
\begin{equation}\label{eq:l7-notation}
 \begin{gathered}
 q_z=p_{X|Z=z},\quad q_a=p_{X|A=a},\quad
 t_z=p_{T|Z=z},\quad t_a=p_{T|A=a},\\
 \bar K(b|y)\coloneqq\sum_wp_W(w)p_{B|Y,W}(b|y,w),\qquad
 V_X=\mathbb E\|q_Z-q_A\|_2^2,\qquad
 V_T=\mathbb E\|t_Z-t_A\|_2^2,\\
 V_B=\sum_wp_W(w)\sum_{b,y}(p_{B|Y,W}(b|y,w)-\bar K(b|y))^2,\qquad
 J=I(W;B|Y).
 \end{gathered}
\end{equation}
Suppose that
\begin{equation}\label{eq:l7-localization}
 q_z(A(z))\ge1-\eta,\qquad
 t_z(T(A(z)))\ge1-\varepsilon,\qquad
 \sum_{b:b\ne y}p_{B|YW}(b|y,w)\le\delta,
\end{equation}
where the first two inequalities hold for every
supported $z$, and the third holds for every
$y\in\mathcal{Y}$ and every supported $w$.
Define the averaged first-terminal kernel
\begin{equation}
    p_{Z|X}(z|x)
    :=
    \sum_w p_W(w)p_{Z|X,W}(z|x,w).
\end{equation}
Consider the comparison joint law
\begin{equation}
    p_{SXYZ\bar{B}}(s,x,y,z,\bar{b})
    =
    p_{SXY}(s,x,y)
    p_{Z|X}(z|x)
    \bar{K}(\bar{b}|y),
    \label{eq:two-scale-comparison-law}
\end{equation}
under which we retain $A=A(Z)$.
This comparison law is used to evaluate
the information quantities involving
$\bar{B}$.

Define
\begin{equation}
    p_{A|X}(a|x)
    :=
    \sum_{z:A(z)=a}p_{Z|X}(z|x).
\end{equation}
The marginal distribution of
$(X,Y,A,\bar{B})$ under the comparison law is
\begin{equation}
    p_{XY}(x,y)p_{A|X}(a|x)
    \bar{K}(\bar{b}|y).
    \label{eq:l7-product-law}
\end{equation}
Thus, it induces a valid BT tuple
\[
    \gamma_{\mathrm{BT}}
    =
    (A,\bar{B},\varnothing,A,\bar{B}),
\]
whose weighted sum-rate term is
\begin{equation}
    B_r^{\mathrm{BT}}(A,\bar{B})
    =
    rI(X;A)+I(Y;\bar{B}|A).
\end{equation}
The source-reconstruction marginals
$p_{XA}$ and $p_{Y\bar{B}}$ of this BT tuple
coincide with the marginals $p_{XA}$ and
$p_{YB}$ of the original WA tuple,
respectively. Hence, both expected
reconstruction distortions are preserved.

There exist constants $a,c>0$, $C<\infty$, and
$\eta_0,\varepsilon_0,\delta_0>0$, depending only on
the fixed augmented joint distribution $p_{SXY}$,
such that, for $0\leq r\leq 1$, $0<\eta\leq\eta_0$,
$0<\varepsilon\leq\varepsilon_0$, and
$0<\delta\leq\delta_0$,
\begin{equation}\label{eq:l7-delta-bound}
 \begin{split}
 &B_{r,S}^{\mathrm{WA}}(Z,B,W)
       -rI(X;A)-I(Y;\bar B|A)\\
 &\quad\ge
 \frac{ar}{\eta}V_X+
       \left(\frac{ar}{\varepsilon}-C\right)V_T
       +\Delta_Y-CV_B-C\sqrt{V_BV_T}
                  -C\varepsilon\sqrt{V_BV_X},
 \end{split}
\end{equation}
where
\begin{equation}\label{eq:l7-channel-gaps}
 \begin{gathered}
 \Delta_Y=I(Y;B|S,W)-I(Y;\bar B|S)
         =J-I(W;B|S),\\
 I(W;B|S)\le CV_B,\qquad
 \Delta_Y\ge(c/\delta-C)V_B.
 \end{gathered}
\end{equation}
In particular, after enlarging $C$ if necessary,
\begin{equation}\label{eq:two-scale}
 \begin{split}
 &B_{r,S}^{\mathrm{WA}}(Z,B,W)
       -rI(X;A)-I(Y;\bar B|A)-rJ\\
 &\quad\ge\frac{ar}{\eta}V_X+
       \left(\frac{ar}{\varepsilon}-C\right)V_T
       +\left(\frac{(1-r)c}{\delta}-C\right)V_B-C\sqrt{V_BV_T}
                  -C\varepsilon\sqrt{V_BV_X}.
 \end{split}
\end{equation}
All constants are independent of the auxiliary alphabet
sizes, the probabilities of the supported auxiliary
states, and the parameters $r$, $\eta$, $\varepsilon$,
and $\delta$.
\end{lemma}

\begin{proof}
    See Appendix \ref{app-lem-two-scale} for a detailed proof.
\end{proof}

\begin{lemma}\label{lem-p2-condimutual}
Consider the fixed class augmentation in \eqref{eq:lifted-augmentation},
for which $X-T-S-Y$ forms a Markov chain and
$T=T(X)$.
Suppose $V_0$ is generated from $(Y,W)$, with
the original $V$ and the label $B$ both
recoverable from $V_0$.
Let $Z=(U,W,F_1,G)$, where $(F_1,G)$ are
deterministic functions of $(X,U,W)$, and let
$A=A(Z)$.
All these variables are evaluated under the
common joint law
\begin{equation}\label{eq:l8-law}
 p_{SXY}p_Wp_{U|XW}p_{V_0|YW}p_{F_1,G|XUW}.
\end{equation}
For $\widehat X=f(U,V)$, put
\begin{equation}\label{eq:l8-notation}
 \begin{gathered}
 m=P\{A\ne\widehat X\},\qquad
 M_S=I(S;V_0|U,B),\qquad M_Y=I(Y;V_0|U,W,B),\\
 V_T=\mathbb E\|p_{T|Z}-p_{T|A}\|_2^2,
 \qquad J=I(W;B|Y).
 \end{gathered}
\end{equation}
There exists a finite constant $C$, depending
only on the fixed augmented joint distribution
$p_{SXY}$, such that
\begin{equation}\label{eq:p2-routing}
 I(S;W|U)\le I(Z;B|U)+M_S+Cm+CV_T+J+M_Y.
\end{equation}
The constant is independent of auxiliary alphabet sizes and of
the probabilities of their supported states.
\end{lemma}

\begin{proof}
    See Appendix \ref{app-lem-p2-condimutual} for a detailed proof.
\end{proof}

\begin{proposition}\label{prop:endpoint-ratio}
For every dependent full-support source and class augmentation \eqref{eq:lifted-augmentation}, there are constants $K<\infty$, $\mu_0<\infty$, and $r_0>0$, such that
\begin{equation}
 \begin{gathered}
 J_{\mathrm{WA},S}(r,\lambda,\mu)=J_{\mathrm{BT}}(r,\lambda,\mu),\text{ when }0<r\le r_0,  \lambda\ge Kr, \mu\ge\mu_0.
 \end{gathered}
 \label{eq:endpoint-ratio}
\end{equation}
The constants are uniform over auxiliary alphabets and time-sharing.
\end{proposition}

\begin{figure}[!htbp]
\centering
\begin{tikzpicture}[
 >=Stealth,
 every node/.style={font=\footnotesize},
 channel/.style={draw,rounded corners=2pt,align=center,
                 text width=7.0cm,inner xsep=8pt,inner ysep=7pt},
 flowarrow/.style={->,thick},
 node distance=1cm]
\node[channel] (wa0) {
 \textbf{Original WA tuple}\quad \\[2pt]
 $\gamma_{\WA}=(W,U,V,\varnothing,f(U,V),g(U,V))$
};
\node[channel,below=of wa0] (wa1) {
 $\gamma_{\WA}^{(0)}=(W,U,(V,F,B),\varnothing,f(U,V),B)$
};
\node[channel,below=of wa1] (wa2) {
 $\gamma_{\WA}^{(1)}=(\varnothing,U,(V,F,B),W,f(U,V),B)$
};
\node[channel,below=of wa2] (wa3) {
 $\gamma_{\WA}^{(3)}=(\varnothing,(U,F_1),B,W,A_1,B)$
};
\node[channel,below=of wa3] (wa4) {
 $\gamma_{\WA}^{(4)}=(\varnothing,(U,F_1,G),B,W,A,B)$
};
\node[channel,below=of wa4] (bt) {
 \textbf{Constructed BT tuple}\quad \\[2pt]
 $\gamma_{\BT}=(A,\bar B,\varnothing,A,\bar B)$
};
\draw[flowarrow] (wa0) -- node[right=5pt,align=left,font=\scriptsize]
 {\textbf{Lemma~\ref{lem-loc}}\\{Refine $V$}} (wa1);
\draw[flowarrow] (wa1) -- node[right=5pt,align=left,font=\scriptsize]
 {{Reveal $W$}} (wa2);
\draw[flowarrow] (wa2) -- node[right=5pt,align=left,font=\scriptsize]
 {{Refine $U$,}\\{Replace $(V,F)$ with $B$}} (wa3);
 \draw[flowarrow] (wa3) -- node[right=5pt,align=left,font=\scriptsize]
 {{Refine $U$ using $T(X)$}} (wa4);
 \draw[flowarrow] (wa4) -- node[right=5pt,align=left,font=\scriptsize]
 {\textbf{Lemma \ref{lem-two-scale}}} (bt);
\end{tikzpicture}
\caption{The transformation of tuples in the proof of Proposition~\ref{prop:endpoint-ratio}.}
\label{fig-p2-flow}
\end{figure}
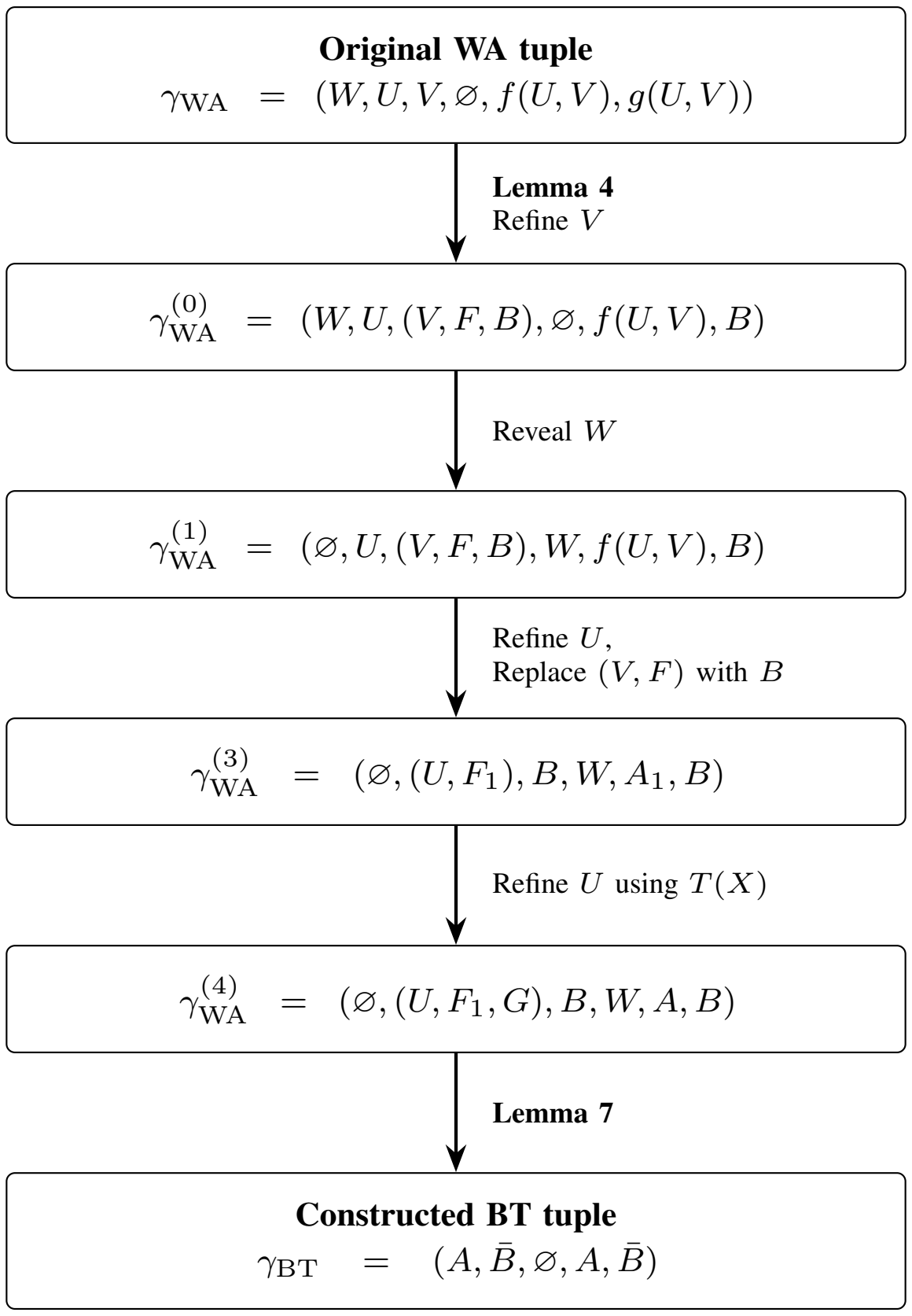

\medskip\noindent\textbf{Sketch of the Proof.}

We compare the weighted rate-distortion term of an
arbitrary WA tuple with that of a suitably constructed
BT tuple. First, we refine the second auxiliary variable
using Lemma~4 so that the reconstruction $B$ is an
accurate estimate of $Y$, and then reveal $W$ as a
time-sharing random variable. Next, we refine the first
auxiliary variable by introducing $F_1$ and replace the
second auxiliary variable by $B$. The resulting
reconstruction $A_1$ depends only on $(U,F_1,W)$.
We further refine the first auxiliary variable by
introducing $G$ according to the conditional-law class
$T(X)$, so that the posterior distribution of $X$ is
concentrated around the reconstruction $A$ and that of
$T(X)$ is concentrated around $T(A)$ with an error
probability exponentially small in $1/r$.
Finally, we construct a BT product channel by averaging
the two reconstruction kernels separately over $W$,
preserving both distortions. Lemma~8 controls the
information cost incurred by revealing $W$, while
Lemma~7 bounds the information-cost difference between
the refined WA tuple and the constructed BT tuple.
By combining these bounds and choosing the constants
appropriately, we show that the overall weighted
rate-distortion term is non-increasing.
As illustrated in Fig.~3, our objective is to establish
\begin{equation}
    \mathcal L_{\mathrm{BT}}(\gamma_{\mathrm{BT}})
    \leq \mathcal L_{\mathrm{WA},S}(\gamma_{\mathrm{WA}}^{(0)})
    \leq \mathcal L_{\mathrm{WA},S}(\gamma_{\mathrm{WA}}).
\end{equation}

\begin{proof}
    Fix the remote source $S$ defined above,
which satisfies the Markov chain
$X-T-S-Y$.
The remote source $S$ remains fixed
throughout the proof.
The channel radius $\delta$ is chosen
subsequently and independently of the
approximation parameter used to construct $S$. For any WA tuple $(W,U,V,Q,f(U,V,Q),g(U,V,Q))$, fix a time-sharing value $Q=q$ and suppress the time-sharing random variable $Q$. All constants below depend only on the source $(X,Y)$,
remote source $S$ and the distortion measures $d_X(\cdot,\cdot)$ and $d_Y(\cdot,\cdot)$. In the following steps, we transform the WA tuple $(W,U,V,\varnothing,f(U,V),g(U,V))$ into a BT tuple, and the variations of the weighted rate-distortion term caused by the transformations are evaluated in each step to show that the resulting BT tuple has a weighted rate-distortion term no larger than that of the original WA tuple.

Denote
\begin{equation}\label{eq:p2-source-constants}
 \begin{gathered}
 \rho\coloneqq\min_{x,y}\frac{p_{XY}(x,y)}{p_X(x)p_Y(y)}>0,
 \qquad L\coloneqq\max_{x,y}\frac{p_{XY}(x,y)}{p_X(x)p_Y(y)}<\infty,\\
 \theta\coloneqq\min_{s,x,y}p_{S|XY}(s|x,y)>0,
 \qquad\kappa\coloneqq\min_{s,y}p_{Y|S}(y|s)>0,\qquad
 c_0\coloneqq|\mathcal S|\theta\in(0,1].
 \end{gathered}
\end{equation}
Choose a fixed $\eta>0$ satisfying
\begin{equation}\label{eq:p2-eta-choice}
 \eta\le\min\left\{\eta_0,\frac14,
        \frac{\rho d_{X,-}}{4Ld_{X,+}}\right\},
\end{equation}
where $\eta_0$ is from Lemma~\ref{lem-two-scale}. A finite constant $C$
may be enlarged from one occurrence to the next.
The choices of the constant $\delta$, the
multiplier ratio $K$ and the upper bound $r_0$ are completed in Step~4 without dependence on the WA tuple.

\textit{Step 1}:
Applying Lemma \ref{lem-loc} with the prescribed channel
radius $\delta$ and posterior tolerance
$\varepsilon=1/2$, the WA tuple $\gamma_{\mathrm{WA}}=(W,U,V,\varnothing,f(U,V),g(U,V))$ can be transformed into another WA tuple $\gamma_{\mathrm{WA}}^{(0)}=(W,U,(V,F,B),\varnothing,f(U,V),B)$, where $F$ is a random variable with alphabet $\mathcal Y\cup\{*\}$. For the prescribed channel radius $\delta$ and
posterior tolerance $\varepsilon=1/2$, let
\begin{equation}
    \xi:=\min\left\{
        \frac{1}{2},
        \delta p_{Y,\min},
        \frac{\rho d_{Y,-}}
        {2L(d_{Y,-}+d_{Y,+})}
    \right\},
\end{equation}
where $p_{Y,\min}:=\min_{y\in\mathcal{Y}}p_Y(y)>0$,
as specified in the proof of Lemma \ref{lem-loc} in Appendix \ref{app-lem-loc}.
Then, define
\begin{align}
    &F=\left\{\begin{aligned}
        Y,\quad 1-\max_{y}p(y|V,W)> \xi,\\
        *,\quad 1-\max_{y}p(y|V,W)\leq \xi.
    \end{aligned}\right.
\end{align}
For every supported $(v,f,w)$, choose
$b(v,f,w)\in\arg\max_{y\in\mathcal{Y}}p(y|v,f,w)$
with a fixed deterministic rule for ties, and define
\begin{equation}
    B=b(V,F,W).
\end{equation}
For sufficiently large $\mu$, $\mathcal L_{\mathrm{WA},S}(\gamma_{\mathrm{WA}}^{(0)})\leq\mathcal L_{\mathrm{WA},S}(\gamma_{\mathrm{WA}})$ and 
\begin{align}
    \sup_{w,y}\sum_{b:b\neq y}p_{B|Y,W}(b|y,w)\leq \delta.
\end{align}
The corresponding weighted rate-distortion term is
\begin{align}
    &\mathcal L_{\mathrm{WA},S}(\gamma_{\mathrm{WA}}^{(0)})\nonumber\\
    &=r(I(S;U)+I(X;U|S,W))+I(S;V,F,B|U)+I(Y;V,F,B|S,W)+\lambda\mathbb E[d_X(X,f(U,V))]+\mu\mathbb E[d_Y(Y,B)]
\end{align}

Then, we reveal $W$ as a time-sharing random variable, that is, construct a WA tuple $\gamma_{\mathrm{WA}}^{(1)}=(\varnothing,U,(V,F,B),W,f(U,V),B)$. The corresponding weighted rate-distortion term is
\begin{align}
    &\mathcal L_{\mathrm{WA},S}(\gamma_{\mathrm{WA}}^{(1)})\nonumber\\
    &=r(I(S;U|W)+I(X;U|S,W))+I(S;V,F,B|U,W)+I(Y;V,F,B|S,W)+\lambda\mathbb E[d_X(X,f(U,V))]+\mu\mathbb E[d_Y(Y,B)]\\
    &=rI(X;U|W)+I(Y;V,F,B|U,W)+\lambda\mathbb E[d_X(X,f(U,V))]+\mu\mathbb E[d_Y(Y,B)].
\end{align}

The variation between $\mathcal L_{\mathrm{WA},S}(\gamma_{\mathrm{WA}}^{(0)})$ and $\mathcal L_{\mathrm{WA},S}(\gamma_{\mathrm{WA}}^{(1)})$ can be expressed as
\begin{align}
&\mathcal L_{\mathrm{WA},S}(\gamma_{\mathrm{WA}}^{(1)})-\mathcal L_{\mathrm{WA},S}(\gamma_{\mathrm{WA}}^{(0)})\nonumber\\
&=r(I(X;U|W)-I(S;U)-I(X;U|S,W))+I(Y;V,F,B|U,W)-I(S;V,F,B|U)-I(Y;V,F,B|S,W)\\
&=rI(S;W|U)-I(W;B|U)+I(W;B|S,U)+I(S;V,F,B|U,W,B)-I(S;V,F,B|U,B). \label{eq:reveal}
\end{align}

Then, we give two upper bounds for
$I(W;B|S,U)$ and $I(S;V,F|U,W,B)$.
Since $U\leftrightarrow(S,W)\leftrightarrow B$
forms a Markov chain, we have
\begin{align}
    I(W;B|S,U)
    &= I(U,W;B|S)-I(U;B|S) \notag\\
    &= I(W;B|S)+I(U;B|S,W)
       -I(U;B|S) \notag\\
    &= I(W;B|S)-I(U;B|S) \notag\\
    &\leq I(W;B|S).
\end{align}
Denote
\begin{align}
    \bar K(b|y)
    &:=\sum_w p_W(w)p_{B|Y,W}(b|y,w),\\
    V_B
    &:=\sum_w p_W(w)\sum_{b,y}
    \left(
        p_{B|Y,W}(b|y,w)-\bar K(b|y)
    \right)^2.
\end{align}
Here and below, the summations over $w$ are
restricted to the support of $W$.
Since $W$ is independent of $(S,X,Y)$ and
$B\leftrightarrow(Y,W)\leftrightarrow S$
forms a Markov chain, we have
\begin{align}
    p_{B|S,W}(b|s,w)
    &=\sum_y p_{Y|S}(y|s)
        p_{B|Y,W}(b|y,w),\\
    p_{B|S}(b|s)
    &=\sum_y p_{Y|S}(y|s)\bar K(b|y).
\end{align}
From the construction of $B$ in Lemma 4,
$p_{B|Y,W}(b|b,w)\geq 1-\delta$.
Thus,
\begin{align}
    p_{B|S}(b|s)
    &\geq p_{Y|S}(b|s)\bar K(b|b) \notag\\
    &\geq (1-\delta)\kappa,
\end{align}
where
$\kappa=\min_{s,y}p_{Y|S}(y|s)>0$
since $p_{SXY}$ has full support.
Consequently,
\begin{align}
    &I(W;B|S) \notag\\
    &=\sum_{s,w}p_S(s)p_W(w)
    D\left(
        p_{B|S,W}(\cdot|s,w)
        \middle\|
        p_{B|S}(\cdot|s)
    \right) \notag\\
    &\overset{(a)}{\leq}
    \frac{1}{(1-\delta)\kappa}
    \sum_{s,w}p_S(s)p_W(w)
    \sum_b
    \left(
        p_{B|S,W}(b|s,w)
        -p_{B|S}(b|s)
    \right)^2 \notag\\
    &=\frac{1}{(1-\delta)\kappa}
    \sum_{s,w}p_S(s)p_W(w)
    \sum_b
    \left(
        \sum_y p_{Y|S}(y|s)
        \left(
            p_{B|Y,W}(b|y,w)-\bar K(b|y)
        \right)
    \right)^2 \notag\\
    &\overset{(b)}{\leq}
    \frac{1}{(1-\delta)\kappa}
    \sum_{s,w,b,y}
    p_S(s)p_W(w)p_{Y|S}(y|s) \notag\\
    &\qquad\qquad\qquad\cdot
    \left(
        p_{B|Y,W}(b|y,w)-\bar K(b|y)
    \right)^2 \notag\\
    &\overset{(c)}{\leq}
    \frac{1}{(1-\delta)\kappa}
    \sum_{w,b,y}p_W(w)
    \left(
        p_{B|Y,W}(b|y,w)-\bar K(b|y)
    \right)^2 \notag\\
    &=\frac{V_B}{(1-\delta)\kappa},
\end{align}
where (a) follows from the inequality
$D(p\|q)\leq\sum_i(p_i-q_i)^2/q_i$
for strictly positive $q$, (b) follows from
Jensen's inequality, and (c) follows from
$\sum_s p_S(s)p_{Y|S}(y|s)=p_Y(y)\leq 1$.
Therefore,
\begin{equation}
    I(W;B|S,U)
    \leq\frac{V_B}{(1-\delta)\kappa}.
\end{equation}

Recall $\theta=\min_{s,x,y}p_{S|X,Y}(s|x,y)>0$ because the source $(S,X,Y)$ is full-support.
For every supported $(y,u,w,b)$, we have
\begin{align}
    p(s|y,u,w,b)
    &=p(s|y,u,w)\label{eq-pro2-step1-bound2-markov1}\\
    &=\sum_x p(s,x|y,u,w)\\
    &=\sum_x p(s|x,y)p(x|y,u,w)\label{eq-pro2-step1-bound2-markov2}\\
    &\geq\theta\sum_x p(x|y,u,w)
    =\theta,
\end{align}
where \eqref{eq-pro2-step1-bound2-markov1} follows from the Markov
chain $S\leftrightarrow(Y,U,W)\leftrightarrow B$,
and \eqref{eq-pro2-step1-bound2-markov2} follows from the distribution of WA
tuples.
Since $p_{SXY}$ is strictly positive,
we have $0<|\mathcal{S}|\theta\leq1$.
If $|\mathcal{S}|\theta=1$, then
\[
    p(s|x,y)=\frac{1}{|\mathcal{S}|}
\]
for every $(s,x,y)$, which implies that
$S$ is independent of $(X,Y)$.
Together with the Markov chain $X-S-Y$,
this would imply that $X$ and $Y$ are
independent, contradicting the assumption
of Proposition~\ref{prop:endpoint-ratio}.
Hence,
\[
    0<|\mathcal{S}|\theta<1.
\]

Therefore, the conditional probability
$p(s|y,u,w)$ can be decomposed as
\begin{equation}
    p(s|y,u,w)
    =
    \theta+
    (1-|\mathcal{S}|\theta)R_{u,w}(s|y),
\end{equation}
where
\begin{equation}
    R_{u,w}(s|y)
    :=
    \frac{p(s|y,u,w)-\theta}
    {1-|\mathcal{S}|\theta}.
\end{equation}
By the definition of $\theta$ and the
preceding lower bound,
\[
    R_{u,w}(s|y)\geq0
\]
for every $s\in\mathcal{S}$, and
\[
    \sum_{s\in\mathcal{S}}R_{u,w}(s|y)=1.
\]
Hence $R_{u,w}(\cdot|y)$ is a valid
conditional distribution, and the conditional distribution $p(s|y,u,w)$ can be simulated by defining a Bernoulli random variable $E$.
\begin{align}
    \left\{\begin{aligned}
        &P\{E=1\}=|\mathcal S|\theta,\\
        &P\{E=0\}=1-|\mathcal S|\theta,
    \end{aligned}\right.
\end{align}
and $E$ is independent of $(Y,U,V,F,W,B)$. Then $\tilde S$ is produced by
\begin{align}
    \tilde S=\left\{\begin{aligned}
        &S_0\sim \mathrm{Unif}(\mathcal S), \text{ when }E=1,\\
        &S_1\sim R_{u,w}(s|y), \text{ when }E=0.
    \end{aligned}\right.
\end{align}
Because $p_{\tilde S|Y,U,W}(s|y,u,w)=p_{S|Y,U,W}(s|y,u,w)$ and $\tilde S$ is independent of $(V,F,B)$ given $(Y,U,W)$, the joint distribution of $(S,Y,U,V,F,W,B)$ and $(\tilde S,Y,U,V,F,W,B)$ are the same.
\begin{align}
    I(S;V,F|U,W,B)=&I(\tilde S;V,F|U,W,B)\\
    \leq&I(\tilde S,E;V,F|U,W,B)\\
    =&I(E;V,F|U,W,B)+I(\tilde S;V,F|E,U,W,B)\\
    =&|\mathcal S|\theta I(\tilde S;V,F|E=1,U,W,B)+(1-|\mathcal S|\theta)I(\tilde S;V,F|E=0,U,W,B)\\
    \leq&(1-|\mathcal S|\theta)I(Y;V,F|E=0,U,W,B)\label{eq-pro2-step1-bound2-markov3}\\
    =&(1-|\mathcal S|\theta)I(Y;V,F|U,W,B),
\end{align}
where \eqref{eq-pro2-step1-bound2-markov3} is from the Markov chain $\tilde S\leftrightarrow(Y,U,W,B)\leftrightarrow(V,F)$ given $E=0$.

Thus, the variation of weighted rate-distortion term can be upper bounded by
\begin{align}
    &\mathcal L_{\mathrm{WA},S}(\gamma_{\mathrm{WA}}^{(1)})-\mathcal L_{\mathrm{WA},S}(\gamma_{\mathrm{WA}}^{(0)})\nonumber\\
    &\leq rI(S;W|U)-I(W;B|U)+\frac{V_B}{(1-\delta)\kappa}+(1-|\mathcal S|\theta)I(Y;V,F|U,W,B)-I(S;V,F|U,B).
\end{align}

\textit{Step 2}:
Transform the WA tuple $\gamma_{\mathrm{WA}}^{(1)}$ into $\gamma_{\mathrm{WA}}^{(2)}=(\varnothing,(U,F_1),(V,F,B),W,A_1,B)$, where
\begin{align}
    &F_1=\left\{\begin{aligned}
        &X,1-\max_x p(x|U,W)>\eta,\\
        &*,1-\max_x p(x|U,W)\leq\eta.
    \end{aligned}\right.
\end{align}
For every supported $(u,f_1,w)$, choose
$a_1(u,f_1,w)\in
\arg\max_{x\in\mathcal{X}}p(x|u,f_1,w)$
with a fixed deterministic rule for ties, and define
\begin{equation}
    A_1=a_1(U,F_1,W).
\end{equation}
By the construction of $F_1$, we have
$a_1(u,f_1,w)=f_1$ when $f_1\in\mathcal{X}$.
Moreover, when $1-\max_x p(x|u,w)\leq\eta$,
\begin{equation*}
    a_1(u,*,w)\in
    \arg\max_{x\in\mathcal{X}}p(x|u,w).
\end{equation*}
% Replacing the reconstruction $\hat X=f(U,V)$ with $\hat X=A_1$, the variation of distortion measure is
% \begin{align}
%     G_X\coloneqq&\mathbb E[d_X(X,A_1)]-\mathbb E[d_X(X,f(U,V))]\\
%     =&P\{F_1=X\}\mathbb E[d_X(X,A_1)-d_X(X,f(U,V))|F_1=X]+P\{F_1=*\}\mathbb E[d_X(X,A_1)-d_X(X,f(U,V))|F_1=*]\label{eq-pro2-step2-bound1-distortion}
% \end{align}
Replacing the reconstruction $\hat{X}=f(U,V)$
with $\hat{X}=A_1$, define
\begin{align}
    G_X
    &:=\mathbb{E}[d_X(X,A_1)]
        -\mathbb{E}[d_X(X,f(U,V))].
\end{align}
Denote
\begin{align*}
    \mathcal{H}
    &:=\left\{1-\max_x p(x|U,W)>\eta\right\},\\
    \Delta_X
    &:=d_X(X,A_1)-d_X(X,f(U,V)).
\end{align*}
Then,
\begin{equation}
    G_X
    =\mathbb{E}[\Delta_X\mathbf{1}_{\mathcal{H}}]
    +\mathbb{E}[\Delta_X\mathbf{1}_{\mathcal{H}^c}].\label{eq-pro2-step2-bound1-distortion}
\end{equation}
% For the first term in \eqref{eq-pro2-step2-bound1-distortion},
% \begin{align}
%     &P\{F_1=X\}\mathbb E[d_X(X,A_1)-d_X(X,f(U,V))|F_1=X]\\
%     =&-P\{F_1=X\}\mathbb E[d_X(X,f(U,V))|F_1=X]\\
%     =&-\sum_{u,w:1-\max_xp(x|u,w)>\eta}p(u,w)\mathbb E[d_X(X,f(U,V))|U=u,W=w]\\
%     \leq&-\sum_{1-\max_xp(x|u,w)>\eta}p(u,w)d_{X,-}P\{X\neq f(U,V)|U=u,W=w\}\\
%     =&-\sum_{1-\max_xp(x|u,w)>\eta}p(u,w)d_{X,-}\sum_{x,v}p(x,v|u,w)\textbf{1}\{x\neq f(u,v)\}\label{eq-pro2-step2-bound1-distortion-term1}
% \end{align}
For the first term in \eqref{eq-pro2-step2-bound1-distortion}, since $A_1=X$
on $\mathcal{H}$ and $d_X(x,x)=0$, we have
\begin{align}
    &\mathbb{E}[\Delta_X\mathbf{1}_{\mathcal{H}}]\\
    &=-\mathbb{E}
    [d_X(X,f(U,V))\mathbf{1}_{\mathcal{H}}]\\
    &=-\sum_{\substack{
        u,w:\\
        1-\max_x p(x|u,w)>\eta}}
        p(u,w)
        \mathbb{E}[d_X(X,f(U,V))|U=u,W=w]\\
    &\leq-\sum_{\substack{
        u,w:\\
        1-\max_x p(x|u,w)>\eta}}
        p(u,w)d_{X,-}
        \mathbb{P}\{X\neq f(U,V)|U=u,W=w\}\\
    &=-\sum_{\substack{
        u,w:\\
        1-\max_x p(x|u,w)>\eta}}
        p(u,w)d_{X,-}
        \sum_{x,v}p(x,v|u,w)
        \mathbf{1}\{x\neq f(u,v)\}.\label{eq-pro2-step2-bound1-distortion-term1}
\end{align}
% Considering the Markov chains $V\leftrightarrow(Y,W)\leftrightarrow X$, $Y\leftrightarrow X\leftrightarrow W$ and $V\leftrightarrow(X,W)\leftrightarrow U$,
% \begin{align}
%     p(x,v|u,w)=&p(x|u,w)p(v|x,u,w)\\
%     =&p(x|u,w)p(v|x,w)\\
%     =&p(x|u,w)\sum_yp(v,y|x,w)\\
%     =&p(x|u,w)\sum_yp(v|y,w)p(y|x)\\
%     \geq&p(x|u,w)\sum_yp(v|y,w)\rho p(y)\\
%     =&\rho p(x|u,w)p(v|w)
% \end{align}
By the joint distribution of the WA tuple,
for every supported $(u,w)$ and every $(x,v)$,
\begin{align}
    p(x,v|u,w)
    &=p(x|u,w)p(v|x,w)\\
    &=p(x|u,w)
        \sum_y p(v|y,w)p(y|x)\\
    &\geq p(x|u,w)
        \sum_y p(v|y,w)\rho p(y)\\
    &=\rho p(x|u,w)p(v|w).
\end{align}
Substituting into \eqref{eq-pro2-step2-bound1-distortion-term1}, we have
\begin{align}
    &\mathbb{E}[\Delta_X\mathbf{1}_{\mathcal{H}}]\\
    \leq&-\sum_{1-\max_xp(x|u,w)>\eta}p(u,w)d_{X,-}\rho\sum_{x,v}p(x|u,w)p(v|w)\textbf{1}\{x\neq f(u,v)\}\\
    =&-\sum_{1-\max_xp(x|u,w)>\eta}p(u,w)d_{X,-}\rho\sum_{v}p(v|w)\sum_xp(x|u,w)\textbf{1}\{x\neq f(u,v)\}\\
    =&-\sum_{1-\max_xp(x|u,w)>\eta}p(u,w)d_{X,-}\rho\sum_{v}p(v|w)(1-p(f(u,v)|u,w))\\
    \leq&-\sum_{1-\max_xp(x|u,w)>\eta}p(u,w)d_{X,-}\rho\sum_{v}p(v|w)\eta\\
    =&-d_{X,-}\rho\eta P\{\mathcal{H}\}\label{eq-pro2-step2-bound1-distortion-part1-bound1}
\end{align}
% And pointwise zero-diagonal distortion gives another upper bound $-d_{X,-}P\{A_1\neq f(U,V),F_1=X\}$. Thus, the first term can be upper bounded by $-d_{X,-}\rho\eta P\{1-\max_xp(x|U,W)>\eta\}/2-d_{X,-}P\{A_1\neq f(U,V),F_1=X\}/2$.
The zero-diagonal distortion condition also gives
\begin{equation*}
    \mathbb{E}[\Delta_X\mathbf{1}_{\mathcal{H}}]
    \leq-d_{X,-}
    P\{A_1\neq f(U,V),\mathcal{H}\}.
\end{equation*}
Combining this bound with \eqref{eq-pro2-step2-bound1-distortion-part1-bound1}, we obtain
\begin{equation*}
    \mathbb{E}[\Delta_X\mathbf{1}_{\mathcal{H}}]
    \leq
    -\frac{d_{X,-}\rho\eta}{2}P(\mathcal{H})
    -\frac{d_{X,-}}{2}
    P\{A_1\neq f(U,V),\mathcal{H}\}.
\end{equation*}

For the second term in \eqref{eq-pro2-step2-bound1-distortion},
\begin{align}
    &\mathbb{E}[\Delta_X\mathbf{1}_{\mathcal{H}^c}]\\
    =&\sum_{\substack{u,v,w:\\1-\max_xp(x|u,w)\leq\eta,\\f(u,v)\neq a_1(u,*,w)}}p(u,v,w)(\mathbb E[d_X(X,A_1)|W=w,V=v,U=u]-\mathbb E[d_X(X,f(U,V))|W=w,V=v,U=u])\\
    \leq&\sum_{\substack{u,v,w:\\1-\max_xp(x|u,w)\leq\eta,\\f(u,v)\neq a_1(u,*,w)}}p(u,v,w)(d_{X,+}P\{X\neq A_1|W=w,V=v,U=u\}-d_{X,-}P\{X\neq f(U,V)|W=w,V=v,U=u\})\\
    \leq&\sum_{\substack{u,v,w:\\1-\max_xp(x|u,w)\leq\eta,\\f(u,v)\neq a_1(u,*,w)}}p(u,v,w)(d_{X,+}P\{X\neq A_1|W=w,V=v,U=u\}-d_{X,-}P\{X=A_1|W=w,V=v,U=u\})\label{eq-pro2-step2-bound1-distortion-term2}
\end{align}
% From the Markov chains $V\leftrightarrow(Y,W)\leftrightarrow X$ and $Y\leftrightarrow X\leftrightarrow W$, and the definition of $\rho$ and $L$, we have $p(v|x,w)=\sum_yp(v|y,w)p(y|x)$ and $\rho p(y)\leq p(y|x)\leq Lp(y)$. Combining these two inequalities and summing over $y$, we obtain $\rho p(v|w)\leq p(v|x,w)\leq Lp(v|w)$.
% \begin{align}
%     p(x|u,v,w)=&\frac{p(x,u,v,w)}{p(u,v,w)}\\
%     =&\frac{p(x,u,w)p(v|x,u,w)}{p(u,v,w)}\\
%     =&\frac{p(x|u,w)p(v|x,w)}{p(v|u,w)}\\
%     \leq&\frac{p(x|u,w)Lp(v|w)}{\sum_{x'}p(x'|u,w)p(v|x',w)}\\
%     \leq&\frac{p(x|u,w)Lp(v|w)}{\sum_{x'}p(x'|u,w)\rho p(v|w)}\\
%     =&\frac{Lp(x|u,w)}{\rho}
% \end{align}
By the definitions of $\rho$ and $L$ in \eqref{eq:p2-source-constants},
we have
\[
    \rho p(y)\leq p(y|x)\leq Lp(y).
\]
Since
$p(v|x,w)=\sum_y p(v|y,w)p(y|x)$,
it follows that
\[
    \rho p(v|w)
    \leq p(v|x,w)
    \leq Lp(v|w)
\]
for every $x\in\mathcal{X}$ and every supported
$w$. For every supported $(u,v,w)$ and every
$x\in\mathcal{X}$, Bayes' rule and the distribution of WA tuple give
\begin{align}
    p(x|u,v,w)
    &=\frac{p(x,v|u,w)}{p(v|u,w)}\\
    &=\frac{p(x|u,w)p(v|x,w)}
    {\sum_{x'}p(x'|u,w)p(v|x',w)}\\
    &\leq
    \frac{Lp(x|u,w)p(v|w)}
    {\rho p(v|w)\sum_{x'}p(x'|u,w)}\\
    &=\frac{L}{\rho}p(x|u,w).
\end{align}
Then, when $1-\max_xp(x|u,w)\leq\eta$,
\begin{align}
    &P\{X\neq A_1|U=u,V=v,W=w\}\\
    =&\sum_{x\neq a_1(u,*,w)}p(x|u,v,w)\\
    \leq&\frac{L}{\rho}\sum_{x\neq a_1(u,*,w)}p(x|u,w)\\
    \leq&\frac{L}{\rho}\eta.
\end{align}
Selecting $\eta\leq\frac{\rho d_{X,-}}{4Ld_{X,+}}$ and substituting into \eqref{eq-pro2-step2-bound1-distortion-term2},
\begin{align}
    &\mathbb{E}[\Delta_X\mathbf{1}_{\mathcal{H}^c}]\\
    \leq&\sum_{\substack{u,v,w:\\1-\max_xp(x|u,w)\leq\eta,\\f(u,v)\neq a_1(u,*,w)}}p(u,v,w)\left(\frac{L}{\rho}d_{X,+}\eta-d_{X,-}+\frac{L}{\rho}d_{X,-}\eta\right)\\
    \leq&-\sum_{\substack{u,v,w:\\1-\max_xp(x|u,w)\leq\eta,\\f(u,v)\neq a_1(u,*,w)}}p(u,v,w)\frac{d_{X,-}}{2}\\
    \leq&-\frac{d_{X,-}}{2}P\{A_1\neq f(U,V), F_1=*\}
\end{align}
The variation of the corresponding weighted sum-rate is 
\begin{align}
    &rI(X;U,F_1|W)+I(Y;V,F,B|U,F_1,W)-rI(X;U|W)-I(Y;V,F,B|U,W)\\
    =&rI(X;F_1|U,W)-I(F_1;V,F,B|U,W)+I(F_1;V,F,B|U,Y,W)\\
    =&rH(F_1|U,W)-I(F_1;V,F,B|U,W)\\
    =&r\sum_{\substack{u,w:\\1-\max_xp(x|u,w)>\eta}}p(u,w)H(F_1|U=u,W=w)-I(F_1;V,F,B|U,W)\label{eq-pro2-step2-bound1-distortion-term2-2}\\
    \leq&rP\{\mathcal{H}\}\log|\mathcal X|-I(F_1;V,F,B|U,W),
\end{align}
where \eqref{eq-pro2-step2-bound1-distortion-term2-2} follows because $F_1$ is deterministic when $1-\max_xp(x|u,w)\leq\eta$. Selecting $K\geq2\log|\mathcal X|/(d_{X,-}\rho\eta)$, when $\lambda\geq Kr$, the variation of weighted rate-distortion term
\begin{align}
    &\mathcal L_{\mathrm{WA},S}(\gamma_{\mathrm{WA}}^{(2)})-\mathcal L_{\mathrm{WA},S}(\gamma_{\mathrm{WA}}^{(1)})\nonumber\\
    &\leq rP\{\mathcal{H}\}\log|\mathcal X|-I(F_1;V,F,B|U,W)+\lambda G_X\\
    &\leq rP\{\mathcal{H}\}\log|\mathcal X|-I(F_1;V,F,B|U,W)-\lambda \frac{d_{X,-}}{2}\rho\eta P\{\mathcal{H}\}-\lambda \frac{d_{X,-}}{2}P\{A_1\neq f(U,V)\}\\
    &\leq-I(F_1;V,F,B|U,W)-\frac{\lambda d_{X,-}}{2}P\{A_1\neq f(U,V)\}.
\end{align}

Then, we replace $(V,F,B)$ with $B$, and get the tuple $\gamma_{\mathrm{WA}}^{(3)}=(\varnothing,(U,F_1),B,W,A_1,B)$. The variation of the weighted rate-distortion term is
\begin{align}
    &\mathcal L_{\mathrm{WA},S}(\gamma_{\mathrm{WA}}^{(3)})-\mathcal L_{\mathrm{WA},S}(\gamma_{\mathrm{WA}}^{(2)})=I(Y;B|U,F_1,W)-I(Y;V,F,B|U,F_1,W)=-I(Y;V,F|U,F_1,W,B)
\end{align}

Denote $a_0=d_{X,-}/4$, $m_F=P\{A_1\neq\hat X\}$. Combining above results, with $V_0=(V,F,B)$,
\begin{align}
    \mathcal L_{\mathrm{WA},S}(\gamma_{\mathrm{WA}}^{(3)})-\mathcal L_{\mathrm{WA},S}(\gamma_{\mathrm{WA}}^{(0)})
    % \leq&rI(S;W|U)-I(W;B|U)+\frac{V_B}{(1-\delta)\kappa}+(1-|\mathcal X|\theta)I(Y;V,F|U,W,B)-I(S;V,F|U,B)-I(F_1;V,F|U,W)\\&-\frac{\lambda d_{X,-}}{2}P\{A_1\neq f(U,V)\cap F_1=*\}+I(Y;V,F|U,F_1,W)-I(Y;B|U,F_1,W)\\
    \leq rI(S;W|U)-I(W,F_1;B|U)+CV_B-M_S-c_0M_Y-a_0\lambda P(A_1\neq\hat X).
\end{align}

\textit{Step 3}:
Write $Z_1=(U,W,F_1)$. For a supported $z_1$, put
\[
 t_0=T(A_1(z_1)),\qquad
 e(z_1)=P\{T(X)\ne t_0|Z_1=z_1\}\le\eta.
\]
The distinct class rows have separation
\begin{equation}\label{eq:p2-class-separation}
 \sigma=\min_{t\ne t'}
 \|p_{Y|T=t}-p_{Y|T=t'}\|_2>0.
\end{equation}
Choose a preliminary radius
$0<\delta_*\le\min\{\delta_0,1/2,\sigma/8\}$,
and in the following restrict $\delta\le\delta_*$.
The bound $\|p_{Y|T=t}K_w-p_{Y|T=t}\|_2\le2\delta$
then shows that the corresponding $B$ rows have separation
at least $\sigma/2$, uniformly in $w$.

% At a fixed $z_1$, consider the tentative label that is
% $\star$ on $T(X)=t_0$ and is $X$ otherwise. Its entropy is
% at most
% \[
%  h(e(z_1))+e(z_1)\log(|\mathcal X|-1)
%  \le e(z_1)\log\frac{\mathrm e|\mathcal X|}{e(z_1)},
% \]
% where $h$ is the binary entropy, the right-hand side is defined to be zero at $e(z_1)=0$ by continuity and $\mathrm e=\exp(1)$.
% The default output law is $p_{Y|T=t_0}K_w$, and each
% nondefault output law is a row from another class. Pinsker's
% inequality and the variance identity for a finite mixture give
Define a tentative refinement variable
\begin{equation*}
    \widetilde{G}:=
    \begin{cases}
        X, & T(X)\neq T(A_1),\\
        \star, & T(X)=T(A_1).
    \end{cases}
\end{equation*}
For every supported $z_1$, we have
\begin{equation*}
    P\{\widetilde{G}\neq\star|Z_1=z_1\}
    =e(z_1).
\end{equation*}
Consequently,
\begin{align*}
    H(\widetilde{G}|Z_1=z_1)
    &\leq h(e(z_1))
        +e(z_1)\log(|\mathcal{X}|-1)\\
    &\leq e(z_1)\log
        \frac{\mathrm e|\mathcal{X}|}{e(z_1)},
\end{align*}
where $h$ is the binary entropy function and the
right-hand side is defined to be zero at
$e(z_1)=0$ by continuity.
The default output law is $p_{Y|T=t_0}K_w$,
and each nondefault output law is a row from
another class. Pinsker's inequality and the variance
identity for a finite mixture give
\begin{equation}\label{eq:p2-class-gain}
 \begin{split}
 I(\widetilde G;B|Z_1=z_1)
 &\ge\frac14\sum_{\tilde g,\tilde g'}p(\tilde g|z_1)p(\tilde g'|z_1)
          \|p_{B|\tilde g,z_1}-p_{B|\tilde g',z_1}\|_2^2\\
 &\ge\frac12(1-e(z_1))e(z_1)(\sigma/2)^2
 \ge g_0e(z_1),\qquad g_0:=\sigma^2/16,
 \end{split}
\end{equation}
where the summation is restricted to the support
of $\widetilde{G}$ given $Z_1=z_1$.
The last inequality follows from
$e(z_1)\leq\eta\leq 1/2$.
The estimate is also valid at $e(z_1)=0$.

For $r>0$, define
\begin{equation}\label{eq:p2-exponential-radius}
 \varepsilon_r=\mathrm e|\mathcal X|\exp\{-g_0/(2r)\}.
\end{equation}
Use the actual refinement
\begin{equation}\label{eq:p2-class-refinement}
 G=\begin{cases}
 X,& e(Z_1)>\varepsilon_r\ \text{and}\ T(X)\ne T(A_1),\\
 \star,&\text{otherwise},
 \end{cases}
 \qquad
 A=\begin{cases}G,&G\ne\star,\\A_1,&G=\star.\end{cases}
\end{equation}
For every supported $z_1$ with
$e(z_1)>\varepsilon_r$, we have
$G=\widetilde{G}$ given $Z_1=z_1$.
Hence,
\begin{align*}
    rH(G|Z_1=z_1)
    &=rH(\widetilde{G}|Z_1=z_1)\\
    &\leq re(z_1)\log
        \frac{\exp(1)|\mathcal{X}|}{e(z_1)}\\
    &\leq re(z_1)\log
        \frac{\exp(1)|\mathcal{X}|}{\varepsilon_r}\\
    &=\frac{g_0}{2}e(z_1)\\
    &\leq\frac{1}{2}
        I(\widetilde{G};B|Z_1=z_1)\\
    &=\frac{1}{2}I(G;B|Z_1=z_1),
\end{align*}
where the last inequality follows from \eqref{eq:p2-class-gain}.
For every supported $z_1$ with
$e(z_1)\leq\varepsilon_r$, the variable $G$
is deterministic given $Z_1=z_1$, so that
\begin{equation*}
    H(G|Z_1=z_1)=I(G;B|Z_1=z_1)=0.
\end{equation*}
Averaging over $z_1$ yields
\begin{equation*}
    rH(G|Z_1)\leq\frac{1}{2}I(G;B|Z_1).
\end{equation*}
Put
$Z=(Z_1,G)$. If refinement occurs, the default label reveals
the class $t_0$, while a nondefault label reveals $X$ itself.
If refinement does not occur, the old posterior is unchanged.
Thus, on every supported state,
\begin{equation}\label{eq:p2-final-localization}
 p_{X|Z}(A|Z)\ge1-\eta,
 \qquad p_{T|Z}(T(A)|Z)\ge1-\varepsilon_r.
\end{equation}
In the refined default case, the first inequality follows from
$p(A_1|z_1,T=t_0)=p(A_1|z_1)/(1-e(z_1))\ge1-\eta$.

Let $\gamma_{\mathrm{WA}}^{(4)}
 =(\varnothing,(U,F_1,G),B,W,A,B)$ and
$m_G=P\{A\ne A_1\}$. Whenever $A\ne A_1$, the new
reconstruction equals $X$, so the distortion saving is at
least $d_{X,-}m_G$. The exact information change is
$rH(G|Z_1)-I(G;B|Z_1)$, and hence
\begin{equation}\label{eq:p2-class-cost}
 \mathcal L_{\mathrm{WA},S}(\gamma_{\mathrm{WA}}^{(4)})-\mathcal L_{\mathrm{WA},S}(\gamma_{\mathrm{WA}}^{(3)})
 \le-\tfrac12 I(G;B|Z_1)-\lambda d_{X,-}m_G.
\end{equation}
For $m=P\{A\ne\widehat X\}\le m_F+m_G$, use
$a_0\le d_{X,-}$ and
$I(Z;B|U)=I(W,F_1;B|U)+I(G;B|Z_1)$ to obtain
\begin{equation}\label{eq:p2-L4-bound}
 \begin{split}
 \mathcal L_{\mathrm{WA},S}(\gamma_{\mathrm{WA}}^{(4)})-\mathcal L_{\mathrm{WA},S}(\gamma_{\mathrm{WA}}^{(0)})
 \le rI(S;W|U)-\tfrac12 I(Z;B|U)+CV_B-M_S-c_0M_Y-a_0\lambda m.
 \end{split}
\end{equation}

\textit{Step 4}: Apply Lemmas \ref{lem-two-scale} and \ref{lem-p2-condimutual} and choose the constants.
Retain the refined auxiliary $V_0=(V,F,B)$ as an analysis variable, although it is no longer used by the decoder. Lemma~\ref{lem-p2-condimutual}
applies to the joint law of all the constructed variables.
Define $V_X,V_T$ as in Lemma~\ref{lem-two-scale}. Substitution
of~\eqref{eq:p2-routing} into~\eqref{eq:p2-L4-bound} gives
\begin{equation}\label{eq:p2-routing-substitution}
 \begin{split}
 \mathcal L_{\mathrm{WA},S}(\gamma_{\mathrm{WA}}^{(4)})-\mathcal L_{\mathrm{WA},S}(\gamma_{\mathrm{WA}}^{(0)})
 \le (r-\tfrac12)I(Z;B|U)+(r-1)M_S+(r-c_0)M_Y+(Cr-a_0\lambda)m+CrV_T+rJ+CV_B.
 \end{split}
\end{equation}
Increase the fixed $K$ so that it satisfies
$K\geq2\log|\mathcal X|/(d_{X,-}\rho\eta)$ and $a_0K\ge C$, and restrict
$r\le\min\{1/4,c_0/2\}$. For $\lambda\ge Kr$,
\begin{equation}\label{eq:p2-cumulative-loss}
 \mathcal L_{\mathrm{WA},S}(\gamma_{\mathrm{WA}}^{(4)})-\mathcal L_{\mathrm{WA},S}(\gamma_{\mathrm{WA}}^{(0)})\le CrV_T+rJ+CV_B.
\end{equation}

Since $W$ is a component of $Z$, $S\perp W$, and
$Z\perp Y\mid(S,W)$,
\begin{equation}\label{eq:p2-base-identity}
 \begin{split}
 \mathcal L_{\mathrm{WA},S}(\gamma_{\mathrm{WA}}^{(4)})
 &=B_{r,S}^{\mathrm{WA}}(Z,B,W)
           +\lambda\mathbb E d_X(X,A)+\mu\mathbb E d_Y(Y,B)\\
 &=rI(X;Z)+I(Y;B|Z)
           +\lambda\mathbb E d_X(X,A)+\mu\mathbb E d_Y(Y,B).
 \end{split}
\end{equation}
Apply Lemma 7 with $\varepsilon=\varepsilon_r$.
Under the comparison law in Lemma 7,
the marginal distribution induced by
$A=A(Z)$ gives the BT test channel
\begin{equation}
    p_{\mathrm{BT}}(a,\bar{b}|x,y)
    =
    p_{A|X}(a|x)\bar{K}(\bar{b}|y),
    \label{eq:p2-final-product}
\end{equation}
with
\begin{equation}
    p_{A|X}(a|x)
    =
    \sum_{z:A(z)=a}p_{Z|X}(z|x).
\end{equation}
Denote the corresponding BT tuple by
\[
    \gamma_{\mathrm{BT}}
    =
    (A,\bar{B},\varnothing,A,\bar{B}).
\]
By Lemma 7, this BT tuple preserves both
expected reconstruction distortions of
$\gamma_{\mathrm{WA}}^{(4)}$.
Consequently, by the preceding identity
for the weighted rate-distortion term,
\begin{align}
    \mathcal{L}_{\mathrm{WA},S}
    (\gamma_{\mathrm{WA}}^{(4)})
    -
    \mathcal{L}_{\mathrm{BT}}
    (\gamma_{\mathrm{BT}})
    &=
    B_{r,S}^{\mathrm{WA}}(Z,B,W)
    -
    B_r^{\mathrm{BT}}(A,\bar{B})
    \notag\\
    &=
    B_{r,S}^{\mathrm{WA}}(Z,B,W)
    -
    rI(X;A)-I(Y;\bar{B}|A).
\end{align}
Therefore, Lemma 7 gives
\begin{align}
    \mathcal{L}_{\mathrm{WA},S}
    (\gamma_{\mathrm{WA}}^{(4)})
    -
    \mathcal{L}_{\mathrm{BT}}
    (\gamma_{\mathrm{BT}})
    -rJ
    \geq
    \frac{ar}{\eta}V_X
    +
    \left(\frac{ar}{\varepsilon_r}-C\right)V_T
    +
    \left(\frac{(1-r)c}{\delta}-C\right)V_B
    -
    C\sqrt{V_BV_T}
    -C\varepsilon_r\sqrt{V_BV_X}.
    \label{eq:prop2-lemma7-comparison}
\end{align}
Combining this inequality with the preceding
upper bound on
$\mathcal{L}_{\mathrm{WA},S}
(\gamma_{\mathrm{WA}}^{(4)})
-
\mathcal{L}_{\mathrm{WA},S}
(\gamma_{\mathrm{WA}}^{(0)})$,
the term $rJ$ cancels.
Since $0<r\leq1$, after enlarging $C$
if necessary, we obtain
\begin{align}
    \mathcal{L}_{\mathrm{WA},S}
    (\gamma_{\mathrm{WA}}^{(0)})
    -
    \mathcal{L}_{\mathrm{BT}}
    (\gamma_{\mathrm{BT}})
    \geq
    \frac{ar}{\eta}V_X
    +
    \left(\frac{ar}{\varepsilon_r}-C\right)V_T
    +
    \left(\frac{(1-r)c}{\delta}-C\right)V_B
    -
    C\sqrt{V_BV_T}
    -C\varepsilon_r\sqrt{V_BV_X}.
    \label{eq:p2-final-comparison}
\end{align}
% Apply Lemma~\ref{lem-two-scale} with $\varepsilon=\varepsilon_r$.
% Its comparison channel
% \begin{equation}\label{eq:p2-final-product}
%  p_{\mathrm{BT}}(a,b|x,y)=p_{A|X}(a|x)\overline K(b|y)
% \end{equation}
% is a valid BT channel with reconstructions $A$ and
% $\overline B$, and preserves both current distortions.
% Let this BT tuple be $\gamma_{\mathrm{BT}}$.
% Subtract~\eqref{eq:p2-cumulative-loss} from the
% Lemma~\ref{lem-two-scale} comparison, retaining the $-rJ$
% on the left of~\eqref{eq:two-scale}. After enlarging $C$,
% \begin{equation}\label{eq:p2-final-comparison}
%  \begin{split}
%  \mathcal L_{\mathrm{WA},S}(\gamma_{\mathrm{WA}}^{(0)})-\mathcal L_{\mathrm{BT}}(\gamma_{\mathrm{BT}})
%  \ge\frac{ar}{\eta}V_X+
%        \left(\frac{ar}{\varepsilon_r}-C\right)V_T
%        +\left(\frac{(1-r)c}{\delta}-C\right)V_B-C\sqrt{V_BV_T}-C\varepsilon_r\sqrt{V_BV_X}.
%  \end{split}
% \end{equation}

All constants above are uniform for $\delta\le\delta_*$.
Having fixed $\eta$, $\delta_*$, and $K$, choose a fixed
$0<\delta\le\delta_*$ so small that
\begin{equation}\label{eq:p2-delta-choice}
 c/(2\delta)-C\ge1.
\end{equation}
Set $A_X=ar/\eta$ and $A_T=ar/\varepsilon_r-C$.
For $A_T>0$, Young's inequality gives
\begin{equation}\label{eq:p2-absorption}
 \begin{split}
 C\sqrt{V_BV_T}&\le\tfrac12A_TV_T+\frac{C^2}{2A_T}V_B,\\
 C\varepsilon_r\sqrt{V_BV_X}
     &\le\tfrac12A_XV_X+\frac{C^2\varepsilon_r^2}{2A_X}V_B.
 \end{split}
\end{equation}
Because $r/\varepsilon_r\to\infty$ and
$\varepsilon_r^2/r\to0$ as $r\downarrow0$, choose $r_0>0$
so that, for every $0<r\le r_0$,
\begin{equation}\label{eq:p2-r0-choice}
 \begin{gathered}
 r\le\min\{1/4,c_0/2\},\qquad
 \varepsilon_r\le\min\{\eta,\varepsilon_0\},\qquad A_T>0,\\
 \frac{C^2}{2A_T}+\frac{C^2\varepsilon_r^2}{2A_X}\le1.
 \end{gathered}
\end{equation}
Equations~\eqref{eq:p2-delta-choice}-\eqref{eq:p2-r0-choice}
make the right side of~\eqref{eq:p2-final-comparison}
nonnegative. Finally, let
\[
    \mu_0:=
    \mu_0(p_{SXY},d_Y,\delta,1/2)<\infty,
\]
where the right-hand side is the localization
threshold provided by Lemma \ref{lem-loc}.
The BT weighted rate-distortion term is then at most $\mathcal L_{\WA}(\gamma_{\WA}^{(0)})$, and hence at
most the original WA weighted rate-distortion term.

Apply the construction separately at every supported $q$.
The source law, augmentation, and all constants are the same;
only the conditional channels depend on $q$.
Use the original $Q$ as the final BT time-sharing variable
and average the comparisons over $q$. For every feasible WA
rate-distortion tuple, its penalized rate is at least the
WA lower cost used above. Taking infima therefore gives
$J_{\mathrm{BT}}\le J_{\mathrm{WA},S}$ throughout the asserted
parameter range. The opposite inequality follows from the
inclusion of the BT rate-distortion region in the WA outer
region for this fixed $S$. This proves the equality, uniformly
over auxiliary alphabets and time sharing.
\end{proof}

\subsection{$J_{\mathrm{WA},S}(r,\lambda,\mu)=J_{\mathrm{BT}}(r,\lambda,\mu)$ When Conditional Distributions $p_{Y|X}(\cdot|x)$ Are Pairwise Distinct}

The last proposition handles the case in which the conditional distributions $p_{Y|X}(\cdot|x)$ are pairwise distinct for $x\in\mathcal X$. In this case, if $r$ is not bounded away from zero, the desired remote source $S$ can be found when $\mu$ is sufficiently large.

\begin{lemma}[Revealing $X$ when $U$ is not accurate enough]\label{lem:onehelper}
Fix a strictly positive joint law $p_{SXY}$ with $X-S-Y$,
and suppose that the conditional distributions $p_{Y|X}(\cdot|x)$ are pairwise distinct.
Let $m=|\cX|\ge2$. Consider any finite-alphabet WA law
\begin{equation}\label{eq:onehelper-law}
 p_{SXY}(s,x,y)p_W(w)p_{U|XW}(u|x,w)K_w(b|y),
 \qquad B\in\cY,
\end{equation}
where $K_w(b|y)=p_{B|YW}(b|y,w)$. For each supported $u$, define
\begin{equation}\label{eq:onehelper-modal-error}
 q_u(x)=p_{X|U}(x|u),\qquad
 a(u)\in\operatorname*{arg\,max}_x q_u(x),\qquad
 e_u=1-q_u(a(u)),
\end{equation}
with fixed deterministic tie-breaking.
There exist $g>0$ and $\delta_H>0$, depending only on the fixed joint law $p_{SXY}$, such that, whenever
\begin{equation}\label{eq:onehelper-channel-radius}
 0<\delta\le\delta_H,\qquad
 \sup_{w,y}\sum_{b\ne y}K_w(b|y)\le\delta,
\end{equation}
we have, for every supported $u$,
\begin{equation}\label{eq:onehelper-gap}
 I(X;B|U=u)-I(X;B|S,U=u)\ge g e_u.
\end{equation}
For any set $\mathcal E$ of observed $U$ values, make the following change at the first encoder
\begin{equation}\label{eq:onehelper-refinement}
 F=\begin{cases}X,&U\in\mathcal E,\\
                  \star,&U\notin\mathcal E,
   \end{cases}
 \qquad U^+=(U,F),\qquad \star\notin\cX.
\end{equation}
For every $0\le r\le1$,
\begin{equation}\label{eq:onehelper-refinement-bound}
 \begin{aligned}
 &B_{r,S}^{\WA}(U^+,B,W)-B_{r,S}^{\WA}(U,B,W)\\
 &\quad\le\sum_{u\in\mathcal E}p_U(u)\{rH(q_u)-g e_u\}.
 \end{aligned}
\end{equation}
In particular, for every $r>0$ small enough that
\begin{equation}\label{eq:onehelper-exponential-radius}
 \varepsilon_r=\mathrm e(m-1)\exp\{-g/(2r)\}<1-1/m,
\end{equation}
where $\mathrm e$ is Euler's number, take
$\mathcal E_r=\{u:e_u>\varepsilon_r\}$ in
\eqref{eq:onehelper-refinement}. Then
\begin{equation}\label{eq:onehelper-tail-gain}
 \begin{aligned}
 &B_{r,S}^{\WA}(U^+,B,W)-B_{r,S}^{\WA}(U,B,W)\\
 &\quad\le-\frac g2\sum_{u\in\mathcal E_r}p_U(u)e_u\le0.
 \end{aligned}
\end{equation}
The reconstruction using $U^+$ alone
\[
 A^+(U^+)=\begin{cases}F,&F\in\cX,\\a(U),&F=\star\end{cases}
\]
satisfies
\begin{equation}\label{eq:onehelper-posterior-radius}
 P\{X\ne A^+(u^+)\mid U^+=u^+\}\le\varepsilon_r
\end{equation}
for every supported $u^+$.
The constants are uniform over the hidden-variable law and all
auxiliary alphabet sizes. For a WA law with $(W,Q)\ind(S,X,Y)$, the same conclusions hold
conditionally on each supported $Q=q$,
using the corresponding conditional kernels and the same constants.
\end{lemma}
\begin{proof}
See Appendix \ref{app-lem-onehelper} for a detailed proof.
\end{proof}

\begin{lemma}[Decoder replacement bound]\label{lem:decoder-change}
Fix $M\ge0$ and a full-support source $p_{XY}$ with the distortion
measure in~\eqref{eq:distortion-diagonal}. There are constants
$\tau_M>0$ and $\varepsilon_M>0$, depending only on
$p_{XY}$, $d_X$, and $M$, with the following property.

Let $S$ be a positive augmentation on $\cS=\cX$ such that
$X-S-Y$ and
\begin{equation}\label{eq:dr-augmentation}
 \max_{x,y}\Pr\{S\ne X\mid X=x,Y=y\}<\tau_M.
\end{equation}
Consider a WA tuple from Definition~\ref{def:wa-bound} with
constant $Q$, which we omit from the notation. Suppose that
$B=b(V)\in\cY$ and
\begin{equation}\label{eq:dr-channel}
 \sup_{w,y}\Pr\{B\ne y\mid Y=y,W=w\}\le\tfrac12.
\end{equation}
For each supported $(u,v)$, let $\hat x(u,v)$ minimize
$\E[d_X(X,c)\mid U=u,V=v]$ over $c\in\cX$. Let $a(u)$ and $e_u$ be as in~\eqref{eq:onehelper-modal-error}.
Then, for every $0<\varepsilon\le\varepsilon_M$, the event
\begin{equation}\label{eq:dr-event}
 \mathcal C_\varepsilon
 =\{e_U\le\varepsilon,\ \hat x(U,V)\ne a(U)\}
\end{equation}
satisfies
\begin{equation}\label{eq:dr-bound}
 I(S;V\mid U,B)\ge (Md_{X,+}+1)\Pr(\mathcal C_\varepsilon).
\end{equation}
The same constants apply after conditioning on any supported
$Q=q$ in a WA test channel with time sharing.
\end{lemma}

\begin{proof}
See Appendix \ref{app-lem-decoder-change} for a detailed proof.
\end{proof}

\begin{proposition}\label{prop:bounded-multiplier}
Suppose the conditional distributions $p_{Y|X}(\cdot|x)$ are pairwise distinct. For every finite
$M\ge0$ there exist $r_b>0$, $\mu_b<\infty$, and one fixed positive
augmentation $S_B$ such that
\begin{equation}\label{eq:p3-main}
 J_{\WA,S_B}(r,\lambda,\mu)=J_{\BT}(r,\lambda,\mu)
\end{equation}
whenever $0<r\le r_b$, $0\le\lambda\le M$, and $\mu\ge\mu_b$.
\end{proposition}

\medskip\noindent\textbf{Sketch of the Proof.}

\begin{figure}[!htbp]
\centering
\begin{tikzpicture}[
 >=Stealth,
 every node/.style={font=\footnotesize},
 channel/.style={draw,rounded corners=2pt,align=center,
                 text width=7.0cm,inner xsep=8pt,inner ysep=7pt},
 flowarrow/.style={->,thick},
 node distance=1cm]
\node[channel] (wa0) {
 \textbf{Original WA tuple}\\[2pt]
 $\gamma_{\WA}^{(0)}=(W,U,V,\varnothing,f(U,V),g(U,V))$
};
\node[channel,below=of wa0] (wa1) {
 % \textbf{WA tuple after changing $V$}\\[2pt]
 $\gamma_{\WA}^{(1)}=(W,U,V',\varnothing,\hat x_1,\hat y_1)$
};
\node[channel,below=of wa1] (wa2) {
 % \textbf{WA tuple after changing $U$ and $V$}\\[2pt]
 $\gamma_{\WA}^{(2)}=(W,(U,F),B,\varnothing,\hat x_2,\hat y_2)$
};
\node[channel,below=of wa2] (bt) {
 \textbf{Constructed BT tuple}\\[2pt]
 $\gamma_{\BT}=(A_{\mathrm{BT}},B_{\mathrm{BT}},
\varnothing,A_{\mathrm{BT}},B_{\mathrm{BT}})$
};
\draw[flowarrow] (wa0) -- node[right=5pt,align=left,font=\scriptsize]
 {\textbf{Lemma~\ref{lem-loc}}\\Refine $V$} (wa1);
\draw[flowarrow] (wa1) -- node[right=5pt,align=left,font=\scriptsize]
 {\textbf{Lemmas~\ref{lem:onehelper} and~\ref{lem:decoder-change}}\\Add $X$ to $U$; replace $V'$ by $B$} (wa2);
\draw[flowarrow] (wa2) -- node[right=5pt,align=left,font=\scriptsize]
 {\textbf{Lemma~\ref{lem-average}}\\Average kernels; compare costs} (bt);
\end{tikzpicture}
\caption{The successive WA-to-BT transformations
in the proof of Proposition \ref{prop:bounded-multiplier} for a fixed
time-sharing value. In the last step,
a new BT product distribution is constructed.}
\label{fig:p3-flow}
\end{figure}
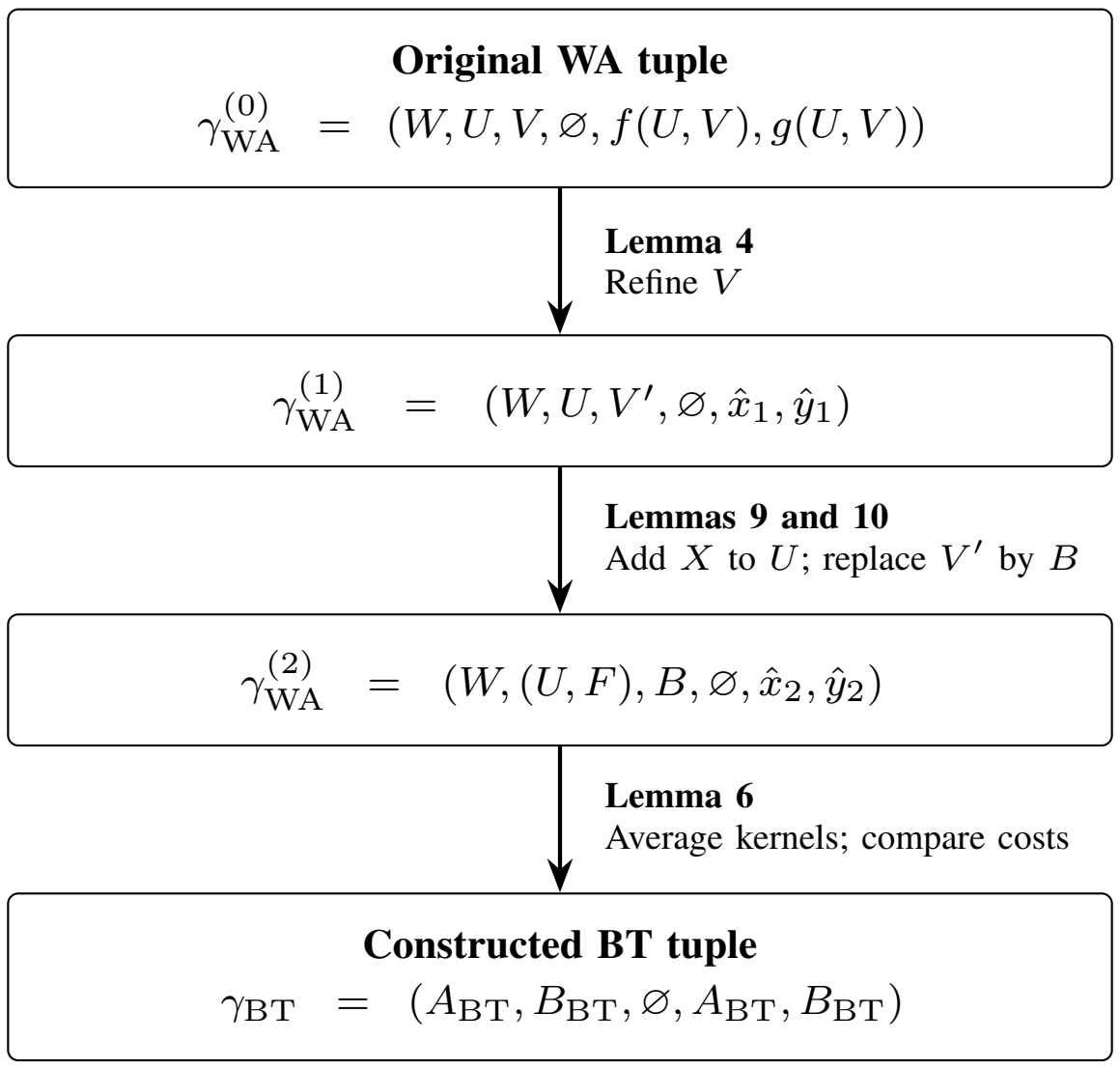

Start with any WA test channel. First, apply Lemma~\ref{lem-loc} to
replace $V$ by $V'$, so that $B$ is a good estimate of $Y$.
Next, use Lemma~\ref{lem:onehelper} to add $X$ to $U$ where the estimate
based on $U$ is not accurate enough. We then replace $V'$ by $B$.
This may increase the $X$ distortion. Lemma~\ref{lem:decoder-change}
bounds this increase by the information saved when $V'$ is
replaced by $B$.
Finally, average the two encoder kernels over $W$ separately and use
Lemma~\ref{lem-average} to compare the resulting BT channel with the WA
channel. Figure~\ref{fig:p3-flow} shows these changes. For a fixed $Q=q$, we omit $q$ from the notation.
We will prove
\begin{equation}\label{eq:p3-cost-chain}
 \mathcal L_{\BT}(\gamma_{\BT})\le \mathcal L_{\WA}(\gamma_{\WA}^{(2)})\le \mathcal L_{\WA}(\gamma_{\WA}^{(1)})\le L_{\WA}(\gamma_{\WA}^{(0)}).
\end{equation}

\begin{proof}
All constants below depend only on the source distribution $p_{XY}$, the distortion measures $d_X$ and $d_Y$, and $M$.

\medskip\noindent\textit{Step 1. Choice of the augmentation and parameters.}\par\nopagebreak[4]
Fix any finite $M\ge0$. We select the augmentation and all parameters in a fixed order before considering any WA tuple. First, apply Lemma~\ref{lem:decoder-change} to obtain constants $\tau_M>0$ and $\varepsilon_M>0$ depending only on $p_{XY}$, $d_X$, and $M$. Second, apply Lemma~\ref{lem-remote} with tolerance $\tau_M$ to choose one strictly positive augmentation $S=S_B$ on $\cX$ satisfying $X\leftrightarrow S\leftrightarrow Y$ and
\begin{equation}\label{eq:p3-fixed-aug}
 \max_{x,y}\Pr\{S\ne X\mid X=x,Y=y\}<\tau_M.
\end{equation}
Keep this augmentation $S=S_B$ fixed for the entire proof. Let $a_*,b_*,c_*,C,\varepsilon_0,\delta_0$ be the constants from Lemma~\ref{lem-average} for this fixed augmentation $S$, and let $g>0$ and $\delta_H>0$ be the constants from Lemma~\ref{lem:onehelper}. Set $m=|\cX|\ge2$ and define
\begin{equation}\label{eq:p3-constants}
 c_m=\mathrm e(m-1),\qquad
 \varepsilon_r=c_m\exp\!\left(-\frac{g}{2r}\right),\qquad
 \kappa_W=\frac{b_*g}{4}>0.
\end{equation}

Third, choose a fixed channel radius $\delta>0$ satisfying $\delta\le\min\{\delta_0,\delta_H,1/2\}$ sufficiently small that
\begin{equation}\label{eq:p3-delta-choice}
 \gamma=\frac{c_*}{\delta}-C\ge\frac{C^2}{2}\left(1+\frac{1}{\kappa_W}\right).
\end{equation}
This choice is legitimate because the constants in Lemma~\ref{lem-average} are uniform over the channel neighborhood $0<\delta\le\delta_0$.

Fourth, choose $r_b\in(0,1]$ sufficiently small that for every $0<r\le r_b$,
\begin{equation}\label{eq:p3-rb-choice}
 \begin{aligned}
  \varepsilon_r&\le\min\{\varepsilon_M,\varepsilon_0\}, &
  \varepsilon_r&<1-\frac{1}{m},\\
  r\log\frac{1}{\varepsilon_r}&\ge\frac{g}{4}, &
  \frac{a_*r}{\varepsilon_r}-C&\ge 1.
 \end{aligned}
\end{equation}
Such an $r_b$ exists because $\varepsilon_r\to0$, $r\log(1/\varepsilon_r)=g/2-r\log c_m\to g/2$, and $r/\varepsilon_r\to\infty$ as $r\downarrow0$.

Fifth, apply Lemma 4 with the fixed augmentation
$S$, the prescribed channel radius $\delta$,
and posterior tolerance $1/2$, and let
\[
    \mu_b:=
    \mu_0(p_{SXY},d_Y,\delta,1/2)<\infty.
\]
All choices depend only on $p_{XY}$, $d_X$, $d_Y$, and $M$, and precede the choice of any WA tuple.

\medskip\noindent\textit{Step 2. Localization of the second terminal.}\par\nopagebreak[4]
Fix $0<r\le r_b$, $0\le\lambda\le M$, $\mu\ge\mu_b$, and an arbitrary WA tuple $\gamma_{\WA}^{(0)}\in\Gamma_{\WA}$. Condition on a supported time-sharing value $Q=q$ and suppress $q$ from the notation. The source law remains $p_{SXY}$ and the hidden-variable distribution is $p_W=p_{W|Q=q}$.

Apply Lemma~\ref{lem-loc} at the $Y$ terminal to obtain a modified WA tuple with second auxiliary $V'$, from which both the original $V$ and the new $Y$ reconstruction $B=b(V')\in\cY$ are recoverable, satisfying
\begin{equation}\label{eq:p3-y-loc}
 \sup_{w,y}\Pr\{B\ne y\mid Y=y,W=w\}\le\delta
\end{equation}
and having weighted rate-distortion term at most $\mathcal L_{\WA}(\gamma_{\WA}^{(0)})$. Replace the $X$ reconstruction by a Bayes minimizer $\hat x_1(u,v')$ that minimizes $\E[d_X(X,c)\mid U=u,V'=v']$ over $c\in\cX$ for each supported $(u,v')$. Because $\lambda\ge0$, this replacement does not increase the penalized cost, including when $\lambda=0$. Let $\gamma_{\WA}^{(1)}=(W,U,V',\varnothing,\hat x_1,B)$, so that $\mathcal L_{\WA}(\gamma_{\WA}^{(1)})\le \mathcal L_{\WA}(\gamma_{\WA}^{(0)})$.

Because $B$ is a deterministic function of $V'$, discarding the extra content of $V'$ while keeping $B$ saves an information cost equal to
\begin{equation}\label{eq:p3-info-saving}
 \begin{aligned}
  \mathcal E
  &=B_{r,S}^{\WA}(U,V',W)-B_{r,S}^{\WA}(U,B,W)\\
  &=I(S;V'\mid U,B)+I(Y;V'\mid S,W,B)\ge0.
 \end{aligned}
\end{equation}
This identity accounts only for the information terms. The possible change in the $X$ distortion must be bounded separately because removing the extra content of $V'$ changes the $X$ reconstruction.

\medskip\noindent\textit{Step 3. Refinement of the first terminal and control of decoder changes.}\par\nopagebreak[4]
For each supported $u$, let $a(u)$ and $e_u$ be the modal estimate and posterior error probability in~\eqref{eq:onehelper-modal-error}. Because $\delta\le\delta_H$ and $\varepsilon_r<1-1/m$, Lemma~\ref{lem:onehelper} applies to the reduced channel $(U,B,W)$ with the event $\{e_U>\varepsilon_r\}$. It produces $U^+=(U,F)$ and a reconstruction $A=A^+(U^+)$ satisfying
\begin{equation}\label{eq:p3-onehelper-out}
 B_{r,S}^{\WA}(U^+,B,W)\le B_{r,S}^{\WA}(U,B,W)
\end{equation}
and
\begin{equation}\label{eq:p3-posterior-bound}
 p_{X|U^+}(A(u^+)\mid u^+)\ge 1-\varepsilon_r
\end{equation}
for every supported $u^+$.

We now compare the new $X$ distortion $\E[d_X(X,A)]$ with $\E[d_X(X,\hat x_1(U,V'))]$. On the event $\{e_U>\varepsilon_r\}$, the refinement reveals $X$ and sets $A=X$, so $d_X(X,A)=0\le d_X(X,\hat x_1(U,V'))$. On the event $\{e_U\le\varepsilon_r\}$, we have $A=a(U)$. Thus the distortion can increase only on the event
\begin{equation}\label{eq:p3-change-event}
 \mathcal C_r=\{e_U\le\varepsilon_r,\ \hat x_1(U,V')\ne a(U)\},
\end{equation}
and on this event the increase is at most $d_{X,+}$. Taking expectations yields
\begin{equation}\label{eq:p3-dist-inc}
 \E[d_X(X,A)]-\E[d_X(X,\hat x_1(U,V'))]\le d_{X,+}\Pr(\mathcal C_r).
\end{equation}
Because the augmentation $S=S_B$ satisfies~\eqref{eq:p3-fixed-aug}, the channel radius satisfies $\delta\le1/2$, and $\varepsilon_r\le\varepsilon_M$, Lemma~\ref{lem:decoder-change} applies to the localized tuple $\gamma_{\WA}^{(1)}$ and gives
\begin{equation}\label{eq:p3-decoder-bound}
 \mathcal E\ge I(S;V'\mid U,B)\ge(Md_{X,+}+1)\Pr(\mathcal C_r).
\end{equation}

Define the reduced WA tuple $\gamma_{\WA}^{(2)}=(W,U^+,B,\varnothing,A,B)$. Its $Y$ distortion equals that of $\gamma_{\WA}^{(1)}$. Combining~\eqref{eq:p3-info-saving}, \eqref{eq:p3-onehelper-out}, \eqref{eq:p3-dist-inc}, and~\eqref{eq:p3-decoder-bound}, and using $0\le\lambda\le M$, we obtain
\begin{equation}\label{eq:p3-step3-cost}
 \begin{aligned}
  \mathcal L_{\WA}(\gamma_{\WA}^{(2)})-\mathcal L_{\WA}(\gamma_{\WA}^{(1)})
  &\le -\mathcal E+\lambda d_{X,+}\Pr(\mathcal C_r)\\
  &\le -(Md_{X,+}+1)\Pr(\mathcal C_r)+Md_{X,+}\Pr(\mathcal C_r)\\
  &=-\Pr(\mathcal C_r)\le0.
 \end{aligned}
\end{equation}
This step relies only on the upper bound $\lambda\le M$ and remains valid at $\lambda=0$.

\medskip\noindent\textit{Step 4. Separate kernel averaging and conclusion.}\par\nopagebreak[4]
Let $p_{A|XW}$ be the conditional law induced by $A=A^+(U^+)$, and define the separately averaged reconstruction kernels
\begin{equation}\label{eq:p3-bt-kernels}
 \begin{aligned}
  p_{\AB|X}(a\mid x)&=\sum_w p_W(w)p_{A|XW}(a\mid x,w),\\
  p_{\BB|Y}(b\mid y)&=\sum_w p_W(w)p_{B|YW}(b\mid y,w).
 \end{aligned}
\end{equation}
Construct the BT product test channel with joint distribution
\begin{equation}\label{eq:p3-bt-law}
 p_{\BT}(x,y,a,b)=p_{XY}(x,y)p_{\AB|X}(a\mid x)p_{\BB|Y}(b\mid y)
\end{equation}
and reconstructions $\AB$ and $\BB$. Because $W$ is independent of $(X,Y)$, the source-reconstruction marginals satisfy $p_{X,\AB}=p_{X,A}$ and $p_{Y,\BB}=p_{Y,B}$. Both expected distortions are therefore preserved, so the weighted rate-distortion term of this BT tuple $\gamma_{\BT}$ differs from $\mathcal L_{\WA}(\gamma_{\WA}^{(2)})$ only in the information terms.

Since $0<\varepsilon_r\le\varepsilon_0$ and $0<\delta\le\delta_0$, Lemma~\ref{lem-average} applies to $(U^+,B,W)$ with reconstruction $A=A^+(U^+)$ and $\varepsilon=\varepsilon_r$. Let $V_U,V_W,V_B\ge0$ be the quantities in~\eqref{eq:l6-definitions} evaluated with $U^+$ in place of $U$. Using the bounds $a_*r/\varepsilon_r-C\ge1$ and $b_*r\log(1/\varepsilon_r)\ge\kappa_W$ from~\eqref{eq:p3-constants} and~\eqref{eq:p3-rb-choice}, Lemma~\ref{lem-average} yields
\begin{equation}\label{eq:p3-avg-bound}
 \begin{aligned}
  \mathcal L_{\WA}(\gamma_{\WA}^{(2)})-\mathcal L_{\BT}(\gamma_{\BT})
  &=B_{r,S}^{\WA}(U^+,B,W)-rI(X;\AB)-I(Y;\BB\mid\AB)\\
  &\ge V_U+\kappa_W V_W+\gamma V_B-C\sqrt{V_B(V_U+V_W)}.
 \end{aligned}
\end{equation}
By the elementary inequality $\sqrt{V_U+V_W}\le\sqrt{V_U}+\sqrt{V_W}$ and Young's inequality applied to each cross term,
\begin{equation}\label{eq:p3-young}
 \begin{aligned}
  C\sqrt{V_B(V_U+V_W)}
  &\le C\sqrt{V_BV_U}+C\sqrt{V_BV_W}\\
  &\le\frac{1}{2}V_U+\frac{C^2}{2}V_B+\frac{1}{2}\kappa_W V_W+\frac{C^2}{2\kappa_W}V_B\\
  &=\frac{1}{2}V_U+\frac{1}{2}\kappa_W V_W+\frac{C^2}{2}\left(1+\frac{1}{\kappa_W}\right)V_B.
 \end{aligned}
\end{equation}
Substituting~\eqref{eq:p3-young} into~\eqref{eq:p3-avg-bound} and invoking~\eqref{eq:p3-delta-choice} gives
\begin{equation}\label{eq:p3-final-diff}
 \mathcal L_{\WA}(\gamma_{\WA}^{(2)})-\mathcal L_{\BT}(\gamma_{\BT})
 \ge\frac{1}{2}V_U+\frac{1}{2}\kappa_W V_W
 +\left(\gamma-\frac{C^2}{2}\left(1+\frac{1}{\kappa_W}\right)\right)V_B\ge0.
\end{equation}
Combining Steps 2 through 4 establishes $L_{\BT}\le L_{\WA}^{(2)}\le L_{\WA}^{(1)}\le L_{\WA}^{(0)}$ for the fixed $q$.

All constants depend only on $p_{XY}$, $d_X$, $d_Y$, and $M$, and are independent of $q$, the hidden-variable law, and the auxiliary alphabet sizes. Repeating the construction at every supported $q$, keeping the original $Q$ as the BT time-sharing variable, and averaging over $Q$ yields a BT tuple $\gamma_{\BT}\in\Gamma_{\BT}$ satisfying $\mathcal L_{\BT}(\gamma_{\BT})\le\mathcal L_{\WA,S_B}(\gamma_{\WA}^{(0)})$. Taking the infimum over all $\gamma_{\WA}^{(0)}\in\Gamma_{\WA}$ gives
\begin{equation}\label{eq:p3-infimum}
 J_{\BT}(r,\lambda,\mu)
 \le\inf_{\gamma\in\Gamma_{\WA}}\mathcal L_{\WA,S_B}(\gamma)
 \le J_{\WA,S_B}(r,\lambda,\mu).
\end{equation}
Conversely, every BT tuple can be viewed as a WA tuple with constant $W$. Under the Markov coupling $X\leftrightarrow S_B\leftrightarrow Y$, its WA rate constraints coincide with its BT rate constraints, so $J_{\WA,S_B}(r,\lambda,\mu)\le J_{\BT}(r,\lambda,\mu)$. Hence $J_{\WA,S_B}(r,\lambda,\mu)=J_{\BT}(r,\lambda,\mu)$ whenever $0<r\le r_b$, $0\le\lambda\le M$, and $\mu\ge\mu_b$.
\end{proof}

\subsection{Bounds on Subgradients}

In this subsection, we analyze the variation of the subgradient $(-\lambda,-\mu)$ of the convex function $F_{\mathrm{BT}}(r;D_X,D_Y)$ when $D_X$ and $D_Y$ are sufficiently small.

% \begin{lemma}\label{lemma-lambdamu-D}
%     For any $r_0\in(0,1]$ and $\lambda_0>0$, we can find a $D_0>0$, such that every subgradient $(-\lambda,-\mu)$ of $F_{\mathrm{BT}}(r;D_X,D_Y)$ satisfies $\lambda\geq\lambda_0$ when $r\in[r_0,1]$, $D_X\in(0,D_0)$ and $D_Y\in(0,D_0)$.

%     For any $\mu_0>0$, we can find a $D_0>0$, such that every subgradient $(-\lambda,-\mu)$ of $F_{\mathrm{BT}}(r;D_X,D_Y)$ satisfies $\mu\geq\mu_0$ when $r\in(0,1]$, $D_X\in(0,D_0)$ and $D_Y\in(0,D_0)$.
% \end{lemma}

\begin{lemma}\label{lemma-lambdamu-D}
For every $r_0\in(0,1]$ and $\lambda_0>0$,
there exists a constant $D_0>0$ such that,
for every $r\in[r_0,1]$ and every
$(D_X,D_Y)\in(0,D_0)^2$, every subgradient
\[
    (-\lambda,-\mu)
    \in\partial F_{\mathrm{BT}}(r;\cdot,\cdot)
    (D_X,D_Y)
\]
satisfies $\lambda\geq\lambda_0$.

For every $\mu_0>0$, there exists a constant
$D_0>0$ such that, for every $r\in(0,1]$
and every $(D_X,D_Y)\in(0,D_0)^2$,
every subgradient
\[
    (-\lambda,-\mu)
    \in\partial F_{\mathrm{BT}}(r;\cdot,\cdot)
    (D_X,D_Y)
\]
satisfies $\mu\geq\mu_0$.
\end{lemma}

\begin{proof}
    See Appendix \ref{app-lemma-lambdamu-D} for a detailed proof.
\end{proof}

Define
\begin{align}
    &t_X(D)\coloneqq\min\{D/d_{X,-},1-1/|\mathcal{X}|\},\\
    &\omega_X(D)\coloneqq h(t_X(D))+t_X(D)\log(|\mathcal{X}|-1),\\
    &\kappa_X=\sum_{t\in\mathcal T}p(t)\left(1-\sum_{x:T(x)=t}p(x|t)^2\right).
 \label{eq:kappa}
\end{align}
Then $\kappa_X>0$ exactly when some conditional-law class contains at least two symbols.

\begin{lemma}\label{lem-ratio}
Suppose $\kappa_X>0$, $0<r\le1$, and $(-\lambda,-\mu)$ is a subgradient of $F_{\mathrm{BT}}(r;D_X,D_Y)$ with $D_X>0$ and $D_Y>0$. For any given $K>0$, there exists a $D_0>0$, such that
\begin{align}
    \frac{\lambda}{r}\geq K,\text{ for }D_X\in(0,D_0), r\in(0,1], D_Y\in(0,d_{Y,+}].
\end{align}

If $0<\omega_X(D_X)<\kappa_X$, then
\begin{equation}
 \frac{\lambda}{r}\ge\frac{1}{d_{X,+}}
 \left[\log\frac{\kappa_X}{\omega_X(D_X)}-1\right].
 \label{eq:multiplier-ratio}
\end{equation}
In particular, $\lambda/r\to\infty$ as $D_X\downarrow0$, uniformly over $r\in(0,1]$ and $D_Y\in(0,d_{Y,+}]$.
\end{lemma}

\begin{proof}
    See Appendix \ref{app-lem-ratio} for a detailed proof.
\end{proof}

\subsection{Completion of the Proof of Theorem~\ref{thm:main}}

First, consider the case in which $X$ and $Y$ are independent. Let $R_X(D_X)$ and $R_Y(D_Y)$ denote the single-source rate-distortion functions of $X$ and $Y$. At every nonnegative distortion pair $(D_X,D_Y)$, independent single-terminal rate-distortion test channels lie in $\Gamma_{\BT}$ and attain every rate pair satisfying $R_1\ge R_X(D_X)$ and $R_2\ge R_Y(D_Y)$. For the converse, choose a constant remote source $S$ in Definition~\ref{def:wa-bound}, which satisfies $X\leftrightarrow S\leftrightarrow Y$ by independence of $X$ and $Y$. For any WA tuple $(W,U,V,Q,\hat x,\hat y)\in\Gamma_{\WA}$ meeting the distortion constraints $(D_X,D_Y)$, the WA rate inequalities with constant $S$ reduce to $R_1\ge I(X;U\mid W,Q)$ and $R_2\ge I(Y;V\mid W,Q)$. Because $(X,U)$ and $(Y,V)$ are conditionally independent given $(W,Q)$ and $X$ is independent of $(W,Q)$, we have
\begin{equation}\label{eq:thm1-indep-converse}
 \begin{aligned}
  I(X;U\mid W,Q)
  &=I(X;U,V\mid W,Q)\\
  &\ge I(X;\hat X\mid W,Q)\\
  &=I(X;\hat X,W,Q)\ge I(X;\hat X)\ge R_X(D_X),
 \end{aligned}
\end{equation}
and symmetrically $I(Y;V\mid W,Q)\ge R_Y(D_Y)$. Taking the closure shows that every pair $(R_1,R_2)\in\mathcal R_{\WA}(D_X,D_Y)$ satisfies $R_1\ge R_X(D_X)$ and $R_2\ge R_Y(D_Y)$. Combined with Propositions~\ref{th-BT} and~\ref{th-WA}, this yields
\begin{equation}\label{eq:thm1-indep-region}
 \mathcal R_{\BT}(D_X,D_Y)=\mathcal R(D_X,D_Y)=\mathcal R_{\WA}(D_X,D_Y)
 =\{(R_1,R_2)\mid R_1\ge R_X(D_X),\ R_2\ge R_Y(D_Y)\}
\end{equation}
at every distortion pair $(D_X,D_Y)$, which proves~\eqref{eq:main-thm} and Theorem~\ref{thm:main} for independent sources.

For the remainder of the proof, we assume that $X$ and $Y$ are dependent. We first construct a positive threshold $D_0^{(1)}>0$ such that, for every distortion pair $(D_X,D_Y)$ with $0<D_X<D_0^{(1)}$ and $0<D_Y<D_0^{(1)}$ and every $r\in(0,1]$, there exist a subgradient $(-\lambda,-\mu)$ of the convex nonincreasing function $F_{\BT}(r;\cdot,\cdot)$ at $(D_X,D_Y)$ with $\lambda,\mu\ge0$ and a positive remote-source augmentation $S$ satisfying $J_{\WA,S}(r,\lambda,\mu)=J_{\BT}(r,\lambda,\mu)$.

Because $X$ and $Y$ are dependent, the class alphabet satisfies $|\cT|\ge2$. Fix one class augmentation $S_2$ as in~\eqref{eq:lifted-augmentation}. By Proposition~\ref{prop:endpoint-ratio}, there exist constants $K<\infty$, $\mu_0<\infty$, and $r_0>0$ such that $J_{\WA,S_2}(r,\lambda,\mu)=J_{\BT}(r,\lambda,\mu)$ whenever $0<r\le r_0$, $\lambda\ge Kr$, and $\mu\ge\mu_0$. We now define the common endpoint $r_e$ and the maximum required second-terminal multiplier threshold $\mu_e$ according to whether the conditional distributions $p_{Y|X}(\cdot\mid x)$ repeat or are pairwise distinct.

\medskip\noindent\textit{Case 1. Small weight $r\in(0,r_e]$.}\par\nopagebreak[4]
Suppose first that $p_{Y|X}(\cdot\mid x)$ has repeated conditional distributions, so that $\kappa_X>0$. Set $r_e=\min\{r_0,1\}$ and $\mu_e=\mu_0$. By Lemma~\ref{lem-ratio}, there exists $D_1\in(0,d_{Y,+}]$ such that, for all $D_X\in(0,D_1)$, all $D_Y\in(0,d_{Y,+}]$, and all $r\in(0,1]$, every subgradient $(-\lambda,-\mu)$ of $F_{\BT}(r;\cdot,\cdot)$ at $(D_X,D_Y)$ satisfies $\lambda\ge Kr$. By Lemma~\ref{lemma-lambdamu-D}, there exists $D_2>0$ such that, for all $D_X\in(0,D_2)$, all $D_Y\in(0,D_2)$, and all $r\in(0,1]$, every subgradient $(-\lambda,-\mu)$ at $(D_X,D_Y)$ satisfies $\mu\ge\mu_e$. Hence whenever $0<D_X<\min\{D_1,D_2\}$, $0<D_Y<\min\{D_1,D_2\}$, and $r\in(0,r_e]$, Proposition~\ref{prop:endpoint-ratio} gives $J_{\WA,S_2}(r,\lambda,\mu)=J_{\BT}(r,\lambda,\mu)$.

Suppose next that all conditional distributions $p_{Y|X}(\cdot\mid x)$ are pairwise distinct. Apply Proposition~\ref{prop:bounded-multiplier} with $M=K$ to obtain constants $r_b>0$, $\mu_b<\infty$, and one fixed positive augmentation $S_B$ such that $J_{\WA,S_B}(r,\lambda,\mu)=J_{\BT}(r,\lambda,\mu)$ whenever $0<r\le r_b$, $0\le\lambda\le K$, and $\mu\ge\mu_b$. Set
\begin{equation}\label{eq:thm1-re-mue}
 r_e=\min\{r_0,r_b,1\},\qquad \mu_e=\max\{\mu_0,\mu_b\}.
\end{equation}
By Lemma~\ref{lemma-lambdamu-D}, there exists $D_2>0$ such that, for all $D_X\in(0,D_2)$, all $D_Y\in(0,D_2)$, and all $r\in(0,1]$, every subgradient $(-\lambda,-\mu)$ of $F_{\BT}(r;\cdot,\cdot)$ at $(D_X,D_Y)$ satisfies $\mu\ge\mu_e$. For any $r\in(0,r_e]$ and any $(D_X,D_Y)\in(0,D_2)^2$, pick a subgradient $(-\lambda,-\mu)$ at $(D_X,D_Y)$. If $\lambda\ge Kr$, then $0<r\le r_0$ and $\mu\ge\mu_e\ge\mu_0$, so Proposition~\ref{prop:endpoint-ratio} yields $J_{\WA,S_2}(r,\lambda,\mu)=J_{\BT}(r,\lambda,\mu)$. If $\lambda<Kr$, then $0\le\lambda<Kr\le K$, $0<r\le r_b$, and $\mu\ge\mu_e\ge\mu_b$, so Proposition~\ref{prop:bounded-multiplier} yields $J_{\WA,S_B}(r,\lambda,\mu)=J_{\BT}(r,\lambda,\mu)$.

\medskip\noindent\textit{Case 2. Bounded weight $r\in[r_e,1]$.}\par\nopagebreak[4]
Apply Proposition~\ref{prop:compact-weight} with $r_*=r_e$ to obtain a fixed positive augmentation $S_1$ and finite thresholds $\lambda_*,\mu_*\ge0$ such that $J_{\WA,S_1}(r,\lambda,\mu)=J_{\BT}(r,\lambda,\mu)$ whenever $r\in[r_e,1]$, $\lambda\ge\lambda_*$, and $\mu\ge\mu_*$. By Lemma~\ref{lemma-lambdamu-D}, there exists $D_3>0$ such that, for all $D_X\in(0,D_3)$, all $D_Y\in(0,D_3)$, and all $r\in[r_e,1]$, every subgradient $(-\lambda,-\mu)$ of $F_{\BT}(r;\cdot,\cdot)$ at $(D_X,D_Y)$ satisfies $\lambda\ge\lambda_*$ and $\mu\ge\mu_*$. Proposition~\ref{prop:compact-weight} therefore gives $J_{\WA,S_1}(r,\lambda,\mu)=J_{\BT}(r,\lambda,\mu)$ throughout this range.

Set $D_0^{(1)}=\min\{D_1,D_2,D_3,d_{X,+},d_{Y,+}\}>0$ when $p_{Y|X}$ has repeated rows, and set $D_0^{(1)}=\min\{D_2,D_3,d_{X,+},d_{Y,+}\}>0$ when all rows are distinct. Because $\mathcal{RD}_{\WA}$ is defined as the intersection over all $S\in\chi$, using different fixed augmentations in different branches is valid. Thus for every $(D_X,D_Y)\in(0,D_0^{(1)})^2$ and every $r\in(0,1]$, there exist a subgradient $(-\lambda,-\mu)\in\partial F_{\BT}(r;D_X,D_Y)$ with $\lambda,\mu\ge0$ and an augmentation $S\in\chi$ such that $J_{\WA,S}(r,\lambda,\mu)=J_{\BT}(r,\lambda,\mu)$.

We next establish the duality identity
\begin{equation}\label{eq:duality}
 F_{\BT}(r;D_X,D_Y)=J_{\BT}(r,\lambda,\mu)-\lambda D_X-\mu D_Y.
\end{equation}
For any pair $(R_1,R_2)\in\mathcal R_{\BT}(D_X,D_Y)$, the tuple $(R_1,R_2,D_X,D_Y)$ lies in $\overline{\mathcal{RD}}_{\BT}$. By continuity of the linear functional $rR_1+R_2+\lambda D_X+\mu D_Y$ and the definition of $J_{\BT}(r,\lambda,\mu)$, we have $rR_1+R_2+\lambda D_X+\mu D_Y\ge J_{\BT}(r,\lambda,\mu)$. Taking the infimum over $(R_1,R_2)\in\mathcal R_{\BT}(D_X,D_Y)$ gives $F_{\BT}(r;D_X,D_Y)\ge J_{\BT}(r,\lambda,\mu)-\lambda D_X-\mu D_Y$. For the opposite inequality, because $(-\lambda,-\mu)$ is a subgradient of $F_{\BT}(r;\cdot,\cdot)$ at $(D_X,D_Y)$, every $d_X\in[0,d_{X,+}]$ and $d_Y\in[0,d_{Y,+}]$ satisfy
\begin{equation}\label{eq:thm1-subgrad}
 F_{\BT}(r;d_X,d_Y)\ge F_{\BT}(r;D_X,D_Y)-\lambda(d_X-D_X)-\mu(d_Y-D_Y).
\end{equation}
For any BT tuple $\gamma_{\BT}=(U,V,Q,\hat X,\hat Y)\in\Gamma_{\BT}$, write $d_X(\gamma_{\BT})=\E[d_X(X,\hat X)]\in[0,d_{X,+}]$ and $d_Y(\gamma_{\BT})=\E[d_Y(Y,\hat Y)]\in[0,d_{Y,+}]$. Every tuple $(R_1,R_2,d_X,d_Y)\in\mathcal{RD}_{\BT}(\gamma_{\BT})$ satisfies $rR_1+R_2\ge B_r^{\BT}(U,V;Q)\ge F_{\BT}(r;d_X(\gamma_{\BT}),d_Y(\gamma_{\BT}))$, $d_X\ge d_X(\gamma_{\BT})$, and $d_Y\ge d_Y(\gamma_{\BT})$. Since $\lambda,\mu\ge0$, combining these inequalities with~\eqref{eq:thm1-subgrad} yields
\begin{equation}\label{eq:thm1-bt-lower}
 \begin{aligned}
  rR_1+R_2+\lambda d_X+\mu d_Y
  &\ge B_r^{\BT}(U,V;Q)+\lambda d_X(\gamma_{\BT})+\mu d_Y(\gamma_{\BT})\\
  &\ge F_{\BT}(r;D_X,D_Y)+\lambda D_X+\mu D_Y.
 \end{aligned}
\end{equation}
Taking the infimum over all $(R_1,R_2,d_X,d_Y)\in\mathcal{RD}_{\BT}$ proves $J_{\BT}(r,\lambda,\mu)\ge F_{\BT}(r;D_X,D_Y)+\lambda D_X+\mu D_Y$, establishing~\eqref{eq:duality}.

Now consider any rate pair $(R_1,R_2)\in\mathcal R_{\WA}(D_X,D_Y)$. By Definition~\ref{def:wa-bound}, the tuple $(R_1,R_2,D_X,D_Y)$ belongs to $\overline{\mathcal{RD}}_{\WA}$ and hence to $\overline{\mathcal{RD}}_{\WA}(S)$ for the chosen augmentation $S$. By the definition of $J_{\WA,S}(r,\lambda,\mu)$ and continuity of the linear functional $rR_1+R_2+\lambda d_X+\mu d_Y$,
\begin{equation}\label{eq:thm1-wa-lower}
 rR_1+R_2
 \ge J_{\WA,S}(r,\lambda,\mu)-\lambda D_X-\mu D_Y
 =J_{\BT}(r,\lambda,\mu)-\lambda D_X-\mu D_Y
 =F_{\BT}(r;D_X,D_Y).
\end{equation}
Taking the infimum over $(R_1,R_2)\in\mathcal R_{\WA}(D_X,D_Y)$ gives $F_{\WA}(r;D_X,D_Y)\ge F_{\BT}(r;D_X,D_Y)$. Together with Propositions~\ref{th-BT} and~\ref{th-WA}, which imply $F_{\WA}(r;D_X,D_Y)\le F(r;D_X,D_Y)\le F_{\BT}(r;D_X,D_Y)$, we conclude that
\begin{equation}\label{eq:thm1-pos-r}
 F_{\WA}(r;D_X,D_Y)=F(r;D_X,D_Y)=F_{\BT}(r;D_X,D_Y)
\end{equation}
for every $r\in(0,1]$ and every $(D_X,D_Y)\in(0,D_0^{(1)})^2$.

To extend~\eqref{eq:thm1-pos-r} to $r=0$, we verify right-continuity of each support function at $r=0$. Fix $(D_X,D_Y)\in(0,D_0^{(1)})^2$, and let $F_*$ denote any of $F$, $F_{\BT}$, or $F_{\WA}$, with corresponding rate region $\mathcal R_*$. Each region $\mathcal R_*$ is nonempty and consists of nonnegative rate pairs. For any $\epsilon>0$, choose a finite pair $(R_1^\epsilon,R_2^\epsilon)\in\mathcal R_*$ such that $R_2^\epsilon\le F_*(0;D_X,D_Y)+\epsilon$. For every $r\ge0$, nonnegativity of $R_1$ yields
\begin{equation}\label{eq:thm1-right-cont}
 F_*(0;D_X,D_Y)
 \le F_*(r;D_X,D_Y)
 \le rR_1^\epsilon+R_2^\epsilon
 \le rR_1^\epsilon+F_*(0;D_X,D_Y)+\epsilon.
\end{equation}
Letting $r\downarrow0$ and then $\epsilon\downarrow0$ gives $\lim_{r\downarrow0}F_*(r;D_X,D_Y)=F_*(0;D_X,D_Y)$ for $F$, $F_{\BT}$, and $F_{\WA}$. Therefore
\begin{equation}\label{eq:thm1-r0}
 F_{\WA}(0;D_X,D_Y)
 =\lim_{r\downarrow0}F_{\WA}(r;D_X,D_Y)
 =\lim_{r\downarrow0}F(r;D_X,D_Y)
 =\lim_{r\downarrow0}F_{\BT}(r;D_X,D_Y)
 =F_{\BT}(0;D_X,D_Y).
\end{equation}
Thus~\eqref{eq:main-thm} holds for all $r\in[0,1]$ and all $(D_X,D_Y)\in(0,D_0^{(1)})^2$.

Interchanging the roles of $X$ and $Y$ produces a positive threshold $D_0^{(2)}>0$ covering all supporting directions in which the weight on $R_2$ does not exceed the weight on $R_1$. Set $D_0=\min\{D_0^{(1)},D_0^{(2)}\}>0$. At every strictly positive distortion pair $(D_X,D_Y)\in(0,D_0)^2$, the three closed, convex, upward-closed regions $\mathcal R_{\BT}(D_X,D_Y)$, $\mathcal R(D_X,D_Y)$, and $\mathcal R_{\WA}(D_X,D_Y)$ have identical support functions in every nonnegative direction and therefore coincide by the separating hyperplane theorem.

Finally, we extend equality to the zero-distortion boundaries where $0\le D_X<D_0$ and $0\le D_Y<D_0$ with at least one coordinate equal to zero. Take any $(R_1,R_2)\in\mathcal R_{\WA}(D_X,D_Y)$ and choose a sequence of strictly positive distortion pairs $(D_{X,n},D_{Y,n})\in(0,D_0)^2$ decreasing to $(D_X,D_Y)$. Because relaxing the distortion constraints enlarges the WA region, we have $(R_1,R_2)\in\mathcal R_{\WA}(D_{X,n},D_{Y,n})=\mathcal R_{\BT}(D_{X,n},D_{Y,n})$ for every $n$. Hence $(R_1,R_2,D_{X,n},D_{Y,n})\in\overline{\mathcal{RD}}_{\BT}$ for all $n$. By closedness of $\overline{\mathcal{RD}}_{\BT}$, the limit tuple $(R_1,R_2,D_X,D_Y)$ lies in $\overline{\mathcal{RD}}_{\BT}$, so $(R_1,R_2)\in\mathcal R_{\BT}(D_X,D_Y)$. Combined with the inclusions $\mathcal R_{\BT}(D_X,D_Y)\subseteq\mathcal R(D_X,D_Y)\subseteq\mathcal R_{\WA}(D_X,D_Y)$ from Propositions~\ref{th-BT} and~\ref{th-WA}, this establishes $\mathcal R_{\BT}(D_X,D_Y)=\mathcal R(D_X,D_Y)=\mathcal R_{\WA}(D_X,D_Y)$ and~\eqref{eq:main-thm} for all $0\le D_X<D_0$ and $0\le D_Y<D_0$, completing the proof of Theorem~\ref{thm:main}.

\section{Discussion}

We have established that the Berger--Tung inner bound and the
Wagner--Anantharam outer bound coincide and characterize the
operational rate region of the two-terminal source coding problem
for regular source--distortion triples under sufficiently small
individual distortion constraints. The distortion threshold
depends only on the source distribution and the distortion
measures and applies uniformly to all supporting directions.
In particular, the proof accommodates supporting weights that
approach zero, which is essential for characterizing the entire
rate region.

Although our general-purpose proof is formulated as an existence
argument, its estimates can be tracked to obtain an explicit positive
lower bound on the distortion threshold. Such a bound, however,
typically underestimates the actual range of tightness substantially.
A more informative direction is to characterize the matching
conditions for specific source--distortion models through analyses
tailored to their structure.

The counterexample of Wagner, Kelly, and
Altu\u{g}~\cite{WagnerKellyAltug2011}, together with a perturbation
argument, implies that the Berger--Tung inner bound need not be tight
for regular source--distortion triples at general distortion levels.
Separate constructions show that even its minimum sum rate can be
strictly suboptimal under these regularity assumptions.
The high-resolution assumption therefore cannot be removed in
general. Likewise, counterexamples to Theorem~\ref{thm:main} arise
if either the full-support assumption on the source distribution
or the condition that each distortion measure vanish precisely on
the diagonal is dropped.

Our analysis also extends to the multiterminal setting for fixed
strictly positive supporting weights, with uniform guarantees when
the normalized weights are bounded away from zero. However, this
extension cannot, in general, remain uniform as some weights vanish.
Counterexamples show that, with more than two terminals, the
Berger--Tung inner bound can fail to characterize the entire rate
region at arbitrarily small distortions, even under the corresponding
regularity assumptions. Thus, the distinction between fixed positive
weights and diminishing weights reflects a genuine limitation of
the multiterminal extension.

\appendices

\section{Proof of Lemma \ref{lem-FBT}}\label{app-lem-FBT}

Fix $r\in[0,1]$ and write
\[
    f_r(D):=F_{\mathrm{BT}}(r;D_X,D_Y),
    \qquad D=(D_X,D_Y)\in\mathbb{R}_+^2.
\]
Relaxing either distortion constraint enlarges
the feasible rate region, so $f_r(D)$ is
non-increasing in each coordinate.
The time-sharing random variable $Q$ makes
$\mathcal{RD}_{\mathrm{BT}}$ convex.
Since the rate cost $rR_1+R_2$ is linear,
$f_r(D)$ is convex on $\mathbb{R}_+^2$.

The choice $U=X$, $V=Y$, and constant $Q$
gives $f_r(0)<\infty$. By monotonicity and
the nonnegativity of the rates,
\[
    0\leq f_r(D)\leq f_r(0)<\infty
\]
for every $D\in\mathbb{R}_+^2$.

Let $M:=H(X,Y)$.
All three rate lower bounds of the
Berger-Tung inner bound are at most $M$.
Thus, replacing each $R_i$ by
$\min\{R_i,M\}$ preserves feasibility:
whenever either rate is reduced, the
resulting sum-rate is at least $M$.
This truncation is continuous and hence
also preserves the closed Berger-Tung
rate-distortion region.
Since truncation cannot increase the rate
cost, $f_r(D)$ is attained on the nonempty
compact set
\[
    \mathcal{R}_{\mathrm{BT}}(D_X,D_Y)
    \cap[0,M]^2.
\]

For any sequence $D_n\to D$ in
$\mathbb{R}_+^2$, choose minimizing rate
pairs in $[0,M]^2$ along a subsequence
realizing $\liminf_{n\to\infty}f_r(D_n)$.
A further subsequence converges to a rate
pair feasible at $D$ by the closedness of
the Berger-Tung rate-distortion region.
Hence,
\[
    f_r(D)\leq
    \liminf_{n\to\infty}f_r(D_n).
\]

For every $t\in(0,1)$, we have $D_n\geq tD$
coordinatewise for all sufficiently large
$n$, by convergence in the positive
coordinates of $D$ and nonnegativity in
its zero coordinates.
Monotonicity and convexity therefore give
\begin{align*}
    \limsup_{n\to\infty}f_r(D_n)
    &\leq f_r(tD)\\
    &\leq tf_r(D)+(1-t)f_r(0).
\end{align*}
Letting $t\uparrow1$ proves continuity of
$f_r$ on $\mathbb{R}_+^2$.

\section{Proof of Lemma \ref{lem-remote}}\label{app-lem-remote}

Denote
\[
 \rho\coloneqq\min_{x,y}\frac{p_{XY}(x,y)}{p_X(x)p_Y(y)}.
\]
Then $\rho\in(0,1]$, since the source $(X,Y)$ is full-support and
\begin{align}
    \rho=\sum_{x,y}p_X(x)p_Y(y)\rho\leq\sum_{x,y}p_X(x)p_Y(y)\frac{p_{XY}(x,y)}{p_X(x)p_Y(y)}=1.
\end{align}
Choose a fixed $\tau\in(0,\min\{\rho,\rho\delta\})$ and set the alphabet of remote source $S$ to $\mathcal X$. Construct a remote source $S$ with the following joint probability mass functions.
 \begin{align}
 p_{X|S}(x|s)&=(1-\tau)\mathbf1\{x=s\}+\tau p_X(x),\\
 p_{SY}(s,y)&=\frac{p_{XY}(s,y)-\tau p_X(s)p_Y(y)}{1-\tau},\\
 p_{SXY}(s,x,y)&=p_{SY}(s,y)p_{X|S}(x|s).\label{eq-lem-remote-markov}
 \end{align}
It can be verified that
\begin{align}
    &\sum_x p_{X|S}(x|s)=(1-\tau)\sum_x\mathbf1\{x=s\}+\tau \sum_xp_X(x)=1-\tau+\tau=1,\\
    &\sum_{s,y}p_{SY}(s,y)=\frac{\sum_{s,y}p_{XY}(s,y)-\tau \sum_{s,y}p_X(s)p_Y(y)}{1-\tau}=\frac{1-\tau}{1-\tau}=1,\\
    &p_S(s)=\sum_{y}p_{SY}(s,y)=\frac{\sum_{y}p_{XY}(s,y)-\tau \sum_{y}p_X(s)p_Y(y)}{1-\tau}=\frac{p_{X}(s)-\tau p_X(s)}{1-\tau}=p_X(s),\\
    &\sum_{s}p_{SY}(s,y)=\frac{\sum_{s}p_{XY}(s,y)-\tau \sum_{s}p_X(s)p_Y(y)}{1-\tau}=\frac{p_{Y}(y)-\tau p_Y(y)}{1-\tau}=p_Y(y),\\
    &\sum_{s}p_{SXY}(s,x,y)=\sum_{s}\left(\left((1-\tau)\mathbf1\{x=s\}+\tau p_X(x)\right)\cdot \frac{p_{XY}(s,y)-\tau p_X(s)p_Y(y)}{1-\tau}\right)=p_{X,Y}(x,y),
\end{align}
thus the remote source $S$ can be coupled with the source $(X,Y)$.
\eqref{eq-lem-remote-markov} ensures the Markov chain $X-S-Y$.
Bayes' rule gives
\[
 p_{S|X}(s|x)=(1-\tau)\mathbf1\{s=x\}+\tau p_X(s).
\]
For $x\ne x'$, evaluate the two rows at $s=x$. Their difference is
$1-\tau>0$, so the rows are different.

Finally, for every $(x,y)$,
\begin{equation}\label{eq:l2-error}
 \begin{aligned}
 P(S\ne X|x,y)
 &=\frac{\sum_{s\ne x}p_{SY}(s,y)\tau p_X(x)}{p_{XY}(x,y)}\\
 &\le\frac{\tau p_X(x)p_Y(y)}{p_{XY}(x,y)}
 \le\frac\tau\rho<\delta.
 \end{aligned}
\end{equation}
The construction also gives
$p_{SXY}(s,x,y)>0$ for every $(s,x,y)$. This proves every stated property.

\section{Proof of Lemma \ref{lem-flag}}\label{app-lem-flag}
Fix a supported $z$ and let
$a:=p_{F|Z}(f_0(z)|z)$. We have
\begin{align*}
    &I(S;F|Z=z)\\
    &=\sum_{f:p(f|z)>0}p(f|z)
    D\left(
        p_{S|FZ}(\cdot|f,z)
        \middle\|
        p_{S|Z}(\cdot|z)
    \right).
\end{align*}
If $a>0$, then, for every $s\in\mathcal{S}$,
\begin{equation*}
    p(s|z)
    =\sum_{f:p(f|z)>0}p(f|z)p(s|f,z)
    \geq a\,p(s|f_0(z),z),
\end{equation*}
which implies
\begin{equation*}
    D\left(
        p_{S|FZ}(\cdot|f_0(z),z)
        \middle\|
        p_{S|Z}(\cdot|z)
    \right)
    \leq-\log a.
\end{equation*}
If $a=0$, the term corresponding to $f_0(z)$
is absent from the sum.

Moreover, for every $f$ with $p(f|z)>0$,
\begin{align*}
    &D\left(
        p_{S|F,Z}(\cdot|f,z)
        \middle\|
        p_{S|Z}(\cdot|z)
    \right)\\
    &\leq\sum_s p(s|f,z)\log\frac{1}{p(s|z)}\\
    &\leq\log\frac{1}{\theta},
\end{align*}
where the last inequality follows from \eqref{eq-lem-flag-1}.
Consequently,
\begin{align*}
    I(S;F|Z=z)
    &\leq-a\log a+(1-a)\log\frac{1}{\theta}\\
    &\leq C_\theta(1-a)\\
    &=C_\theta
    P\{F\neq f_0(z)|Z=z\},
\end{align*}
where the second inequality follows from
$-a\log a\leq 1-a$ for $a\in[0,1]$,
with the convention $0\log 0=0$.
Averaging over $Z$ gives
\begin{align}
    I(S;F|Z)
    &\leq C_\theta
        \sum_z p_Z(z)
        P\{F\neq f_0(z)|Z=z\}
        \notag\\
    &=C_\theta P\{F\neq f_0(Z)\},
\end{align}
which completes the proof.

\section{Proof of Lemma \ref{lem-loc}}\label{app-lem-loc}

We first make two changes at the $Y$ encoder.
The first change reveals $Y$ on selected events.
The second change adds a reconstruction variable
to the auxiliary variable.
Lemma~\ref{lem-flag} bounds the increase in mutual
information, while the decrease in distortion
compensates for this increase when $\mu$ is sufficiently
large. We then give the corresponding calculation for $X$.

\smallskip
\noindent\textit{Step 1: Fix the distribution and constants.}

First consider constant $Q$. Fix an arbitrary WA tuple
\[
\gamma_{\mathrm{WA}}
=(W,U,V,Q,\hat x_0,\hat y_0)
\in\Gamma_{\mathrm{WA}},
\]
with joint distribution
\[
p_{SXY}(s,x,y)p_W(w)
p_{U|XW}(u|x,w)p_{V|YW}(v|y,w),
\]
and reconstructions
\[
\hat X_0=\hat x_0(U,V),
\qquad
\hat Y_0=\hat y_0(U,V).
\]

Define
\begin{align}
\rho
&=\min_{x,y}
\frac{p_{XY}(x,y)}{p_X(x)p_Y(y)}>0,
\nonumber\\
L
&=\max_{x,y}
\frac{p_{XY}(x,y)}{p_X(x)p_Y(y)}<\infty,
\nonumber\\
\theta
&=\min_{s,x,y}p_{S|XY}(s|x,y)>0,
\nonumber\\
C_\theta
&=1+\log\frac1\theta.
\end{align}

The source bounds
\[
\rho p_X(x)
\le p_{X|Y}(x|y)
\le Lp_X(x)
\]
give
\[
\rho p(u|w)
\le p(u|y,w)
\le Lp(u|w).
\]
Indeed,
\begin{align}
p(u|y,w)
&=\sum_xp(u|x,w)p_{X|Y}(x|y)
\nonumber\\
&\ge\rho\sum_xp(u|x,w)p_X(x)
\nonumber\\
&=\rho p(u|w),
\end{align}
and the upper bound follows similarly.

Since $U-(Y,W)-V$,
\begin{align}
p(u,y|v,w)
&=p(y|v,w)p(u|y,v,w)
\nonumber\\
&=p(y|v,w)p(u|y,w)
\nonumber\\
&\ge\rho p(u|w)p(y|v,w).
\end{align}

\smallskip
\noindent\textit{Step 2: Add $Y$ on the selected events.}

For $0<\xi<1$, define
\begin{align}
e(v,w)&=1-\max_y p(y|v,w),
\nonumber\\
E_1&=\{e(V,W)>\xi\},
\nonumber\\
\alpha&=P(E_1),
\end{align}
and let
\[
F=
\begin{cases}
Y,&E_1,\\
\star,&E_1^c,
\end{cases}
\qquad
V_1=(V,F).
\]

The decoder uses
\[
\hat y_1(u,(v,f))=
\begin{cases}
f,&f\in\mathcal Y,\\
\hat y_0(u,v),&f=\star,
\end{cases}
\]
and retains the original $X$ reconstruction by setting
\[
\hat x_1(u,(v,f))=\hat x_0(u,v).
\]

Define the modified WA tuple
\[
\gamma_{\mathrm{WA},1}
=(W,U,V_1,Q,\hat x_1,\hat y_1).
\]

By the definition of $\mathcal L_{\mathrm{WA},S}$,
we have
\begin{align}
&\mathcal L_{\mathrm{WA},S}(\gamma_{\mathrm{WA},1})
-\mathcal L_{\mathrm{WA},S}(\gamma_{\mathrm{WA}})
\nonumber\\
&=I(S;V_1|U)-I(S;V|U)
+I(Y;V_1|S,W)-I(Y;V|S,W)
+\mu\big(
\mathbb E[d_Y(Y,\hat Y_1)]
-\mathbb E[d_Y(Y,\hat Y_0)]
\big)
\nonumber\\
&=I(S;V,F|U)-I(S;V|U)
+I(Y;V,F|S,W)-I(Y;V|S,W)
+\mu\big(
\mathbb E[d_Y(Y,\hat Y_1)]
-\mathbb E[d_Y(Y,\hat Y_0)]
\big)
\nonumber\\
&\overset{(a)}{=}
I(S;F|U,V)+I(Y;F|S,W,V)
+\mu\big(
\mathbb E[d_Y(Y,\hat Y_1)]
-\mathbb E[d_Y(Y,\hat Y_0)]
\big)
\nonumber\\
&\overset{(b)}{\le}
(C_\theta+\log|\mathcal Y|)\alpha
+\mu\big(
\mathbb E[d_Y(Y,\hat Y_1)]
-\mathbb E[d_Y(Y,\hat Y_0)]
\big)
\nonumber\\
&\overset{(c)}{=}
(C_\theta+\log|\mathcal Y|)\alpha
-\mu
\sum_{\substack{v,w:\\e(v,w)>\xi}}
p(v,w)
\sum_{u,y}p(u,y|v,w)
d_Y(y,\hat y_0(u,v))
\nonumber\\
&\overset{(d)}{\le}
(C_\theta+\log|\mathcal Y|)\alpha
-\mu d_{Y,-}
\sum_{\substack{v,w:\\e(v,w)>\xi}}
p(v,w)
\sum_{u,y}p(u,y|v,w)
\mathbf1\{\hat y_0(u,v)\ne y\}
\nonumber\\
&\overset{(e)}{\le}
(C_\theta+\log|\mathcal Y|)\alpha
-\mu d_{Y,-}\rho
\sum_{\substack{v,w:\\e(v,w)>\xi}}
p(v,w)
\sum_up(u|w)
\sum_yp(y|v,w)
\mathbf1\{\hat y_0(u,v)\ne y\}
\nonumber\\
&=(C_\theta+\log|\mathcal Y|)\alpha
-\mu d_{Y,-}\rho
\sum_{\substack{v,w:\\e(v,w)>\xi}}
p(v,w)
\sum_up(u|w)
\big[1-p(Y=\hat y_0(u,v)|v,w)\big]
\nonumber\\
&\overset{(f)}{\le}
(C_\theta+\log|\mathcal Y|)\alpha
-\mu d_{Y,-}\rho
\sum_{\substack{v,w:\\e(v,w)>\xi}}
p(v,w)
\left(1-\max_yp(y|v,w)\right)
\nonumber\\
&=(C_\theta+\log|\mathcal Y|)\alpha
-\mu d_{Y,-}\rho
\sum_{\substack{v,w:\\e(v,w)>\xi}}
p(v,w)e(v,w)
\nonumber\\
&\overset{(g)}{\le}
(C_\theta+\log|\mathcal Y|)\alpha
-\mu d_{Y,-}\rho\xi
\sum_{\substack{v,w:\\e(v,w)>\xi}}p(v,w)
\nonumber\\
&=
\left(C_\theta+\log|\mathcal Y|
-\mu d_{Y,-}\rho\xi\right)\alpha.
\end{align}

Here (a) follows from the chain rule
\begin{align}
I(S;V,F|U)
&=I(S;V|U)+I(S;F|U,V),
\nonumber\\
I(Y;V,F|S,W)
&=I(Y;V|S,W)
+I(Y;F|S,W,V).
\end{align}

Step (b) follows from Lemma~\ref{lem-flag}
with $Z=(U,V)$, choosing the constant reference
function $f_0(u,v)=\star$.

To verify its assumption, observe that
$S-(X,Y)-(U,V)$. Thus, for every supported $(u,v)$,
\begin{align}
p_{S|UV}(s|u,v)
&=\sum_{x,y}p_{S|XY}(s|x,y)
p_{XY|UV}(x,y|u,v)
\ge\theta.
\end{align}
Applying Lemma~\ref{lem-flag} gives
\begin{align}
I(S;F|U,V)
&\le C_\theta P\{F\ne f_0(U,V)\}
\nonumber\\
&=C_\theta P(F\ne\star)
\nonumber\\
&=C_\theta P(E_1)
\nonumber\\
&=C_\theta\alpha.
\end{align}

Moreover, since $E_1$ is determined by $(V,W)$,
we have
\begin{align}
&I(Y;F|S,W,V)
\nonumber\\
&=H(F|S,W,V)-H(F|Y,S,W,V)
\nonumber\\
&\overset{(h)}{=}H(F|S,W,V)
\nonumber\\
&=\sum_{v,w}p(v,w)
H(F|S,V=v,W=w)
\nonumber\\
&=\sum_{\substack{v,w:\\e(v,w)>\xi}}
p(v,w)H(Y|S,V=v,W=w)
\nonumber\\
&\le
\sum_{\substack{v,w:\\e(v,w)>\xi}}
p(v,w)\log|\mathcal Y|
\nonumber\\
&=\alpha\log|\mathcal Y|.
\end{align}
Here (h) follows because $F$ is determined by
$(Y,V,W)$. Also, $F=Y$ when $e(v,w)>\xi$,
whereas $F=\star$ otherwise.

Step (c) follows because
\[
\hat Y_1=
\begin{cases}
Y,&E_1,\\
\hat Y_0,&E_1^c,
\end{cases}
\]
and $d_Y(y,y)=0$. Indeed,
\begin{align}
&\mathbb E[d_Y(Y,\hat Y_1)]
-\mathbb E[d_Y(Y,\hat Y_0)]
\nonumber\\
&=-\mathbb E[
d_Y(Y,\hat Y_0)\mathbf1\{E_1\}]
\nonumber\\
&=-\sum_{\substack{v,w:\\e(v,w)>\xi}}
p(v,w)\sum_{u,y}p(u,y|v,w)
d_Y(y,\hat y_0(u,v)).
\end{align}

Step (d) follows from the lower bound
on nonzero distortion:
\[
d_Y(y,\hat y)
\ge d_{Y,-}\mathbf1\{y\ne\hat y\}.
\]

Step (e) follows from the conditional probability
bound established in Step 1:
\begin{align}
p(u,y|v,w)
&=p(y|v,w)p(u|y,w)
\nonumber\\
&\ge\rho p(u|w)p(y|v,w).
\end{align}

Step (f) follows from
\[
p(Y=\hat y_0(u,v)|v,w)
\le\max_yp(y|v,w),
\]
together with $\sum_up(u|w)=1$.

Finally, (g) follows because $e(v,w)>\xi$
on the summation domain and
\[
\sum_{\substack{v,w:\\e(v,w)>\xi}}
p(v,w)=P(E_1)=\alpha.
\]

Hence, if
\[
\mu\ge
\frac{C_\theta+\log|\mathcal Y|}
{d_{Y,-}\rho\xi},
\]
then
\[
\mathcal L_{\mathrm{WA},S}(\gamma_{\mathrm{WA},1})
\le
\mathcal L_{\mathrm{WA},S}(\gamma_{\mathrm{WA}}).
\]

Furthermore, for every supported $(v_1,w)$,
\[
\max_yp(y|v_1,w)\ge1-\xi.
\]
Indeed, if $F\in\mathcal Y$, then $Y$ is
determined exactly by $V_1$. If $F=\star$,
the conditional distribution of $Y$ given
$(V_1,W)$ is the same as that given $(V,W)$,
and its maximum probability is at least $1-\xi$.

\smallskip
\noindent\textit{Step 3: Put the chosen reconstruction
variable in $V_2$.}

Choose
\[
b(v_1,w)\in
\operatorname*{arg\,max}_y p(y|v_1,w)
\]
with a fixed rule for ties, and define
\[
B=b(V_1,W),
\qquad
V_2=(V_1,B).
\]

The decoder uses $\hat Y_2=B$ and retains
the original $X$ reconstruction. Define
\[
\gamma_{\mathrm{WA},2}
=(W,U,V_2,Q,\hat x_2,\hat y_2),
\]
where
\begin{align}
\hat x_2(u,((v,f),b))
&=\hat x_0(u,v),
\nonumber\\
\hat y_2(u,((v,f),b))
&=b.
\end{align}

Let
\[
\beta=P\{\hat y_1(U,V_1)\ne B\}.
\]

By the definition of $\mathcal L_{\mathrm{WA},S}$,
we have
\begin{align}
&\mathcal L_{\mathrm{WA},S}(\gamma_{\mathrm{WA},2})
-\mathcal L_{\mathrm{WA},S}(\gamma_{\mathrm{WA},1})
\nonumber\\
&=I(S;V_2|U)-I(S;V_1|U)
+I(Y;V_2|S,W)-I(Y;V_1|S,W)
+\mu\big(
\mathbb E[d_Y(Y,\hat Y_2)]
-\mathbb E[d_Y(Y,\hat Y_1)]
\big)
\nonumber\\
&=I(S;B|U,V_1)+I(Y;B|S,W,V_1)
+\mu\big(
\mathbb E[d_Y(Y,\hat Y_2)]
-\mathbb E[d_Y(Y,\hat Y_1)]
\big)
\nonumber\\
&\overset{(a)}{=}
I(S;B|U,V_1)
+\mu\big(
\mathbb E[d_Y(Y,\hat Y_2)]
-\mathbb E[d_Y(Y,\hat Y_1)]
\big)
\nonumber\\
&\overset{(b)}{\le}
C_\theta\beta
+\mu\big(
\mathbb E[d_Y(Y,\hat Y_2)]
-\mathbb E[d_Y(Y,\hat Y_1)]
\big)
\nonumber\\
&=C_\theta\beta
+\mu\sum_{u,v_1,w}p(u,v_1,w)
\cdot\sum_y p(y|u,v_1,w)
\big[
d_Y(y,b(v_1,w))
-d_Y(y,\hat y_1(u,v_1))
\big]
\nonumber\\
&=C_\theta\beta
+\mu\sum_{u,v_1,w}p(u,v_1,w)
\cdot
\mathbf1\{\hat y_1(u,v_1)\ne b(v_1,w)\}
\cdot\sum_y p(y|u,v_1,w)
\big[
d_Y(y,b(v_1,w))
-d_Y(y,\hat y_1(u,v_1))
\big]
\nonumber\\
&\overset{(c)}{\le}
C_\theta\beta
+\mu\sum_{u,v_1,w}p(u,v_1,w)
\cdot
\mathbf1\{\hat y_1(u,v_1)\ne b(v_1,w)\}
\cdot
\big[
d_{Y,+}P(Y\ne B|u,v_1,w)
-d_{Y,-}P(Y=B|u,v_1,w)
\big]
\nonumber\\
&=C_\theta\beta
+\mu\sum_{u,v_1,w}p(u,v_1,w)
\cdot
\mathbf1\{\hat y_1(u,v_1)\ne b(v_1,w)\}
\cdot
\big[
(d_{Y,+}+d_{Y,-})
P(Y\ne B|u,v_1,w)-d_{Y,-}
\big]
\nonumber\\
&\overset{(d)}{\le}
C_\theta\beta
+\mu\sum_{u,v_1,w}p(u,v_1,w)
\cdot
\mathbf1\{\hat y_1(u,v_1)\ne b(v_1,w)\}
\cdot
\left[
(d_{Y,+}+d_{Y,-})\frac L\rho\xi
-d_{Y,-}
\right]
\nonumber\\
&=\left[
C_\theta-\mu d_{Y,-}
+\mu(d_{Y,+}+d_{Y,-})\frac L\rho\xi
\right]\beta
\nonumber\\
&\overset{(e)}{\le}
\left(C_\theta-\frac{\mu d_{Y,-}}2\right)\beta.
\end{align}

Here (a) follows because $B$ is determined
by $(V_1,W)$, so
\[
I(Y;B|S,W,V_1)=0.
\]

Step (b) follows from Lemma~\ref{lem-flag}
with $Z=(U,V_1)$ and the reference function
$f_0(U,V_1)=\hat y_1(U,V_1)$.

Indeed, since $S-(X,Y)-(U,V_1)$,
\begin{align}
p_{S|UV_1}(s|u,v_1)
&=\sum_{x,y}p_{S|XY}(s|x,y)
p_{XY|UV_1}(x,y|u,v_1)
\ge\theta.
\end{align}
Thus,
\begin{align}
I(S;B|U,V_1)
&\le C_\theta
P\{B\ne\hat y_1(U,V_1)\}
=C_\theta\beta.
\end{align}

Step (c) follows from the distortion bounds.
Whenever
$\hat y_1(u,v_1)\ne b(v_1,w)$,
\[
d_Y(y,b(v_1,w))
\le
d_{Y,+}
\mathbf1\{y\ne b(v_1,w)\},
\]
and
\[
d_Y(y,\hat y_1(u,v_1))
\ge
d_{Y,-}
\mathbf1\{y=b(v_1,w)\}.
\]

Consequently,
\begin{align}
&\sum_y p(y|u,v_1,w)
\big[
d_Y(y,b(v_1,w))
-d_Y(y,\hat y_1(u,v_1))
\big]
\nonumber\\
&\le
d_{Y,+}P(Y\ne B|u,v_1,w)
-d_{Y,-}P(Y=B|u,v_1,w).
\end{align}

To justify (d), recall from Step 1 that
\[
\rho p(u|w)
\le p(u|y,w)
\le Lp(u|w).
\]

Since $U-(Y,W)-V_1$, Bayes' rule gives
\begin{align}
&p(y|u,v_1,w)
\nonumber\\
&=
\frac{p(y|v_1,w)p(u|y,v_1,w)}
{\sum_{y'}p(y'|v_1,w)p(u|y',v_1,w)}
\nonumber\\
&=
\frac{p(y|v_1,w)p(u|y,w)}
{\sum_{y'}p(y'|v_1,w)p(u|y',w)}
\nonumber\\
&\le
\frac{Lp(u|w)p(y|v_1,w)}
{\rho p(u|w)\sum_{y'}p(y'|v_1,w)}
\nonumber\\
&=\frac L\rho p(y|v_1,w).
\end{align}

Together with
\[
\max_y p(y|v_1,w)\ge1-\xi,
\]
this gives
\begin{align}
&P(Y\ne B|u,v_1,w)
\nonumber\\
&=\sum_{y\ne b(v_1,w)}p(y|u,v_1,w)
\nonumber\\
&\le\frac L\rho
\sum_{y\ne b(v_1,w)}p(y|v_1,w)
\nonumber\\
&=\frac L\rho
\left(1-p(Y=b(v_1,w)|v_1,w)\right)
\nonumber\\
&\le\frac L\rho\xi.
\end{align}

Step (e) follows by choosing $\xi$ such that
\[
\frac L\rho\xi
\le
\frac{d_{Y,-}}
{2(d_{Y,-}+d_{Y,+})},
\]
which implies
\[
d_{Y,-}
-(d_{Y,+}+d_{Y,-})\frac L\rho\xi
\ge\frac{d_{Y,-}}2.
\]

Therefore, if
\[
\mu\ge\frac{2C_\theta}{d_{Y,-}},
\]
then
\[
\mathcal L_{\mathrm{WA},S}(\gamma_{\mathrm{WA},2})
\le
\mathcal L_{\mathrm{WA},S}(\gamma_{\mathrm{WA},1}).
\]

For every supported $w$,
\begin{align}
P(B\ne Y|W=w)
&=\sum_{v_1}p(v_1|w)
P(B\ne Y|v_1,w)
\le\xi.
\end{align}

Since $Y$ is independent of $W$,
\begin{align}
&P(B\ne y|Y=y,W=w)
\nonumber\\
&=\frac{P(B\ne y,Y=y|W=w)}{p_Y(y)}
\nonumber\\
&\le\frac{P(B\ne Y|W=w)}{p_Y(y)}
\nonumber\\
&\le\frac{\xi}{p_Y(y)}.
\end{align}

For the prescribed $\delta>0$ and
$\varepsilon\in(0,1)$, choose
\begin{align}
    \xi
    &:=
    \min\left\{
        \frac{1}{2},
        \varepsilon,
        \delta p_{Y,\min},
        \frac{\rho d_{Y,-}}
        {2L(d_{Y,-}+d_{Y,+})}
    \right\},
    \notag\\
    \mu_0
    &:=
    \max\left\{
        \frac{C_\theta+\log|\mathcal{Y}|}
        {d_{Y,-}\rho\xi},
        \frac{2C_\theta}{d_{Y,-}}
    \right\}<\infty,
    \label{eq:localization-threshold-Y}
\end{align}
where
\[
    p_{Y,\min}:=
    \min_{y\in\mathcal{Y}}p_Y(y)>0.
\]
These constants depend only on $p_{SXY}$,
$d_Y$, $\delta$, and $\varepsilon$,
and are independent of $r$, $\lambda$,
and the WA auxiliary random variables.

For every $\mu\ge\mu_0$, Steps 2 and 3 give
\begin{align}
\mathcal L_{\mathrm{WA},S}(\gamma_{\mathrm{WA},2})
&\le
\mathcal L_{\mathrm{WA},S}(\gamma_{\mathrm{WA},1})
\le
\mathcal L_{\mathrm{WA},S}(\gamma_{\mathrm{WA}}).
\end{align}

Moreover,
\begin{align}
\sup_{w,y}\sum_{b\ne y}K_w(b|y)
&=\sup_{w,y}
P(B\ne y|Y=y,W=w)
\le\delta.
\end{align}

Furthermore, since $B=b(V_1,W)$ is a
deterministic function of $(V_1,W)$,
for every supported $(v_1,b,w)$ we have
\begin{align}
    p_{Y|V_1,B,W}(b|v_1,b,w)
    &=p_{Y|V_1,W}(b|v_1,w)
    \notag\\
    &=\max_{y\in\mathcal{Y}}
    p_{Y|V_1,W}(y|v_1,w)
    \notag\\
    &\geq 1-\xi
    \notag\\
    &\geq 1-\varepsilon.
\end{align}
Since $V'=V_2=(V,F,B)$, it follows that
\begin{equation}
    p_{Y|V',W}(b|v',w)
    \geq 1-\varepsilon
\end{equation}
for every supported $(v',w)$, where $b$
is the reconstruction component of $v'$.
This establishes the desired pointwise
posterior bound.

Taking $V'=V_2$ proves the $Y$-terminal statement.

\smallskip
\noindent\textit{Step 4: Give the calculation for $X$.}

Start from the original WA tuple.
For $0<\xi_X<1$, define
\begin{align}
e_X(u,w)
&=1-\max_xp(x|u,w),
\nonumber\\
E_X
&=\{e_X(U,W)>\xi_X\},
\nonumber\\
\alpha_X
&=P(E_X),
\end{align}
and let
\[
F_X=
\begin{cases}
X,&E_X,\\
\star,&E_X^c,
\end{cases}
\qquad
U_1=(U,F_X).
\]

The decoder uses
\[
\hat x_{X,1}((u,f),v)=
\begin{cases}
f,&f\in\mathcal X,\\
\hat x_0(u,v),&f=\star,
\end{cases}
\]
and keeps the original $Y$ reconstruction.
Let $\gamma_{\mathrm{WA},X,1}$ denote the
modified WA tuple.

By the definition of $\mathcal L_{\mathrm{WA},S}$,
we have
\begin{align}
&\mathcal L_{\mathrm{WA},S}
(\gamma_{\mathrm{WA},X,1})
-\mathcal L_{\mathrm{WA},S}
(\gamma_{\mathrm{WA}})
\nonumber\\
&=rI(S;F_X|U)
+I(S;V|U,F_X)-I(S;V|U)
+rI(X;F_X|S,W,U)
+\lambda\big(
\mathbb E[d_X(X,\hat X_{X,1})]
-\mathbb E[d_X(X,\hat X_0)]
\big)
\nonumber\\
&\overset{(a)}{=}
(r-1)I(S;F_X|U)
+I(S;F_X|U,V)
+rI(X;F_X|S,W,U)
+\lambda\big(
\mathbb E[d_X(X,\hat X_{X,1})]
-\mathbb E[d_X(X,\hat X_0)]
\big)
\nonumber\\
&\overset{(b)}{\le}
(C_\theta+\log|\mathcal X|)\alpha_X
+\lambda\big(
\mathbb E[d_X(X,\hat X_{X,1})]
-\mathbb E[d_X(X,\hat X_0)]
\big)
\nonumber\\
&\overset{(c)}{\le}
(C_\theta+\log|\mathcal X|
-\lambda d_{X,-}\rho\xi_X)\alpha_X.
\end{align}

Here (a) follows from the chain rule
\begin{align}
&I(S;V|U,F_X)-I(S;V|U)
=I(S;F_X|U,V)-I(S;F_X|U).
\end{align}

Step (b) follows from $r\le1$,
Lemma~\ref{lem-flag} with $Z=(U,V)$
and the constant reference function
$f_0(u,v)=\star$, and
\begin{align}
I(S;F_X|U,V)
&\le C_\theta\alpha_X,
\nonumber\\
rI(X;F_X|S,W,U)
&\le\alpha_X\log|\mathcal X|.
\end{align}

Step (c) follows by the same argument
as in Step 2. Indeed, the source bounds
and $V-(X,W)-U$ give
\[
p(v,x|u,w)
\ge\rho p(v|w)p(x|u,w).
\]

Hence, on $E_X$, the original $X$
reconstruction has error probability greater
than $\rho\xi_X$. Since the new reconstruction
equals $X$ on $E_X$ and is unchanged otherwise,
\begin{align}
&\mathbb E[d_X(X,\hat X_0)]
-\mathbb E[d_X(X,\hat X_{X,1})]
\ge d_{X,-}\rho\xi_X\alpha_X.
\end{align}

After the first change,
\[
\max_xp(x|u_1,w)\ge1-\xi_X.
\]

Choose
\[
a(u_1,w)\in
\operatorname*{arg\,max}_xp(x|u_1,w)
\]
with a fixed rule for ties, and define
\[
A=a(U_1,W),
\qquad
U_2=(U_1,A).
\]

The decoder uses $\hat X_{X,2}=A$
and keeps the original $Y$ reconstruction.
Let $\gamma_{\mathrm{WA},X,2}$ denote the
resulting WA tuple.

As in Step 3, Bayes' rule gives
\[
P(X\ne A|u_1,v,w)
\le\frac L\rho\xi_X.
\]

If
\[
\frac L\rho\xi_X
\le
\frac{d_{X,-}}
{2(d_{X,-}+d_{X,+})},
\]
then replacing $\hat X_{X,1}$ with $A$
decreases the conditional expected distortion
by at least $d_{X,-}/2$ whenever the two
reconstructions differ.

Let
\[
\beta_X=P\{\hat X_{X,1}\ne A\}.
\]

By the definition of $\mathcal L_{\mathrm{WA},S}$,
we have
\begin{align}
&\mathcal L_{\mathrm{WA},S}
(\gamma_{\mathrm{WA},X,2})
-\mathcal L_{\mathrm{WA},S}
(\gamma_{\mathrm{WA},X,1})
\nonumber\\
&=(r-1)I(S;A|U_1)
+I(S;A|U_1,V)
+rI(X;A|S,W,U_1)
+\lambda\big(
\mathbb E[d_X(X,\hat X_{X,2})]
-\mathbb E[d_X(X,\hat X_{X,1})]
\big)
\nonumber\\
&\overset{(a)}{\le}
I(S;A|U_1,V)
+\lambda\big(
\mathbb E[d_X(X,\hat X_{X,2})]
-\mathbb E[d_X(X,\hat X_{X,1})]
\big)
\nonumber\\
&\overset{(b)}{\le}
\left(
C_\theta-\frac{\lambda d_{X,-}}2
\right)\beta_X.
\end{align}

Here (a) follows from $r\le1$ and
\[
I(X;A|S,W,U_1)=0,
\]
because $A$ is determined by $(U_1,W)$.

Step (b) follows from Lemma~\ref{lem-flag}
with $Z=(U_1,V)$ and the reference function
\[
f_0(U_1,V)=\hat x_{X,1}(U_1,V),
\]
together with the distortion bound
established above.

For the prescribed $\delta>0$ and
$\varepsilon\in(0,1)$, choose
\begin{align}
    \xi_X
    &:=
    \min\left\{
        \frac{1}{2},
        \varepsilon,
        \delta p_{X,\min},
        \frac{\rho d_{X,-}}
        {2L(d_{X,-}+d_{X,+})}
    \right\},
    \notag\\
    \lambda_0
    &:=
    \max\left\{
        \frac{C_\theta+\log|\mathcal{X}|}
        {d_{X,-}\rho\xi_X},
        \frac{2C_\theta}{d_{X,-}}
    \right\}<\infty,
    \label{eq:localization-threshold-X}
\end{align}
where
\[
    p_{X,\min}:=
    \min_{x\in\mathcal{X}}p_X(x)>0.
\]
These constants depend only on $p_{SXY}$,
$d_X$, $\delta$, and $\varepsilon$,
and are independent of $r$, $\mu$,
and the WA auxiliary random variables.

For every $\lambda\ge\lambda_0$,
we obtain
\begin{align}
\mathcal L_{\mathrm{WA},S}
(\gamma_{\mathrm{WA},X,2})
&\le
\mathcal L_{\mathrm{WA},S}
(\gamma_{\mathrm{WA},X,1})
\le
\mathcal L_{\mathrm{WA},S}
(\gamma_{\mathrm{WA}}).
\end{align}

Moreover, the same argument as in Step 3 gives
\[
P(X\ne A|W=w)\le\xi_X.
\]

Since $X$ is independent of $W$,
\begin{align}
P(A\ne x|X=x,W=w)
&\le
\frac{P(A\ne X|W=w)}{p_X(x)}
\nonumber\\
&\le\frac{\xi_X}{p_X(x)}
\nonumber\\
&\le\delta.
\end{align}

Moreover, since $A=a(U_1,W)$ is a
deterministic function of $(U_1,W)$,
for every supported $(u_1,a,w)$,
\begin{align}
    p_{X|U_1,A,W}(a|u_1,a,w)
    &=p_{X|U_1,W}(a|u_1,w)
    \notag\\
    &=\max_{x\in\mathcal{X}}
    p_{X|U_1,W}(x|u_1,w)
    \notag\\
    &\geq 1-\xi_X
    \notag\\
    &\geq 1-\varepsilon.
\end{align}
Therefore, with $U'=U_2=(U,F_X,A)$,
\begin{equation}
    p_{X|U',W}(a|u',w)
    \geq 1-\varepsilon
\end{equation}
for every supported $(u',w)$, where $a$
is the reconstruction component of $u'$. This proves the symmetric $X$-terminal statement.

Finally, for nonconstant $Q$, apply the same
construction conditionally on each supported
$Q=q$. Since $(W,Q)$ is independent of
$(S,X,Y)$, the conditional source law
remains $p_{SXY}$.
Hence, the same constants
$\xi$, $\xi_X$, $\mu_0$, and $\lambda_0$
apply to every supported $q$.
The forward-channel bounds and the pointwise
posterior bounds therefore hold conditionally
on each supported time-sharing value.
Averaging the corresponding weighted
rate-distortion inequalities over $Q$
establishes the desired cost comparison
for general WA tuples.
This completes the proof.

\section{Proof of Lemma \ref{lem-KLbound}}\label{app-lem-KLbound}

Denote $m=|\mathcal{A}|$. First, we prove the statement \eqref{eq:global-kl-coercivity}. Denote
\[
    b\coloneqq 1-p(a),\qquad
    t\coloneqq 1-q(a).
\]
Thus, $0\leq b\leq\epsilon$ and $0\leq t\leq 1$.
We divide the discussion into two cases $t\geq\sqrt{\epsilon}$ and
$t<\sqrt{\epsilon}$.

If $D(q\Vert p)=+\infty$, the desired inequalities are
immediate. Hence, in the following arguments, we may assume
that $D(q\Vert p)<\infty$. Coordinates outside the support
of $p$ then also have zero mass under $q$. Boundary cases
with zero coordinates are handled by continuity. If $b=t=0$, $p(a)=q(a)=1$ and the asserted inequality is trivial. If $b=0$ and $t>0$, the divergence is infinite, so we may assume $b>0$.

\medskip
\noindent
\textit{Case 1: $t\geq\sqrt{\epsilon}$.}

Denoting the binary entropy function by $h(t)\triangleq-t\log t-(1-t)\log(1-t)$, we have
\begin{align}
    D(q\Vert p)&=\sum_{i\in\mathcal A}q(i)\log\frac{q(i)}{p(i)}\\
    &\geq
    t\log\frac{t}{b}
    +(1-t)\log\frac{1-t}{1-b}\label{eq-lemma-KLlb-s1-c1-log-sum}\\
    &=t\log\frac{1}{b}
      +(1-t)\log\frac{1}{1-b}
      -h(t)\\
    &\geq t\log\frac{1}{\epsilon}-h(t).
    \label{eq-lemma-KLlb-s1-c1-b}
\end{align}
where \eqref{eq-lemma-KLlb-s1-c1-log-sum} is from the log-sum inequality, \eqref{eq-lemma-KLlb-s1-c1-b} is from $b\leq\epsilon$.

The binary entropy function can be upper bounded by
\begin{align}
    h(t)&=t\log \frac1t+(1-t)\log\frac{1}{1-t}\\
    &=t\log \frac1t+t\cdot\frac{1-t}{t}\log\left[1+\frac{t}{1-t}\right]\\
    &\leq t\left(1+\log\frac{1}{t}\right)\label{eq-lemma-KLlb-s1-c1-3}\\
    &\leq t\left(1+\frac12\log\frac{1}{\epsilon}\right).\label{eq-lemma-KLlb-s1-c1-4}
\end{align}
where \eqref{eq-lemma-KLlb-s1-c1-3} is from $\log(1+x)\leq x$ for $x\geq0$, \eqref{eq-lemma-KLlb-s1-c1-4} is from $t\geq\sqrt{\epsilon}$.

Substituting into \eqref{eq-lemma-KLlb-s1-c1-b}, we have
\begin{align}
    D(q\Vert p)
    \geq
    t\left(
        \frac12\log\frac{1}{\epsilon}-1
    \right).
\end{align}
Choose $\epsilon_0\leq e^{-4}$. Then
$\frac12\log(1/\epsilon)-1
\geq\frac14\log(1/\epsilon)$, and hence
\begin{equation}
    D(q\Vert p)
    \geq
    \frac{t}{4}\log\frac{1}{\epsilon}.
    \label{eq-lemma-KLlb-s1-c1-5}
\end{equation}

Now, we relate $t$ to the Euclidean distance between
$p$ and $q$. Since
\[
    \sum_{x\neq a}p(x)=b,
    \qquad
    \sum_{x\neq a}q(x)=t,
\]
the triangle inequality gives
\begin{align}
    \|q-p\|_1
    &=
    |q(a)-p(a)|
    +\sum_{x\neq a}|q(x)-p(x)|
    \nonumber\\
    &\leq |t-b|+(t+b)
    \nonumber\\
    &\leq 2(t+b).
    \label{eq:l1-distance-tail}
\end{align}
Moreover, $b\leq\epsilon\leq t$ because
$t\geq\sqrt{\epsilon}$ and $\epsilon\leq1$.
Consequently,
\[
    \|q-p\|_2^2
    \leq \|q-p\|_1^2
    \leq 4(t+b)^2
    \leq 16t^2
    \leq16t.
\]
It follows from \eqref{eq-lemma-KLlb-s1-c1-5} that
\begin{equation}
    D(q\Vert p)
    \geq
    \frac{1}{64}\log\frac{1}{\epsilon}
    \|q-p\|_2^2.
    \label{eq:global-bound-case1}
\end{equation}

\medskip
\noindent
\textit{Case 2: $t<\sqrt{\epsilon}$.}

In this case, the distributions $p$ and $q$ are both
concentrated near the vertex corresponding to $a$.
Define the line segment $p_u\triangleq (1-u)p+uq$ for $0\leq u\leq1$, and let $v\triangleq q-p$. For every $x\neq a$,
\begin{align}
    p_u(x)
    &=(1-u)p(x)+uq(x)
    \nonumber\\
    &\leq (1-u)b+ut
    \nonumber\\
    &\leq\max\{b,t\}
    \leq\sqrt{\epsilon}.
    \label{eq:segment-coordinate-bound}
\end{align}

Consider the negative entropy function
\[
    \phi(r)\triangleq\sum_{x\in\mathcal A}r(x)\log r(x).
\]
On the interior of the probability simplex, its Hessian is
diagonal, with
\[
    \nabla^2\phi(r)
    =
    \operatorname{diag}\left(
        \frac{1}{r(x)}:x\in\mathcal A
    \right).
\]
The Bregman-divergence representation of relative entropy
therefore gives
\begin{align}
    D(q\Vert p)
    &=
    \phi(q)-\phi(p)
    -\langle\nabla\phi(p),q-p\rangle
    \nonumber\\
    &=
    \int_0^1(1-u)
    v^{\mathsf T}\nabla^2\phi(p_u)v\,du
    \nonumber\\
    &=
    \int_0^1(1-u)
    \sum_{x\in\mathcal A}
    \frac{v(x)^2}{p_u(x)}\,du.
    \label{eq:kl-hessian-integral}
\end{align}
When some coordinates vanish, the same identity is understood
by restriction to the common support and by taking limits.

By \eqref{eq:segment-coordinate-bound},
\[
    \frac{1}{p_u(x)}
    \geq\frac{1}{\sqrt{\epsilon}},
    \qquad x\neq a.
\]
All terms in \eqref{eq:kl-hessian-integral} are nonnegative.
Dropping the term indexed by $a$ and using
$\int_0^1(1-u)\,du=1/2$, we obtain
\begin{equation}
    D(q\Vert p)
    \geq
    \frac{1}{2\sqrt{\epsilon}}
    \sum_{x\neq a}v(x)^2.
    \label{eq:hessian-tail-bound}
\end{equation}

Since $v=q-p$ has zero coordinate sum,
\[
    v(a)=-\sum_{x\neq a}v(x).
\]
By the Cauchy-Schwarz inequality,
\[
    v(a)^2
    \leq
    (m-1)\sum_{x\neq a}v(x)^2.
\]
It follows that
\begin{align}
    \|q-p\|_2^2
    &=v(a)^2+\sum_{x\neq a}v(x)^2
    \nonumber\\
    &\leq
    m\sum_{x\neq a}v(x)^2.
    \label{eq:zero-sum-norm-bound}
\end{align}
Combining \eqref{eq:hessian-tail-bound} and
\eqref{eq:zero-sum-norm-bound} gives
\begin{equation}
    D(q\Vert p)
    \geq
    \frac{1}{2m\sqrt{\epsilon}}
    \|q-p\|_2^2.
    \label{eq:hessian-bound-epsilon}
\end{equation}
For $\epsilon\leq e^{-4}$,
\[
    \frac{1}{\sqrt{\epsilon}}
    \geq\log\frac{1}{\epsilon}.
\]
Consequently,
\begin{equation}
    D(q\Vert p)
    \geq
    \frac{1}{2m}\log\frac{1}{\epsilon}
    \|q-p\|_2^2.
    \label{eq:global-bound-case2}
\end{equation}

Taking $c=\min\left\{\frac{1}{64},\frac{1}{2m}\right\}$ and $\epsilon_0=e^{-4}$ establishes
\eqref{eq:global-kl-coercivity} in both cases.

For the stronger bound when both distributions are localized, suppose $1-p(a)\leq\epsilon$ and $1-q(a)\leq\epsilon$.
For the same line segment $p_u=(1-u)p+uq$, every
off-$a$ coordinate satisfies $p_u(x)\leq\epsilon$ for $x\neq a$.
Repeating the Hessian argument in
\eqref{eq:kl-hessian-integral}, we obtain
\[
    D(q\Vert p)
    \geq
    \frac{1}{2\epsilon}
    \sum_{x\neq a}v(x)^2.
\]
Using \eqref{eq:zero-sum-norm-bound}, it follows that
\[
    D(q\Vert p)
    \geq
    \frac{1}{2m\epsilon}\|q-p\|_2^2.
\]
Thus \eqref{eq:local-kl-coercivity} holds with
$c=1/(2m)$, or with any smaller positive constant.
The proof is complete.

\section{Proof of Lemma \ref{lem-average}}\label{app-lem-average}

For use in the following proof, we record two formulas and
their short derivations. If a probability vector $R$ has positive
coordinates, $\log z\le z-1$ gives
\begin{equation}\label{eq:l5-KL-upper}
 \begin{aligned}
 D(P\|R)
 &\le\sum_iP(i)\left(\frac{P(i)}{R(i)}-1\right)
 =\sum_i\frac{(P(i)-R(i))^2}{R(i)}.
 \end{aligned}
\end{equation}
Next let $R_C$ depend only on $C$. Splitting the logarithm as
$\log[p_{A|B,C}/R_C]=\log[p_{A|B,C}/p_{A|C}]
+\log[p_{A|C}/R_C]$ and taking the expectation gives
\begin{equation}\label{eq:l5-reference-identity}
 \begin{aligned}
 \E D(p_{A|B,C}\|R_C)
 &=I(A;B|C)+\E D(p_{A|C}\|R_C)\\
 &\ge I(A;B|C).
 \end{aligned}
\end{equation}
The letters $A,B,C$ in this last identity denote arbitrary random
variables.

All logarithms are natural. Throughout the proof, $C$ denotes a finite
positive constant that depends only on the fixed law $p_{SXY}$ and its
alphabets; its value may differ between inequalities. Put
\[
 m=|\cX|,\quad n=|\cY|,\quad
 \gamma=\min_{s,y}p(y|s)>0,\quad
 \alpha=\min_{s,x}p(s|x)>0.
\]
The distributions $q_u,q_{uw},q_a$, the channels $K_w,\overline K$,
and $V_U,V_W,V_B$ are defined in \eqref{eq:l6-definitions}.

\medskip\noindent\emph{1) Exact decomposition.}
Under \eqref{eq:l6-original-law}, $S-X-(U,W)$ and
$W\ind(S,X)$. Consequently,
\begin{align}
&I(S;U)+I(X;U|S,W)
\notag\\
&\overset{(a)}{=}
 I(S;U|W)-I(S;W|U)+I(X;U|S,W)
\notag\\
&\overset{(b)}{=}
 I(X;U|W)-I(S;W|U)
\notag\\
&\overset{(c)}{=}
 I(X;U)+I(X;W|U)-I(S;W|U)
\notag\\
&\overset{(d)}{=}
 I(X;U)+I(X;W|S,U).
\label{eq:l6-first-identity}
\end{align}
The equalities use the following identities, respectively:
\par\noindent
(a) $I(S;W)=0$ and
$I(S;U|W)=I(S;U)+I(S;W|U)$.
\par\noindent
(b) $I(S;U|W)+I(X;U|S,W)=I(X;U|W)$, since
$I(S;U|X,W)=0$.
\par\noindent
(c) $I(X;U|W)=I(X;U)+I(X;W|U)$, since $I(X;W)=0$.
\par\noindent
(d) $I(X;W|U)-I(S;W|U)=I(X;W|S,U)$, since
$I(S;W|X,U)=0$.
\par

Under the comparison law \eqref{eq:l6-comparison-law},
$A=A(U)$, $U-S-\bar B$, and $(S,A)-Y-\bar B$. Hence
\begin{align}
I(Y;\bar B|A)
&=I(S,Y;\bar B|A)-I(S;\bar B|Y,A)
\notag\\
&=I(S;\bar B|A)+I(Y;\bar B|S,A)
\notag\\
&=I(S;\bar B|A)+I(Y;\bar B|S).
\notag
\end{align}
Write $\mathcal D$ for the information-cost difference. Using
\eqref{eq:l4-information-cost} and \eqref{eq:l6-first-identity},
\begin{align}
\mathcal D
&:=B_{r,S}^{\WA}(U,B,W)
  -rI(X;A)-I(Y;\bar B|A)
\notag\\
&=r\bigl[I(S;U)+I(X;U|S,W)\bigr]
 +I(S;B|U)+I(Y;B|S,W)
-rI(X;A)-I(Y;\bar B|A)
\notag\\
&\overset{(a)}{=}
 rI(X;U)+rI(X;W|S,U)
 +I(S;B|U)+I(Y;B|S,W)
-rI(X;A)-I(S;\bar B|A)-I(Y;\bar B|S)
\notag\\
&\overset{(b)}{=}
 rI(X;U|A)+rI(X;W|S,U)
+I(Y;B|S,W)-I(Y;\bar B|S)
+I(S;B|U)-I(S;\bar B|A)
\notag\\
&\overset{(c)}{=}
 rI(X;U|A)+rI(X;W|S,U)
+I(Y;B|S,W)-I(Y;\bar B|S)
+I(S;B|U)-I(S;\bar B|U)
 -I(U;\bar B|A).
\label{eq:l6-four-terms}
\end{align}
For the labeled steps:
\par\noindent
(a) Substitute \eqref{eq:l6-first-identity} and the preceding
expansion of $I(Y;\bar B|A)$.
\par\noindent
(b) $I(X;U)-I(X;A)=I(X;U|A)$, because $A=A(U)$.
\par\noindent
(c) $I(S;\bar B|A)=I(S;\bar B|U)+I(U;\bar B|A)$,
by $A=A(U)$ and $I(U;\bar B|S)=0$.
\par

\medskip\noindent\emph{2) Lower bounds for the two $X$ terms.}
By \eqref{eq:averaging-conditions},
$q_u(A(u))\ge1-\varepsilon$, and therefore
$q_a(a)\ge1-\varepsilon$ for each supported $a$.
For the first term, the local KL inequality of
Lemma~\ref{lem-KLbound} gives the full calculation
\begin{align}
I(X;U|A)
&=\sum_{a,u}p(a,u)
 D(p_{X|u,a}\|p_{X|a})
\notag\\
&\overset{(a)}{=}
 \sum_u p(u)D(q_u\|q_{A(u)})
\notag\\
&\overset{(b)}{\ge}
 \frac1{2m\varepsilon}
 \sum_up(u)\|q_u-q_{A(u)}\|_2^2
\notag\\
&=\frac{V_U}{2m\varepsilon}.
\label{eq:l6-U-bound}
\end{align}
(a) follows from $A=A(U)$.
\par\noindent
(b) applies the local KL bound to $q_u$ and $q_{A(u)}$,
both of which put mass at least $1-\varepsilon$ on $A(u)$.

For the second term, write $h_s(x)=p(s|x)$ and introduce the Bayes map
\[
 T_h(q)(x)=\frac{h(x)q(x)}{Z_h(q)},\qquad
 Z_h(q)=\sum_z h(z)q(z).
\]
If $0<h_-\le h(x)\le h_+$, then
\begin{align}
&T_h(q)(x)-T_h(p)(x)
\notag\\
&=\frac{h(x)(q(x)-p(x))}{Z_h(q)}
 +\frac{h(x)p(x)[Z_h(p)-Z_h(q)]}
 {Z_h(q)Z_h(p)},
\notag\\
&|Z_h(q)-Z_h(p)|
 \le h_+\|q-p\|_1.
\notag
\end{align}
Taking Euclidean norms gives
\begin{align}
\|T_h(q)-T_h(p)\|_2
&\le\frac{h_+}{h_-}\|q-p\|_2
 +\frac{h_+^2}{h_-^2}\|q-p\|_1
\notag\\
&\le\left(\frac{h_+}{h_-}
 +\frac{h_+^2\sqrt m}{h_-^2}\right)\|q-p\|_2
\notag\\
&=:L_h\|q-p\|_2.
\label{eq:l6-change-of-distribution}
\end{align}
Since $T_{1/h}\circ T_h$ is the identity, the same inequality
applied to $1/h$ yields
\begin{align}
\|q-p\|_2
&=\|T_{1/h}(T_h(q))-T_{1/h}(T_h(p))\|_2
\notag\\
&\le L_{1/h}\|T_h(q)-T_h(p)\|_2,
\notag\\
\|T_h(q)-T_h(p)\|_2
&\ge L_{1/h}^{-1}\|q-p\|_2.
\label{eq:l6-inverse-bound}
\end{align}
Bayes' rule gives
\[
 p_{X|s,u}=T_{h_s}(q_u),\qquad
 p_{X|s,u,w}=T_{h_s}(q_{uw}).
\]
With $\kappa_s=\max_x h_s(x)/\min_x h_s(x)$, the
mass outside $A(u)$ obeys
\begin{align}
1-T_{h_s}(q_u)(A(u))
&=\frac{\sum_{x\ne A(u)}h_s(x)q_u(x)}
 {\sum_x h_s(x)q_u(x)}
\notag\\
&\le\kappa_s[1-q_u(A(u))]
\le\kappa_s\varepsilon.
\notag
\end{align}
Take $\varepsilon_0$ small enough that the global KL inequality
in Lemma~\ref{lem-KLbound} applies to this reference distribution
and that
$\log(1/(\kappa_s\varepsilon))\ge\tfrac12\log(1/\varepsilon)$.
With $c_m>0$ denoting its uniform coercivity constant,
\begin{align}
&I(X;W|S,U)
\notag\\
&=\sum_{s,u,w}p(s,u,w)
 D\bigl(p_{X|s,u,w}\|p_{X|s,u}\bigr)
\notag\\
&\overset{(a)}{=}
 \sum_{s,u,w}p(s,u,w)
 D\!\left(
 T_{h_s}(q_{uw})\middle\|T_{h_s}(q_u)\right)
\notag\\
&\overset{(b)}{\ge}
 c_m\sum_{s,u,w}p(s,u,w)
 \log\frac1{\kappa_s\varepsilon}
 \|T_{h_s}(q_{uw})-T_{h_s}(q_u)\|_2^2
\notag\\
&\overset{(c)}{\ge}
 \frac{c_m}{2}\log\frac1\varepsilon
 \sum_{s,u,w}p(s,u,w)L_{1/h_s}^{-2}
 \|q_{uw}-q_u\|_2^2
\notag\\
&\ge\frac{c_m}{2\max_s L_{1/h_s}^2}
 \log\frac1\varepsilon
 \E\|q_{UW}-q_U\|_2^2
\notag\\
&=b_*\log(1/\varepsilon)V_W,
 \quad b_*:=\frac{c_m}{2\max_s L_{1/h_s}^2}>0.
\label{eq:l6-W-bound}
\end{align}
(a) is Bayes' rule.
\par\noindent
(b) applies the global KL bound because the reference posterior
$T_{h_s}(q_u)$ puts at most $\kappa_s\varepsilon$ mass outside $A(u)$.
\par\noindent
(c) combines \eqref{eq:l6-inverse-bound} with the choice of
$\varepsilon_0$.

\medskip\noindent\emph{3) Change in the $Y$-information term.}
For a channel matrix $K$ on $\cY$, set
\begin{equation}
\begin{aligned}
 K^s(b)&=\sum_y p(y|s)K(b|y),\\
 \mathcal I_Y(K)
 &=\sum_s p_S(s)H(K^s)
   -\sum_y p_Y(y)H(K(\cdot|y)).
\end{aligned}
\label{eq:l6-Y-function}
\end{equation}
Thus $\mathcal I_Y(K)=I(Y;B_K|S)$. If
$\sum_{b\ne y}K(b|y)\le\delta\le\tfrac12$ for every $y$, then
\begin{align}
K^s(b)
&=\sum_y p(y|s)K(b|y)
\notag\\
&\ge p(b|s)K(b|b)
\notag\\
&\ge\gamma(1-\delta)\ge\gamma/2.
\label{eq:l6-Y-positive}
\end{align}
Let $D$ have zero row sums, $\sum_bD(b|y)=0$, and let
$K+tD$ be a valid channel with the same row-error constraint.
For $H(z)=-\sum_i z_i\log z_i$,
\begin{align}
\frac{\mathrm d^2}{\mathrm dt^2}H(K^s+tD^s)
&=-\sum_b\frac{D^s(b)^2}{K^s(b)+tD^s(b)},
\notag\\
\frac{\mathrm d^2}{\mathrm dt^2}H(K(\cdot|y)+tD(\cdot|y))
&=-\sum_b\frac{D(b|y)^2}{K(b|y)+tD(b|y)},
\notag
\end{align}
where $D^s(b)=\sum_yp(y|s)D(b|y)$.
At $t=0$ this gives
\begin{align}
&\left.\frac{\mathrm d^2}{\mathrm dt^2}
 \mathcal I_Y(K+tD)\right|_{t=0}
\notag\\
&=\sum_{y,b}\frac{p_Y(y)D(b|y)^2}{K(b|y)}
 -\sum_{s,b}\frac{p_S(s)(D^s(b))^2}{K^s(b)}
\notag\\
&\overset{(a)}{\ge}
 \sum_{y,b\ne y}\frac{p_Y(y)D(b|y)^2}{\delta}
 -\frac2\gamma\sum_{s,b}p_S(s)(D^s(b))^2
\notag\\
&\overset{(b)}{\ge}
 \frac{p_{Y,\min}}\delta
 \sum_{y,b\ne y}D(b|y)^2
 -\frac2\gamma\sum_{y,b}p_Y(y)D(b|y)^2
\notag\\
&\overset{(c)}{\ge}
 \left(\frac{p_{Y,\min}}{n\delta}-C\right)\|D\|_F^2.
\label{eq:l6-Y-second-derivative}
\end{align}
(a) uses $K(b|y)\le\delta$ for $b\ne y$ and
\eqref{eq:l6-Y-positive}.
\par\noindent
(b) follows from Jensen's inequality,
$(D^s(b))^2\le\sum_yp(y|s)D(b|y)^2$.
\par\noindent
(c) uses the zero-row-sum condition:
\[
D(y|y)=-\sum_{b\ne y}D(b|y),\qquad
\|D\|_F^2\le n\sum_{y,b\ne y}D(b|y)^2.
\]
Put $D_w=K_w-\overline K$. Every segment
$\overline K+tD_w$ satisfies the same row-error constraint, and
$\sum_wp_W(w)D_w=0$. Taylor's integral formula now gives
\begin{align}
&I(Y;B|S,W)-I(Y;\bar B|S)
\notag\\
&=\sum_wp(w)\bigl[\mathcal I_Y(K_w)
                 -\mathcal I_Y(\overline K)\bigr]
\notag\\
&\overset{(a)}{=}
 \sum_wp(w)\left[
 \left.\frac{\mathrm d}{\mathrm dt}
 \mathcal I_Y(\overline K+tD_w)\right|_{t=0}
 +\int_0^1(1-t)\mathcal I_Y''(\overline K+tD_w)[D_w,D_w]
 \,\mathrm dt\right]
\notag\\
&\overset{(b)}{=}
 \sum_wp(w)\int_0^1(1-t)
 \mathcal I_Y''(\overline K+tD_w)[D_w,D_w]\,\mathrm dt
\notag\\
&\overset{(c)}{\ge}
 \sum_wp(w)\int_0^1(1-t)
 \left(\frac{p_{Y,\min}}{n\delta}-C\right)
 \|D_w\|_F^2\,\mathrm dt
\notag\\
&=\left(\frac{p_{Y,\min}}{2n\delta}-C\right)
 \sum_wp(w)\|D_w\|_F^2
\notag\\
&=\left(\frac{c_*}{\delta}-C\right)V_B,
 \quad c_*:=\frac{p_{Y,\min}}{2n}>0.
\label{eq:l6-Y-bound}
\end{align}
(a) is Taylor's integral formula.
\par\noindent
(b) follows because the sum of the linear terms is
$\mathcal I_Y'(\overline K)[\sum_wp(w)D_w]=0$.
\par\noindent
(c) applies \eqref{eq:l6-Y-second-derivative} and
$\int_0^1(1-t)\,\mathrm dt=\tfrac12$.
For matrices with zero entries, replace every $K_w$ by
$(1-\theta)K_w+\theta K_0$, where $K_0$ is one fixed
strictly positive channel with row error at most $\delta$.
The displayed bound follows by letting $\theta\downarrow0$.

\medskip\noindent\emph{4) $S$-information cross term.}
Define $a_s(q)=\sum_xp(s|x)q(x)$ and
\begin{equation}
\begin{aligned}
 J_u(s,b)&=\sum_wp(w|u)a_s(q_{uw})K_w^s(b),\\
 J_u^0(s,b)&=a_s(q_u)\overline K^s(b).
\end{aligned}
\label{eq:l6-joint-distributions}
\end{equation}
Both have $S$ marginal $a_s(q_u)$, and
$J_u(s,b),J_u^0(s,b)\ge\alpha\gamma/2$.
Set $D_w=K_w-\overline K$. By linearity of $a_s$,
\begin{align}
&J_u(s,b)-J_u^0(s,b)
\notag\\
&=\sum_wp(w|u)a_s(q_{uw})K_w^s(b)
 -a_s(q_u)\overline K^s(b)
\notag\\
&=\sum_wp(w|u)a_s(q_{uw})
 [K_w^s(b)-\overline K^s(b)]
\notag\\
&=\sum_wp(w|u)a_s(q_{uw})
 \sum_y p(y|s)D_w(b|y).
\notag
\end{align}
% Since $0\le a_s(q_{uw})\le1$, Jensen's inequality gives
% \begin{align}
% \|J_u-J_u^0\|_F^2
% &\le\sum_wp(w|u)\sum_{s,b}
%  \left(\sum_y p(y|s)D_w(b|y)\right)^2
% \notag\\
% &\le\sum_wp(w|u)\sum_{s,b,y}
%  p(y|s)D_w(b|y)^2
% \notag\\
% &\le |\cS|\sum_wp(w|u)\|D_w\|_F^2.
% \notag
% \end{align}

By the definition of the Frobenius norm,
\begin{align}
&\|J_u-J_u^0\|_F^2
\nonumber\\
&=\sum_{s,b}
\left(
\sum_w p(w|u)a_s(q_{uw})
\sum_y p(y|s)D_w(b|y)
\right)^2
\nonumber\\
&\overset{(a)}{\leq}
\sum_{s,b}\sum_w p(w|u)a_s(q_{uw})^2
\left(
\sum_y p(y|s)D_w(b|y)
\right)^2
\nonumber\\
&\overset{(b)}{\leq}
\sum_w p(w|u)\sum_{s,b}
\left(
\sum_y p(y|s)D_w(b|y)
\right)^2
\nonumber\\
&\overset{(c)}{\leq}
\sum_w p(w|u)
\sum_{s,b,y}p(y|s)D_w(b|y)^2
\nonumber\\
&\overset{(d)}{\leq}
|\mathcal S|\sum_w p(w|u)\|D_w\|_F^2,
\label{eq:joint-law-frobenius-bound}
\end{align}
where (a) follows from Jensen's inequality
with respect to $p(w|u)$,
(b) follows from $0\leq a_s(q_{uw})\leq 1$,
(c) follows from Jensen's inequality
with respect to $p(y|s)$,
and (d) follows from
$\sum_s p(y|s)\leq|\mathcal S|$.

Consequently, averaging
\eqref{eq:joint-law-frobenius-bound} over $U$
gives
\begin{align}
\sum_u p(u)\|J_u-J_u^0\|_F^2
&\leq
|\mathcal S|
\sum_{u,w}p(u,w)\|D_w\|_F^2
\nonumber\\
&=
|\mathcal S|
\sum_w p(w)\|D_w\|_F^2
\nonumber\\
&=|\mathcal S|V_B.
\label{eq:joint-law-frobenius-average}
\end{align}

For a strictly positive joint law $J$ on $(S,B)$ write
\[
 \mathcal I(J)\coloneqq\sum_{s,b}J(s,b)\log J(s,b)
 -\sum_sJ_S(s)\log J_S(s)
 -\sum_bJ_B(b)\log J_B(b).
\]
Every point on the segment between $J_u^0$ and $J_u$
is bounded below by $\alpha\gamma/2$ coordinatewise. Thus the
Hessian of $\mathcal I$ is uniformly bounded on this segment.
Moreover, since the $S$ marginal does not change, the directional
derivative at $J_u^0$ is given by
\[
 G_u(s,b)=\log\frac{\overline K^s(b)}
 {\sum_ta_t(q_u)\overline K^t(b)}.
\]
Writing the first-order Taylor expansion with its quadratic
remainder, we obtain
\begin{align}
&I(S;B|U)-I(S;\bar B|U)
\notag\\
&=\sum_up(u)[\mathcal I(J_u)-\mathcal I(J_u^0)]
\notag\\
&\overset{(a)}{\ge}
 \sum_up(u)\sum_{s,b}[J_u(s,b)-J_u^0(s,b)]G_u(s,b)
\notag\\
&\quad-C\sum_up(u)\|J_u-J_u^0\|_F^2
\notag\\
&\overset{(b)}{=}
 \sum_wp(w)\langle D_w,\Gamma_w\rangle
 -C\sum_up(u)\|J_u-J_u^0\|_F^2
\notag\\
&\ge\sum_wp(w)\langle D_w,\Gamma_w\rangle-CV_B,
\label{eq:l6-source-first-bound}
\end{align}
where
\begin{equation}
\begin{aligned}
 \Gamma_w&=\E[\mathcal F(q_U,q_{UW})|W=w],\\
 \mathcal F_{yb}(q,q')
 &=\sum_s a_s(q')p(y|s)
 \log\frac{\overline K^s(b)}
 {\sum_t a_t(q)\overline K^t(b)},
\end{aligned}
\label{eq:l6-F-function}
\end{equation}
and $\langle D,E\rangle=\sum_{y,b}D(b|y)E(b|y)$.
(a) is Taylor's theorem with the uniform Hessian bound.
(b) substitutes the expression for $J_u-J_u^0$ and interchanges
the sums over $(u,w,s,y,b)$. The last inequality follows from
\eqref{eq:joint-law-frobenius-average},
with the factor $|\mathcal S|$ absorbed
into the constant $C$.

Because $a_s$ is linear and
$\overline K^s(b),\sum_ta_t(q)\overline K^t(b)\in[\gamma/2,1]$,
\begin{align}
&\bigl|\log z-\log z'\bigr|
 \le\frac2\gamma|z-z'|,
 \quad z,z'\in[\gamma/2,1],
\notag\\
&\|\mathcal F(q,q')\|_F\le C,
\notag\\
&\|\mathcal F(q,q')-\mathcal F(p,p')\|_F
 \le C(\|q-p\|_2+\|q'-p'\|_2).
\label{eq:l6-F-change}
\end{align}
To use the centering $\E D_W=0$, we control the
variation of $\Gamma_w$ in $w$. The near-deterministic decoder
implies
\begin{align}
p_A(a)
&\ge p_X(a)-\Pr\{X\ne A\}
\ge p_X(a)-\varepsilon,
\notag\\
q_a(a)&\ge1-\varepsilon.
\notag
\end{align}
Take $\varepsilon_0<p_{X,\min}/2$ so that every $a$ is supported,
and let $M$ be the $m\times m$ matrix whose column $a$ is $q_a$.
Then
\begin{align}
\|M-I\|_{2\to2}
&\le\|M-I\|_F
\notag\\
&=\left(\sum_a\|q_a-\mathbf e_a\|_2^2\right)^{1/2}
\notag\\
&\le\sqrt{2m}\,\varepsilon
\notag\\
&\le\tfrac12,
\qquad\|M^{-1}\|_{2\to2}\le2.
\notag
\end{align}
The last implication follows from the Neumann series.
Since $X\ind W$,
\begin{align}
 M(p_{A|w}-p_A)
&=\sum_a[p(a|w)-p_A(a)]q_a
\notag\\
&=\E[q_A|W=w]-\E[q_A]
\notag\\
&\overset{(a)}{=}
 \E[q_A-q_{UW}|W=w],
\label{eq:l6-mass-identity}
\end{align}
where (a) uses $\E[q_{UW}|W=w]=p_X=\E[q_A]$.
Consequently,
\begin{align}
&\E\|p_{A|W}-p_A\|_2^2
\notag\\
&\le4\E\|\E[q_A-q_{UW}|W]\|_2^2
\notag\\
&\overset{(a)}{\le}
 4\E\|q_A-q_{UW}\|_2^2
\notag\\
&\overset{(b)}{\le}
 8\E\bigl[\|q_A-q_U\|_2^2
                  +\|q_U-q_{UW}\|_2^2\bigr]
\notag\\
&=8(V_U+V_W).
\label{eq:l6-mass-bound}
\end{align}
(a) follows from conditional Jensen's inequality.
\par\noindent
(b) uses $\|v+w\|_2^2\le2\|v\|_2^2+2\|w\|_2^2$.

Now define
\[
 \Gamma_*:=\sum_a p_A(a)\mathcal F(q_a,q_a).
\]
Add and subtract $\mathcal F(q_A,q_A)$ inside $\Gamma_w$:
\begin{align}
\Gamma_w-\Gamma_*
&=\E[\mathcal F(q_U,q_{UW})
              -\mathcal F(q_A,q_A)|W=w]
\notag\\
&\quad+\sum_a[p(a|w)-p_A(a)]\mathcal F(q_a,q_a).
\notag
\end{align}
Using \eqref{eq:l6-F-change}, Jensen's inequality, and
\eqref{eq:l6-mass-bound} in this order,
\begin{align}
&\E\|\Gamma_W-\Gamma_*\|_F^2
\notag\\
&\le C\E\bigl[\|q_U-q_A\|_2^2
                   +\|q_{UW}-q_A\|_2^2\bigr]
+C\E\|p_{A|W}-p_A\|_2^2
\notag\\
&\le C(V_U+V_W).
\notag
\end{align}
Since $\sum_wp(w)D_w=0$, the desired cross-term bound follows:
\begin{align}
&I(S;B|U)-I(S;\bar B|U)
\notag\\
&\overset{(a)}{\ge}
 \E\langle D_W,\Gamma_W-\Gamma_*\rangle-CV_B
\notag\\
&\overset{(b)}{\ge}
 -\sqrt{\E\|D_W\|_F^2}
  \sqrt{\E\|\Gamma_W-\Gamma_*\|_F^2}-CV_B
\notag\\
&\ge-C\sqrt{V_B(V_U+V_W)}-CV_B.
\label{eq:l6-source-bound}
\end{align}
(a) uses $\E\langle D_W,\Gamma_*\rangle=0$.
\par\noindent
(b) is Cauchy-Schwarz.

\medskip\noindent\emph{5) Replacement of $U$ by $A$.}
Let the matrix $\mathsf R$ have column
$\mathsf R(\cdot|x)$ equal to
\[
 R_x(b)=\sum_s p(s|x)\overline K^s(b),
 \qquad R_x(b)\ge\gamma/2.
\]
Under the comparison law,
$p_{\bar B|U=u}=\mathsf Rq_u$ and
$p_{\bar B|A=a}=\mathsf Rq_a$.
The quadratic KL upper bound \eqref{eq:l5-KL-upper} gives
\begin{align}
I(U;\bar B|A)
&=\sum_u p(u)
 D(\mathsf Rq_u\|\mathsf Rq_{A(u)})
\notag\\
&\overset{(a)}{\le}
 \frac2\gamma\sum_up(u)
 \|\mathsf R(q_u-q_{A(u)})\|_2^2
\notag\\
&\le\frac2\gamma\|\mathsf R\|_{2\to2}^2
 \E\|q_U-q_A\|_2^2
\notag\\
&\le CV_U.
\label{eq:l6-replace-U-bound}
\end{align}
(a) uses $\min_b(\mathsf Rq_a)(b)\ge\gamma/2$.
Finally, substituting \eqref{eq:l6-U-bound},
\eqref{eq:l6-W-bound}, \eqref{eq:l6-Y-bound},
\eqref{eq:l6-source-bound}, and
\eqref{eq:l6-replace-U-bound} into \eqref{eq:l6-four-terms},
\begin{align}
\mathcal D
&\ge\frac{r}{2m\varepsilon}V_U
 +b_*r\log\frac1\varepsilon\,V_W
+\left(\frac{c_*}{\delta}-C\right)V_B
 -C\sqrt{V_B(V_U+V_W)}-CV_U
\notag\\
&=\left(\frac{a_*r}{\varepsilon}-C\right)V_U
 +b_*r\log\frac1\varepsilon\,V_W
+\left(\frac{c_*}{\delta}-C\right)V_B
 -C\sqrt{V_B(V_U+V_W)},
\quad a_*:=\frac1{2m}>0.
\notag
\end{align}
This is \eqref{eq:averaging-inequality}. All constants depend
only on the fixed augmentation and alphabets, and not on
$r,\varepsilon,\delta$ or the auxiliary alphabet sizes.

\section{Proof of Lemma \ref{lem-two-scale}}\label{app-lem-two-scale}

All quantities involving $B$ are evaluated
under the original WA law, whereas those
involving $\bar{B}$ are evaluated under
the comparison law defined in Lemma 7.
The random variable $Z$ is retained in
the comparison law for the information
comparisons below, while the first auxiliary
variable of the final BT tuple is $A=A(Z)$.

By the independence of $W$ and $(S,X,Y)$,
the marginal distribution of $(S,X,Y,Z)$
under the original WA law is
\begin{align}
    p_{SXYZ}(s,x,y,z)
    &=
    p_{SXY}(s,x,y)
    \sum_w p_W(w)p_{Z|X,W}(z|x,w)
    \notag\\
    &=
    p_{SXY}(s,x,y)p_{Z|X}(z|x),
\end{align}
which coincides with the corresponding
marginal distribution under the comparison
law. Since $A=A(Z)$, the two laws have
the same $(S,X,Y,Z,A)$ marginal.

Furthermore, since $W$ is independent of $Y$,
\begin{align}
    p_{YB}(y,b)
    &=
    p_Y(y)\sum_w
    p_W(w)p_{B|Y,W}(b|y,w)
    \notag\\
    &=
    p_Y(y)\bar{K}(b|y)
    \notag\\
    &=
    p_{Y\bar{B}}(y,b).
    \label{eq:l7-marginals}
\end{align}
Therefore, the BT tuple
$(A,\bar{B},\emptyset,A,\bar{B})$
induced by the comparison law preserves
both expected reconstruction distortions,
i.e.,
\begin{align}
    \mathbb{E}_{\mathrm{BT}}[d_X(X,A)]
    &=
    \mathbb{E}_{\mathrm{WA}}[d_X(X,A)],
    \notag\\
    \mathbb{E}_{\mathrm{BT}}[d_Y(Y,\bar{B})]
    &=
    \mathbb{E}_{\mathrm{WA}}[d_Y(Y,B)].
\end{align}

\textit{Step 1: Separate the three information
differences.}

Since $W$ is a deterministic function of $Z$,
$(S,X)$ is independent of $W$, and
$S-(X,W)-Z$ forms a Markov chain, we have
\begin{align}
    &I(S;Z)+I(X;Z|S,W)
    \notag\\
    &\quad=
    I(S;Z|W)+I(X;Z|S,W)
    \notag\\
    &\quad=
    I(S,X;Z|W)
    \notag\\
    &\quad=
    I(X;Z|W)
    \notag\\
    &\quad=
    I(X;Z).
    \label{eq:l7-X-identity}
\end{align}
Consequently,
\begin{align}
    B_{r,S}^{\mathrm{WA}}(Z,B,W)
    &=
    rI(X;Z)+I(S;B|Z)
    \notag\\
    &\quad+
    I(Y;B|S,W).
\end{align}

Under the comparison law,
$A-Z-X-S-Y-\bar{B}$ forms a Markov chain.
Hence,
\begin{align}
    I(Y;\bar{B}|A)
    &=
    I(S,Y;\bar{B}|A)
    \notag\\
    &=
    I(S;\bar{B}|A)
    +I(Y;\bar{B}|S,A)
    \notag\\
    &=
    I(S;\bar{B}|A)
    +I(Y;\bar{B}|S).
\end{align}
The weighted sum-rate term of the BT tuple
$(A,\bar{B},\emptyset,A,\bar{B})$ is thus
\begin{align}
    B_r^{\mathrm{BT}}(A,\bar{B})
    &=
    rI(X;A)+I(S;\bar{B}|A)
    \notag\\
    &\quad+
    I(Y;\bar{B}|S).
\end{align}

Define
\begin{align}
    \mathcal{D}
    &:=
    B_{r,S}^{\mathrm{WA}}(Z,B,W)
    -
    B_r^{\mathrm{BT}}(A,\bar{B})
    \notag\\
    &=
    B_{r,S}^{\mathrm{WA}}(Z,B,W)
    -rI(X;A)-I(Y;\bar{B}|A).
\end{align}
Since $A=A(Z)$ and the two laws have the same
$(X,Z,A)$ marginal,
\begin{equation}
    I(X;Z)-I(X;A)=I(X;Z|A).
\end{equation}
It follows that
\begin{align}
    \mathcal{D}
    &=
    rI(X;Z|A)+\Delta_Y
    \notag\\
    &\quad+
    I(S;B|Z)-I(S;\bar{B}|A).
    \label{eq:l7-exact-decomposition}
\end{align}
The rest of the proof bounds these three
terms separately.

\medskip\noindent\textit{Step 2: Retain curvature at both localization scales.}
We use the local relative-entropy bound in
Lemma~\ref{lem-KLbound}. For completeness, if probability
vectors $p,q$ on $m$ symbols both put at least $1-h$ on
the same symbol $a$, then
\begin{equation}\label{eq:l7-local-KL}
 D(q\Vert p)\ge\frac{1}{2mh}\|q-p\|_2^2.
\end{equation}
Indeed, for positive coordinates, Taylor's integral formula gives
\[
 D(q\Vert p)
 =\int_0^1(1-t)\sum_i
       \frac{(q(i)-p(i))^2}{p(i)+t(q(i)-p(i))}\,dt.
\]
The off-$a$ denominators are at most $h$, whereas
$\|q-p\|_2^2\le m\sum_{i\ne a}(q(i)-p(i))^2$.
The same bound on the boundary follows by approximation;
infinite divergences cause no difficulty.

For every $a$, averaging~\eqref{eq:l7-localization} over
$Z|A=a$ shows $q_a(a)\ge1-\eta$ and
$t_a(T(a))\ge1-\varepsilon$. With
$n=|\mathcal X|$ and $k=|\mathcal T|$,
\begin{equation}\label{eq:l7-two-curvatures}
 \begin{split}
 I(X;Z|A)&=\mathbb E D(q_Z\Vert q_A)
                 \ge\frac{V_X}{2n\eta},\\
 I(X;Z|A)&\ge I(T;Z|A)
                 =\mathbb E D(t_Z\Vert t_A)
                 \ge\frac{V_T}{2k\varepsilon}.
 \end{split}
\end{equation}
Taking half of each lower bound yields
\begin{equation}\label{eq:l7-curvature-sum}
 rI(X;Z|A)\ge\frac{ar}{\eta}V_X
                   +\frac{ar}{\varepsilon}V_T,
 \qquad a=\min\{1/(4n),1/(4k)\}>0.
\end{equation}

\medskip\noindent\textit{Step 3: Evaluate the channel-averaging gain.}
As $W\perp(S,Y)$, the $(S,Y,B)$ marginal under the original
law equals the $(S,Y,\overline B)$ marginal under the comparison
law. Expanding the two mutual informations in $\Delta_Y$ gives
\begin{equation}\label{eq:l7-delta-identity-proof}
 \begin{split}
 \Delta_Y
 &=H(B|S,W)-H(B|Y,W)-H(B|S)+H(B|Y)\\
 &=I(W;B|Y)-I(W;B|S)=J-I(W;B|S).
 \end{split}
\end{equation}
Fix $\delta_0<1$ and assume $\delta\le\delta_0$. Define
$\kappa=\min_{s,y}p(y|s)>0$,
$K_w^s=\sum_yp(y|s)K_w(\cdot|y)$ and
$\overline K^s=\sum_yp(y|s)\overline K(\cdot|y)$.
Every coordinate of $\overline K^s$ is at least
$(1-\delta_0)\kappa>0$. The quadratic upper bound for
relative entropy gives
\begin{equation}\label{eq:l7-WB-S-proof}
 \begin{split}
 I(W;B|S)
 &=\sum_{s,w}p_S(s)p_W(w)D(K_w^s\Vert\overline K^s)\\
 &\le\frac{1}{(1-\delta_0)\kappa}
            \sum_wp_W(w)\|K_w-\overline K\|_F^2
 \le CV_B.
 \end{split}
\end{equation}
Each pair $K_w(\cdot|y),\overline K(\cdot|y)$ puts at least
$1-\delta$ on $y$. Apply~\eqref{eq:l7-local-KL} to obtain
\begin{equation}\label{eq:l7-J-coercivity}
 \begin{split}
 J&=\sum_{y,w}p_Y(y)p_W(w)
          D(K_w(\cdot|y)\Vert\overline K(\cdot|y))\\
 &\ge\frac{p_{Y,\min}}{2|\mathcal Y|\delta}V_B
 =\frac{c}{\delta}V_B,
 \qquad c:=\frac{p_{Y,\min}}{2|\mathcal Y|}>0.
 \end{split}
\end{equation}
Equations~\eqref{eq:l7-delta-identity-proof}-\eqref{eq:l7-J-coercivity}
prove all assertions in~\eqref{eq:l7-channel-gaps}.

\medskip\noindent\textit{Step 4: Expand the remaining term in the channel.}
For a probability vector $t$ on $\mathcal T$, set
\begin{equation}\label{eq:l7-Phi-definitions}
 \begin{gathered}
 a_s(t)=\sum_{j\in\mathcal T}p(s|j)t(j),\qquad
 K^s(b)=\sum_yp(y|s)K(b|y),\\
 \Phi(t,K)=\sum_{s,b}a_s(t)K^s(b)
          \log\frac{K^s(b)}{\sum_{s'}a_{s'}(t)K^{s'}(b)}.
 \end{gathered}
\end{equation}
The class augmentation gives $p(s|Z=z)=a_s(t_z)$.
Also $Y\perp Z\mid S$ and $W$ is determined by $Z$.
Thus
\begin{equation}\label{eq:l7-Phi-expectations}
 I(S;B|Z)=\mathbb E\Phi(t_Z,K_W),\qquad
 I(S;\overline B|Z)=\mathbb E\Phi(t_Z,\overline K).
\end{equation}
Uniformly over the class simplex and the fixed channel
neighborhood, $a_s(t)\ge\min_jp(s|j)>0$ and
$K^s(b)\ge(1-\delta_0)\kappa>0$.
Consequently the channel derivatives of $\Phi$ through second
order are bounded. Taylor expansion along the line segment
from $\overline K$ to $K_W$ gives
\begin{equation}\label{eq:l7-Taylor}
 I(S;B|Z)-I(S;\overline B|Z)
 \ge\mathbb E\langle K_W-\overline K,\mathcal F(t_Z)\rangle
                         -CV_B,
\end{equation}
where the Frobenius inner product is used and
\begin{equation}\label{eq:l7-gradient}
 \mathcal F_{yb}(t)
 =\sum_sa_s(t)p(y|s)
     \log\frac{\overline K^s(b)}
                    {\sum_{s'}a_{s'}(t)\overline K^{s'}(b)}.
\end{equation}
The same positivity bounds show that $\mathcal F$ is uniformly
bounded and Lipschitz in $t$. These bounds do not depend on
$\eta$, $\varepsilon$, $\delta\le\delta_0$, or the auxiliaries.

\medskip\noindent\textit{Step 5: Bound the linear term using the two scales.}
First choose $\eta_0$ small enough that
\begin{equation}\label{eq:l7-eta0}
 \eta_0\le\min\left\{\tfrac12p_{X,\min},
                          \frac{1}{2\sqrt{2n}}\right\}.
\end{equation}
Since $P(X\ne A)\le\eta$,
$p_A(a)\ge p_X(a)-\eta>0$ for every $a\in\mathcal X$.
Let $M$ be the $n\times n$ matrix with columns $q_a$.
Each $q_a$ is within Euclidean distance $\sqrt2\eta$ of
the corresponding vertex. Thus
\[
 \|M-I\|_{2\to2}\le\|M-I\|_F\le\sqrt{2n}\eta\le1/2,
 \qquad\|M^{-1}\|_{2\to2}\le2.
\]
The independence $X\perp W$ and $W=W(Z)$ imply
$\mathbb E[q_Z|W=w]=p_X=Mp_A$. Hence
\begin{equation}\label{eq:l7-symbol-masses}
 \begin{split}
 M(p_{A|w}-p_A)&=-\mathbb E[q_Z-q_A|W=w],\\
 \mathbb E\|p_{A|W}-p_A\|_2^2&\le4V_X.
 \end{split}
\end{equation}

Let $J_A=T(A)$ be the reconstructed class, and put
$r_a=t_a-\mathbf e_{T(a)}$, where $\mathbf e_t$ is a unit
probability vector on $\mathcal T$. Then
$\|r_a\|_2\le\sqrt2\varepsilon$.
Use $T\perp W$ and
$t_Z=(t_Z-t_A)+r_A+\mathbf e_{J_A}$ to get the exact identity
\begin{equation}\label{eq:l7-class-mass-identity}
 p_{J_A|w}-p_{J_A}
 =-\mathbb E[t_Z-t_A|W=w]
       -\sum_a\{p(a|w)-p_A(a)\}r_a.
\end{equation}
The unconditional mean of $t_Z-t_A$ is zero. Jensen's and
Cauchy-Schwarz inequalities, followed by
\eqref{eq:l7-symbol-masses}, yield
\begin{equation}\label{eq:l7-class-masses}
 \mathbb E\|p_{J_A|W}-p_{J_A}\|_2^2
       \le2V_T+16n\varepsilon^2V_X.
\end{equation}

Set
$\Gamma_w=\mathbb E[\mathcal F(t_Z)|W=w]$ and
$\Gamma_* =\sum_ap_A(a)\mathcal F(t_a)$.
For $d_a(w)=p(a|w)-p_A(a)$ and
$R_a=\mathcal F(t_a)-\mathcal F(\mathbf e_{T(a)})$,
the Lipschitz bound gives $\|R_a\|_F\le C\varepsilon$.
The exact decomposition
\begin{equation}\label{eq:l7-gradient-decomposition}
 \begin{split}
 \Gamma_w-\Gamma_*
 ={}&\mathbb E[\mathcal F(t_Z)-\mathcal F(t_A)|W=w]\\
 &+\sum_{j\in\mathcal T}
       \{p(J_A=j|w)-p(J_A=j)\}\mathcal F(\mathbf e_j)\\
 &+\sum_ad_a(w)R_a
 \end{split}
\end{equation}
separates the class fluctuation from the within-class fluctuation.
The first term has mean squared norm at most $CV_T$.
By~\eqref{eq:l7-class-masses}, the second has mean squared
norm at most $C(V_T+\varepsilon^2V_X)$; by
\eqref{eq:l7-symbol-masses}, the third has mean squared norm
at most $C\varepsilon^2V_X$. Therefore
\begin{equation}\label{eq:l7-gradient-variance}
 \mathbb E\|\Gamma_W-\Gamma_*\|_F^2
                   \le CV_T+C\varepsilon^2V_X.
\end{equation}
Since $\mathbb E(K_W-\overline K)=0$,
\begin{equation}\label{eq:l7-linear-bound}
 \begin{split}
 \mathbb E\langle K_W-\overline K,\mathcal F(t_Z)\rangle
 &=\mathbb E\langle K_W-\overline K,\Gamma_W-\Gamma_*\rangle\\
 &\ge-C\sqrt{V_BV_T}-C\varepsilon\sqrt{V_BV_X}.
 \end{split}
\end{equation}
In particular, the coefficient of $\sqrt{V_BV_X}$ is
proportional to $\varepsilon$, not to $\eta$.

\medskip\noindent\textit{Step 6: Replace $Z$ by $A$ in the comparison law.}
In that law $Z-S-\overline B$ and $A=A(Z)$, so
\begin{equation}\label{eq:l7-coarsening-identity}
 I(S;\overline B|Z)-I(S;\overline B|A)
                      =-I(Z;\overline B|A).
\end{equation}
Let $R_j(b)=\sum_yp(y|T=j)\overline K(b|y)$.
Then
\[
 p_{\overline B|Z=z}=\sum_jt_z(j)R_j,\qquad
 p_{\overline B|A=a}=\sum_jt_a(j)R_j.
\]
Each $R_j(b)$ is at least
$(1-\delta_0)\min_{j,y}p(y|j)>0$.
The quadratic upper bound for relative entropy gives
\begin{equation}\label{eq:l7-coarsening-bound}
 I(Z;\overline B|A)
 =\mathbb E D\left(\sum_jt_Z(j)R_j\,
                     \middle\Vert\,\sum_jt_A(j)R_j\right)
 \le CV_T.
\end{equation}
Insert~\eqref{eq:l7-curvature-sum}, \eqref{eq:l7-Taylor},
\eqref{eq:l7-linear-bound}, and
\eqref{eq:l7-coarsening-identity}-\eqref{eq:l7-coarsening-bound}
into~\eqref{eq:l7-exact-decomposition}. This proves
\eqref{eq:l7-delta-bound}.

Finally, by~\eqref{eq:l7-channel-gaps},
\begin{equation}\label{eq:l7-retained-J}
 \begin{split}
 \Delta_Y-rJ
 &=(1-r)\Delta_Y-rI(W;B|S)\\
 &\ge\left(\frac{(1-r)c}{\delta}-C\right)V_B.
 \end{split}
\end{equation}
Subtracting $rJ$ in~\eqref{eq:l7-delta-bound} and enlarging
$C$ proves~\eqref{eq:two-scale}.
All constants in the above bounds depend only on the
fixed augmented joint distribution $p_{SXY}$ and are
independent of the auxiliary alphabet sizes, the
probabilities of the supported auxiliary states, and
the parameters $r$, $\eta$, $\varepsilon$, and $\delta$.
This proves the required uniformity and completes
the proof.

\section{Proof of Lemma \ref{lem-p2-condimutual}}\label{app-lem-p2-condimutual}

All variables in this proof are evaluated under the single
joint law~\eqref{eq:l8-law}. In particular, $V_0$ is retained
even after it is discarded as an auxiliary in Proposition~\ref{prop:endpoint-ratio}.
Write $t_z=p_{T|Z=z}$ and $t_a=p_{T|A=a}$.
Set $\theta=\min_{s,x,y}p(s|x,y)>0$.

\medskip\noindent\textit{Step 1: Separate the reconstruction mismatch.}
Since $U,W$ are components of $Z$ and $B=B(V_0)$,
\begin{equation}\label{eq:l8-chain-start}
 \begin{split}
 I(S;W|U)
 &\le I(S;Z|U)\\
 &\le I(Z;B|U)+I(S;Z|U,B)\\
 &\le I(Z;B|U)+M_S+I(S;Z|U,V_0).
 \end{split}
\end{equation}
For the middle inequality, use
$I(S;Z|U)=I(Z;B|U)+I(S;Z|U,B)-I(Z;B|S,U)$.
For the last one, append $V_0$ to $Z$ and expand first in
$V_0$. Because $A=A(Z)$,
\begin{equation}\label{eq:l8-A-chain}
 I(S;Z|U,V_0)=I(S;A|U,V_0)+I(S;Z|A,U,V_0).
\end{equation}
The encoders do not use $S$, so
\[
 p(s|u,v_0)
 =\sum_{x,y}p(s|x,y)p(x,y|u,v_0)\ge\theta.
\]
The old reconstruction $\widehat X=f(U,V)$ is a function
of $(U,V_0)$. Applying Lemma~\ref{lem-flag} with this
default label yields
\begin{equation}\label{eq:l8-rare-label}
 I(S;A|U,V_0)\le C_\theta P\{A\ne\widehat X\}
                  \le Cm.
\end{equation}
It remains to bound $I(S;Z|A,U,V_0)$.

\medskip\noindent\textit{Step 2: Bound the residual $S$ information after revealing $Y$.}
Appending $Y$ on the first side of mutual information gives
\begin{equation}\label{eq:l8-insert-Y}
 I(S;Z|A,U,V_0)
 \le I(Y;Z|A,U,V_0)+I(S;Z|A,U,V_0,Y).
\end{equation}
For $y\in\mathcal Y$ and a class probability vector $t$, define
\begin{equation}\label{eq:l8-Psi}
 \Psi_y(t)(s)
 =\frac{\sum_jt(j)p(y|j)p(s|j,y)}
             {\sum_jt(j)p(y|j)}.
\end{equation}
The denominator is at least $\min_jp(y|j)>0$.
Also every output coordinate is at least
$\min_{s,j,y}p(s|j,y)>0$. Differentiating this ratio on the
finite-dimensional simplex, or subtracting two such ratios,
shows that $\Psi_y$ is Lipschitz with a constant uniform in
$y$ and $t$.

By the class augmentation and the encoder factorization,
\begin{equation}\label{eq:l8-posterior-S}
 p_{S|Z,Y}(\cdot|z,y)=\Psi_y(t_z),\qquad
 p_{S|Z,Y,V_0}(\cdot|z,y,v_0)=\Psi_y(t_z).
\end{equation}
The second identity uses that $W$ is determined by $Z$ and
$V_0$ is generated solely from $(Y,W)$.
In the variational upper bound for
$I(S;Z|A,U,V_0,Y)$, use the reference law
$\Psi_Y(t_A)$, which depends only on the conditioning variables.
The uniform positivity and Lipschitz bounds give
\begin{equation}\label{eq:l8-S-residual}
 \begin{split}
 I(S;Z|A,U,V_0,Y)
 &\le\mathbb E D(\Psi_Y(t_Z)\Vert\Psi_Y(t_A))\\
 &\le C\mathbb E\|t_Z-t_A\|_2^2=CV_T.
 \end{split}
\end{equation}
This step uses a variational reference distribution; it does
not assume that conditioning on $V_0$ can be removed.

\medskip\noindent\textit{Step 3: Bound the residual $Y$ information.}
Since $U,A$ are functions of $Z$ and $B$ is a function of
$V_0$, the chain rule gives
\begin{equation}\label{eq:l8-Y-chain}
 \begin{split}
 I(Y;Z|A,U,V_0)
 &\le I(Y;Z,V_0|A,B)\\
 &=I(Y;Z|A,B)+I(Y;V_0|Z,B).
 \end{split}
\end{equation}
For the first inequality, expand the expression on the right
first in $(U,V_0)$ and discard the nonnegative first term.
Given $(Y,U,W,B)$, the extra labels in $Z$ and $V_0$ are
independent. Thus
\begin{equation}\label{eq:l8-metadata-Y}
 \begin{split}
 I(Y;V_0|Z,B)
 &=I(Y;V_0|U,W,B)-I(Z;V_0|U,W,B)\\
 &\le M_Y.
 \end{split}
\end{equation}

For the remaining term, write $K_w=p_{B|YW=w}$ and
$\overline K=\sum_wp_W(w)K_w$. Since $W=W(Z)$,
\[
 p_{YB|Z=z}(y,b)=p_{Y|Z=z}(y)K_{w(z)}(b|y).
\]
Use the reference distribution
$p_{Y|A}(y|a)\overline K(b|y)$ in the variational bound for
$I(Y,B;Z|A)$. Direct expansion gives
\begin{equation}\label{eq:l8-joint-divergence}
 \begin{split}
 &\mathbb E D\bigl(p_{YB|Z}\,
           \big\Vert\,p_{Y|A}\overline K\bigr)\\
 &\quad=I(Y;Z|A)
       +\sum_{y,w}p_Y(y)p_W(w)
              D(K_w(\cdot|y)\Vert\overline K(\cdot|y))\\
 &\quad=I(Y;Z|A)+J.
 \end{split}
\end{equation}
Here the averaging in the second term uses $Y\perp W$;
it does not use independence of $Y$ and $Z$.
The reference law depends only on $A$, so its averaged
divergence is at least $I(Y,B;Z|A)$, which is at least
$I(Y;Z|A,B)$. Consequently
\begin{equation}\label{eq:l8-YB-bound}
 I(Y;Z|A,B)\le I(Y;Z|A)+J.
\end{equation}

Finally, let $P_j=p_{Y|T=j}$. The class Markov property gives
$p_{Y|Z=z}=\sum_jt_z(j)P_j$ and
$p_{Y|A=a}=\sum_jt_a(j)P_j$.
All coordinates of these vectors are bounded below by
$\min_{y,j}p(y|j)>0$. Hence
\begin{equation}\label{eq:l8-Y-variance}
 \begin{split}
 I(Y;Z|A)
 &=\mathbb E D\left(\sum_jt_Z(j)P_j\,
                     \middle\Vert\,\sum_jt_A(j)P_j\right)\\
 &\le C\mathbb E\|t_Z-t_A\|_2^2=CV_T.
 \end{split}
\end{equation}
Combining~\eqref{eq:l8-Y-chain}-\eqref{eq:l8-Y-variance},
\[
 I(Y;Z|A,U,V_0)\le CV_T+J+M_Y.
\]
Insert this estimate and~\eqref{eq:l8-S-residual} into
\eqref{eq:l8-insert-Y}, and then use
\eqref{eq:l8-chain-start}-\eqref{eq:l8-rare-label}.
After enlarging $C$, the result is
\[
 I(S;W|U)\le I(Z;B|U)+M_S+Cm+CV_T+J+M_Y,
\]
as asserted. All constants arise from positive probabilities
and fixed finite matrices of the source and augmentation,
so the required uniformity follows.

\section{Proof of Lemma \ref{lem:onehelper}}\label{app-lem-onehelper}
All logarithms are natural. Write
\[
P_x=p_{Y|X}(\cdot|x),\qquad
\sigma=\min_{x\ne x'}\|P_x-P_{x'}\|_2>0.
\]
The inequality $\sigma>0$ holds because the $P_x$ are pairwise
distinct and $\cX$ is finite. We first compare the two conditional
mutual informations and then compute the exact effect of revealing $X$.

\medskip\noindent\emph{1) Lower bound on $I(X;B|U=u)$.}
For each supported $(x,u)$, let
$R_{x,u}=p_{B|X=x,U=u}$. By \eqref{eq:onehelper-law},
\begin{align}
R_{x,u}(b)
&=\sum_w p(w|x,u)p(b|x,u,w)
\notag\\
&\overset{(a)}{=}
 \sum_wp(w|x,u)\sum_y p(y|x)K_w(b|y).
\label{eq:l7-row-given-X}
\end{align}
(a) uses $Y-X-(U,W)$ and $B-(Y,W)-(X,U)$.
For every $w,y$, the channel-error constraint implies
\begin{align}
\|K_w(\cdot|y)-\mathbf e_y\|_1
&=|K_w(y|y)-1|+\sum_{b\ne y}K_w(b|y)
\notag\\
&=2\sum_{b\ne y}K_w(b|y)\le2\delta.
\notag
\end{align}
Consequently,
\begin{align}
\|R_{x,u}-P_x\|_2
&\le\|R_{x,u}-P_x\|_1
\notag\\
&=\left\|\sum_{w,y}p(w|x,u)p(y|x)
            [K_w(\cdot|y)-\mathbf e_y]\right\|_1
\notag\\
&\le\sum_{w,y}p(w|x,u)p(y|x)
            \|K_w(\cdot|y)-\mathbf e_y\|_1
\notag\\
&\le2\delta.
\notag
\end{align}
Thus, whenever $x\ne x'$ are supported given $u$,
\begin{align}
\|R_{x,u}-R_{x',u}\|_2
&\ge\|P_x-P_{x'}\|_2
 -\|R_{x,u}-P_x\|_2
 -\|R_{x',u}-P_{x'}\|_2
\notag\\
&\ge\sigma-4\delta
\overset{(a)}{\ge}\sigma/2,
\label{eq:l7-separation}
\end{align}
where (a) holds if $\delta\le\sigma/8$.

Set $R_u=\sum_xq_u(x)R_{x,u}$. The conditional KL
representation, Pinsker's inequality, and the variance identity yield
\begin{align}
I(X;B|U=u)
&=\sum_xq_u(x)D(R_{x,u}\|R_u)
\notag\\
&\overset{(a)}{\ge}
 \frac12\sum_xq_u(x)\|R_{x,u}-R_u\|_2^2
\notag\\
&\overset{(b)}{=}
 \frac14\sum_{x,x'}q_u(x)q_u(x')
 \|R_{x,u}-R_{x',u}\|_2^2
\notag\\
&\overset{(c)}{\ge}
 \frac{\sigma^2}{16}
 \sum_{x\ne x'}q_u(x)q_u(x')
\notag\\
&=\frac{\sigma^2}{16}
 \left(1-\sum_xq_u(x)^2\right)
\notag\\
&\overset{(d)}{\ge}
 \frac{\sigma^2}{16}
 \left(1-\max_xq_u(x)\right)
\notag\\
&=\frac{\sigma^2}{16}e_u.
\label{eq:l7-lower-bound}
\end{align}
(a) is Pinsker's inequality in nats,
$D(P\|Q)\ge\frac12\|P-Q\|_1^2
\ge\frac12\|P-Q\|_2^2$.
\par\noindent
(b) follows by expanding the square and using
$R_u=\sum_xq_u(x)R_{x,u}$.
\par\noindent
(c) applies \eqref{eq:l7-separation} to every $x\ne x'$.
\par\noindent
(d) uses $\sum_xq_u(x)^2\le\max_xq_u(x)$.

\medskip\noindent\emph{2) Upper bound on $I(X;B|S,U=u)$.}
For every supported $(s,x,u)$, define
$R_{s,x,u}=p_{B|S=s,X=x,U=u}$ and put
$P_s=p_{Y|S}(\cdot|s)$. From $X-S-Y$,
\begin{align}
R_{s,x,u}(b)
&=\sum_w p(w|s,x,u)\sum_y p(y|s)K_w(b|y),
\notag\\
\|R_{s,x,u}-P_s\|_1
&\le\sum_{w,y}p(w|s,x,u)p(y|s)
 \|K_w(\cdot|y)-\mathbf e_y\|_1
\notag\\
&\le2\delta.
\notag
\end{align}
Let $\gamma=\min_{s,y}p(y|s)>0$. The diagonal term in the
preceding channel mixture gives
\begin{align}
R_{s,x,u}(b)
&\ge\sum_w p(w|s,x,u)p(b|s)K_w(b|b)
\notag\\
&\ge p(b|s)(1-\delta)
 \ge\gamma/2,
\qquad\delta\le\tfrac12.
\notag
\end{align}
For each supported $(s,u)$, choose a mode
$x_{s,u}\in\operatorname*{arg\,max}_xp(x|s,u)$.
The quadratic KL upper bound \eqref{eq:l5-KL-upper} now gives
\begin{align}
&D(R_{s,x,u}\|R_{s,x_{s,u},u})
\notag\\
&\le\frac2\gamma
 \|R_{s,x,u}-R_{s,x_{s,u},u}\|_2^2
\notag\\
&\le\frac2\gamma
 \left(\|R_{s,x,u}-P_s\|_1
      +\|P_s-R_{s,x_{s,u},u}\|_1\right)^2
\notag\\
&\le\frac{32}{\gamma}\delta^2,
\quad x\ne x_{s,u}.
\notag
\end{align}
For $x=x_{s,u}$ the divergence is zero. Put
$C_0=32/\gamma$. The reference-distribution identity gives
\begin{align}
&I(X;B|S=s,U=u)
\notag\\
&=\sum_xp(x|s,u)
 D(R_{s,x,u}\|R_{s,u})
\notag\\
&\overset{(a)}{=}
 \sum_xp(x|s,u)
 D(R_{s,x,u}\|R_{s,x_{s,u},u})
-D(R_{s,u}\|R_{s,x_{s,u},u})
\notag\\
&\le\sum_xp(x|s,u)
 D(R_{s,x,u}\|R_{s,x_{s,u},u})
\notag\\
&\le C_0\delta^2
 \sum_{x\ne x_{s,u}}p(x|s,u)
\notag\\
&=C_0\delta^2\bigl[1-\max_xp(x|s,u)\bigr],
\notag
\end{align}
where $R_{s,u}=\sum_xp(x|s,u)R_{s,x,u}$.
Equality (a) follows by expanding the two KL divergences and
canceling the terms containing $\log R_{s,x_{s,u},u}$.
Averaging over $S|U=u$,
\begin{align}
I(X;B|S,U=u)
&=\sum_sp(s|u)I(X;B|s,u)
\notag\\
&\le C_0\delta^2
 \left[1-\sum_sp(s|u)\max_xp(x|s,u)\right]
\notag\\
&\overset{(a)}{\le}
 C_0\delta^2\left[1-\max_x
 \sum_sp(s|u)p(x|s,u)\right]
\notag\\
&=C_0\delta^2\bigl[1-\max_xq_u(x)\bigr]
\notag\\
&=C_0\delta^2e_u.
\label{eq:l7-upper-bound}
\end{align}
(a) is the elementary inequality
$\sum_sp(s|u)\max_xp(x|s,u)
\ge\max_x\sum_sp(s|u)p(x|s,u)$.

Choose
\begin{equation}
\begin{aligned}
 g&:=\frac{\sigma^2}{32},\\
 0<\delta_H&\le\min\left\{
 \frac12,\frac\sigma8,\sqrt{\frac{\sigma^2}{32C_0}}
 \right\}.
\end{aligned}
\label{eq:l7-constants}
\end{equation}
Combining \eqref{eq:l7-lower-bound} and
\eqref{eq:l7-upper-bound}, for each supported $u$,
\begin{align}
&I(X;B|u)-I(X;B|S,u)
\notag\\
&\ge\frac{\sigma^2}{16}e_u-C_0\delta^2e_u
\notag\\
&=\left(\frac{\sigma^2}{16}-C_0\delta^2\right)e_u
\notag\\
&\ge\left(\frac{\sigma^2}{16}-\frac{\sigma^2}{32}\right)e_u
\notag\\
&=ge_u.
\label{eq:l7-gap-final}
\end{align}
This proves \eqref{eq:onehelper-gap}.

\medskip\noindent\emph{3) Information-cost change upon revealing $X$.}
The refinement $U^+=(U,F)$ in \eqref{eq:onehelper-refinement}
is admissible, since $F$ is a function of $(X,U)$.
Using \eqref{eq:l6-first-identity},
\begin{align}
B_{r,S}^{\WA}(U,B,W)
&=rI(X;U)+rI(X;W|S,U)
+I(S;B|U)+I(Y;B|S,W).
\notag
\end{align}
Fix $u\in\mathcal E$, so that $F=X$ at this value of $u$.
Denote by $\Delta(u)$ the change in the conditional
information cost at $u$. The term $I(Y;B|S,W)$ is unchanged,
and
\begin{align}
\Delta(u)
&=rI(X;F|U=u)
+r\bigl[I(X;W|S,U=u,F)
            -I(X;W|S,U=u)\bigr]
+I(S;B|U=u,F)-I(S;B|U=u)
\notag\\
&\overset{(a)}{=}
 rH(X|u)-rI(X;W|S,u)
+I(S;B|X,u)-I(S;B|u)
\notag\\
&\overset{(b)}{=}
 rH(q_u)-rI(X;W|S,u)
-I(X;B|u)+I(X;B|S,u)
\notag\\
&\overset{(c)}{\le}
 rH(q_u)-ge_u.
\label{eq:l7-change-at-u}
\end{align}
(a) follows from $F=X$ at $u$, so
$I(X;F|u)=H(X|u)$ and $I(X;W|S,U^+=(u,X))=0$.
\par\noindent
(b) is the identity
\[
 I(S;B|X,u)-I(S;B|u)
 =I(X;B|S,u)-I(X;B|u),
\]
obtained by expanding $I(S,X;B|u)$ in two orders.
\par\noindent
(c) uses \eqref{eq:onehelper-gap} and
$I(X;W|S,u)\ge0$.

There is no change for $u\notin\mathcal E$. Therefore
\begin{align}
&B_{r,S}^{\WA}(U^+,B,W)-B_{r,S}^{\WA}(U,B,W)
\notag\\
&=\sum_{u\in\mathcal E}p(u)\Delta(u)
\notag\\
&\le\sum_{u\in\mathcal E}p(u)
 \{rH(q_u)-ge_u\},
\label{eq:l7-change-average}
\end{align}
which is \eqref{eq:onehelper-refinement-bound}.

\medskip\noindent\emph{4) Exponential threshold and posterior accuracy.}
For $a(u)\in\operatorname*{arg\,max}_xq_u(x)$ and
$e_u=1-q_u(a(u))$, the binary-error decomposition yields
\begin{align}
H(q_u)
&=H(\mathbf1\{X\ne a(u)\}|u)
+e_uH(X|X\ne a(u),u)
\notag\\
&\le h(e_u)+e_u\log(m-1)
\notag\\
&=-e_u\log e_u-(1-e_u)\log(1-e_u)
   +e_u\log(m-1)
\notag\\
&\overset{(a)}{\le}
 e_u\log\frac{\mathrm e(m-1)}{e_u}.
\label{eq:l7-entropy-bound}
\end{align}
(a) uses $-(1-e_u)\log(1-e_u)\le e_u$;
for $e_u=0$ the right side is understood as zero.
For $u\in\mathcal E_r$ defined by
\eqref{eq:onehelper-exponential-radius},
\begin{align}
\Delta(u)
&\le rH(q_u)-ge_u
\notag\\
&\le e_u\left[r\log\frac{\mathrm e(m-1)}{e_u}-g\right]
\notag\\
&\overset{(a)}{<}
 e_u\left[\frac g2-g\right]
=-\frac g2e_u.
\notag
\end{align}
(a) follows from
$e_u>\mathrm e(m-1)\exp\{-g/(2r)\}$.
Summing this bound gives
\begin{align}
&B_{r,S}^{\WA}(U^+,B,W)-B_{r,S}^{\WA}(U,B,W)
\notag\\
&=\sum_{u\in\mathcal E_r}p(u)\Delta(u)
\notag\\
&\le-\frac g2\sum_{u\in\mathcal E_r}p(u)e_u
\le0.
\label{eq:l7-tail-final}
\end{align}
Finally, let $u^+=(u,f)$ be any supported value. By the
construction of $F$ and $A^+$,
\begin{align}
&\Pr\{X\ne A^+(u^+)\mid U^+=u^+\}
\notag\\
&=\begin{cases}
0,&f\in\cX\quad (u\in\mathcal E_r),\\
e_u,&f=\star\quad (u\notin\mathcal E_r),
\end{cases}
\notag\\
&\le\varepsilon_r.
\notag
\end{align}
This establishes \eqref{eq:onehelper-tail-gain} and
\eqref{eq:onehelper-posterior-radius}. The constants depend only
on $p_{SXY}$, not on the auxiliary alphabet sizes. For nonconstant
$Q$, condition throughout on a supported $Q=q$; the same estimates
hold because $(W,Q)\ind(S,X,Y)$.

\section{Proof of Lemma \ref{lem:decoder-change}}\label{app-lem-decoder-change}

All logarithms are natural. Let
\[
\nu:=\min_{x,y}p(y|x)>0,\qquad
\chi:=\frac{d_{X,-}}{d_{X,-}+d_{X,+}}>0,\qquad
H_M:=Md_{X,+}+1.
\]
Choose $0<\eta_*<1/4$ so small that
\[
\frac\chi2\log\frac1{\eta_*}-\log2\ge H_M,
\]
and then choose
\begin{equation}
\begin{aligned}
0<\tau_M&<\min\{\chi/2,\eta_*/2\},\\
\varepsilon_M&:=\min\left\{
  \frac{\nu\eta_*}{4},\frac{1-1/|\cX|}{2}
  \right\}.
\end{aligned}
\label{eq:dr-constants}
\end{equation}
We first control the posterior $p_{S|U,B}$ and then the posterior
$p_{S|U,V}$ on the decoder-change event.

\medskip\noindent\emph{1) Posterior concentration given $(U,B)$.}
For each $w,y$, write
$K_w(b|y)=p_{B|Y,W}(b|y,w)$. Condition
\eqref{eq:dr-channel} implies
\begin{align}
K_w(y|y)
&=1-\sum_{b\ne y}K_w(b|y)
\ge\tfrac12.
\notag
\end{align}
Under the WA factorization, $Y-X-(U,W)$ and
$B-(Y,W)-(X,U)$. Therefore, for supported $(x,u)$,
\begin{align}
p_{B|X,U}(b|x,u)
&=\sum_wp(w|x,u)p(b|x,u,w)
\notag\\
&\overset{(a)}{=}
 \sum_wp(w|x,u)\sum_yp(y|x)K_w(b|y)
\notag\\
&\overset{(b)}{\ge}
 \sum_wp(w|x,u)p(b|x)K_w(b|b)
\notag\\
&\ge\tfrac12p(b|x)
\ge\nu/2.
\label{eq:dr-lower-B}
\end{align}
(a) uses $Y-X-(U,W)$ and $B-(Y,W)-(X,U)$.
\par\noindent
(b) retains the nonnegative summand $y=b$.
In particular,
\begin{align}
p(B=b|U=u)
&=\sum_xp(x|u)p(b|x,u)\ge\nu/2.
\notag
\end{align}
For $a=a(u)$ and $e_u\le\varepsilon\le\varepsilon_M$,
Bayes' rule gives
\begin{align}
&\Pr\{X\ne a\mid U=u,B=b\}
\notag\\
&=\frac{\Pr\{X\ne a,B=b\mid U=u\}}
        {p(B=b|U=u)}
\notag\\
&\le\frac{\Pr\{X\ne a\mid U=u\}}
 {p(B=b|U=u)}
\notag\\
&\le\frac{2e_u}{\nu}
\le\frac{2\varepsilon}{\nu}.
\notag
\end{align}
The augmentation satisfies \eqref{eq:dr-augmentation}. Since the
WA factorization gives $S-(X,Y)-(U,V,W)$, the tower property yields
\begin{align}
&\Pr\{S\ne X\mid U=u,B=b\}
\notag\\
&=\sum_{x,y}p(x,y|u,b)
 \Pr\{S\ne X\mid X=x,Y=y,U=u,B=b\}
\notag\\
&=\sum_{x,y}p(x,y|u,b)
 \Pr\{S\ne X\mid X=x,Y=y\}
\notag\\
&<\tau_M,
\notag\\
&\Pr\{S\ne X\mid U=u,V=v\}<\tau_M.
\notag
\end{align}
Because $\{S\ne a\}\subseteq
\{S\ne X\}\cup\{X\ne a\}$, we obtain
\begin{align}
&\Pr\{S\ne a(u)\mid U=u,B=b\}
\notag\\
&\le\Pr\{S\ne X\mid u,b\}
   +\Pr\{X\ne a(u)\mid u,b\}
\notag\\
&<\tau_M+\frac{2\varepsilon}{\nu}
\notag\\
&\le\tau_M+\frac{2\varepsilon_M}{\nu}
\notag\\
&\le\tau_M+\frac{\eta_*}{2}
<\eta_*.
\label{eq:dr-prior}
\end{align}

\medskip\noindent\emph{2) A decoder change forces a different posterior.}
Fix a supported $(u,v)\in\mathcal C_\varepsilon$.
Write $a=a(u)$ and $c=\hat x(u,v)$, so $c\ne a$.
Set
\[
 t_X:=\Pr\{X\ne a\mid u,v\},\qquad
 t_{u,v}:=\Pr\{S\ne a\mid u,v\}.
\]
Since $c$ minimizes the conditional expected $X$ distortion,
\begin{align}
d_{X,-}(1-t_X)
&=d_{X,-}\Pr\{X=a\mid u,v\}
\notag\\
&\overset{(a)}{\le}
 \E[d_X(X,c)\mid u,v]
\notag\\
&\overset{(b)}{\le}
 \E[d_X(X,a)\mid u,v]
\notag\\
&=\sum_{x\ne a}p(x|u,v)d_X(x,a)
\notag\\
&\le d_{X,+}\sum_{x\ne a}p(x|u,v)
=d_{X,+}t_X.
\label{eq:dr-bayes}
\end{align}
(a) uses $c\ne a$ and $d_X(a,c)\ge d_{X,-}$.
\par\noindent
(b) is the Bayes-optimality condition
$\E[d_X(X,c)|u,v]\le\E[d_X(X,a)|u,v]$.
Rearranging and using the augmentation bound,
\begin{align}
t_X
&\ge\frac{d_{X,-}}{d_{X,-}+d_{X,+}}=\chi,
\notag\\
t_{u,v}
&\ge\Pr\{X\ne a\mid u,v\}
 -\Pr\{S\ne X\mid u,v\}
\notag\\
&>\chi-\tau_M
\ge\chi/2.
\label{eq:dr-posterior-shift}
\end{align}
Let $b=b(v)$ and write
\[
 q_{u,v}:=\Pr\{S\ne a\mid U=u,B=b(v)\}.
\]
Because $(u,v)\in\mathcal C_\varepsilon$ implies
$e_u\le\varepsilon$, \eqref{eq:dr-prior} gives
$q_{u,v}<\eta_*$. Apply the KL data-processing inequality to
the indicator $s\mapsto\mathbf1\{s\ne a\}$:
\begin{align}
&D(p_{S|u,v}\|p_{S|u,b(v)})
\notag\\
&\overset{(a)}{\ge}
 D\!\left(
 \operatorname{Bern}(t_{u,v})\middle\|
 \operatorname{Bern}(q_{u,v})\right)
\notag\\
&=t_{u,v}\log\frac{t_{u,v}}{q_{u,v}}
 +(1-t_{u,v})\log\frac{1-t_{u,v}}{1-q_{u,v}}
\notag\\
&=t_{u,v}\log\frac1{q_{u,v}}
 +(1-t_{u,v})\log\frac1{1-q_{u,v}}
 -h(t_{u,v})
\notag\\
&\overset{(b)}{\ge}
 t_{u,v}\log\frac1{q_{u,v}}-h(t_{u,v})
\notag\\
&\overset{(c)}{\ge}
 \frac\chi2\log\frac1{\eta_*}-\log2
\notag\\
&\overset{(d)}{\ge}H_M.
\label{eq:dr-kl}
\end{align}
(a) is data processing for relative entropy.
\par\noindent
(b) uses $(1-t)\log[1/(1-q)]\ge0$ for $t,q\in[0,1]$.
\par\noindent
(c) follows from $t_{u,v}\ge\chi/2$,
$q_{u,v}<\eta_*$, and $h(t_{u,v})\le\log2$.
\par\noindent
(d) is the defining choice of $\eta_*$.

\medskip\noindent\emph{3) Averaging over the decoder-change event.}
Since $B=b(V)$, $H(B|U,V)=0$ and
$p_{S|u,v,b(v)}=p_{S|u,v}$. Thus
\begin{align}
&I(S;V|U,B)
\notag\\
&=\sum_{u,b}p(u,b)
 \sum_vp(v|u,b)
 D(p_{S|u,v,b}\|p_{S|u,b})
\notag\\
&=\sum_{u,v}p(u,v)
 D(p_{S|u,v}\|p_{S|u,b(v)})
\notag\\
&\overset{(a)}{\ge}
 \sum_{(u,v)\in\mathcal C_\varepsilon}p(u,v)
 D(p_{S|u,v}\|p_{S|u,b(v)})
\notag\\
&\overset{(b)}{\ge}
 H_M\sum_{(u,v)\in\mathcal C_\varepsilon}p(u,v)
\notag\\
&=H_M\Pr\{\mathcal C_\varepsilon\}
\notag\\
&=(Md_{X,+}+1)\Pr\{\mathcal C_\varepsilon\}.
\label{eq:dr-avg}
\end{align}
(a) discards the nonnegative KL terms outside $\mathcal C_\varepsilon$.
\par\noindent
(b) applies \eqref{eq:dr-kl} to each $(u,v)$ in the event.
This is \eqref{eq:dr-bound}. The constants were selected using
only $p_{XY}$, $d_X$, and $M$, independently of all auxiliary
alphabet sizes. Conditioning throughout on a supported
$Q=q$ leaves the same constants valid.

\color{black}
\section{Proof of Lemma \ref{lemma-lambdamu-D}}\label{app-lemma-lambdamu-D}

\begin{proof}
    First, we give a lower bound for $F_{\mathrm{BT}}(r;D_X,D_Y)$ using Fano's inequality.

    Denote $L(r)\coloneqq rH(X)+H(Y|X)$. Recall the definition of $\omega_X(D)$ and define the $Y$ analogues,
    \begin{align}
        &t_X(D)\coloneqq\min\{D/d_{X,-},1-1/|\mathcal{X}|\},\\
        &\omega_X(D)\coloneqq h(t_X(D))+t_X(D)\log(|\mathcal{X}|-1),\\
        &t_Y(D)\coloneqq\min\{D/d_{Y,-},1-1/|\mathcal{Y}|\},\\
        &\omega_Y(D)\coloneqq h(t_Y(D))+t_Y(D)\log(|\mathcal{Y}|-1).
    \end{align}
    For any strictly achievable rate-distortion tuple $(R_1,R_2,D_X,D_Y)$ and any $r\in[0,1]$, consider a corresponding blocklength-$n$ two-terminal source code,
    \begin{align}
        r R_1+R_2&=r(R_1+R_2)+(1-r)R_2\\
        &\geq \frac{r}{n}H(M_1,M_2)+\frac{1-r}{n}H(M_2|M_1)\\
        &\geq \frac{r}{n}I(X^n,Y^n;M_1,M_2)+\frac{1-r}{n}I(Y^n;M_2|M_1)\\
        &\geq \frac{r}{n}(H(X^n,Y^n)-H(X^n,Y^n|M_1,M_2))+\frac{1-r}{n}(H(Y^n|M_1)-H(Y^n|M_1,M_2))\\
        &\geq \frac{r}{n}(H(X^n,Y^n)-H(X^n|\hat{X}^n)-H(Y^n|\hat{Y}^n))+\frac{1-r}{n}(H(Y^n|X^n)-H(Y^n|\hat{Y}^n))\label{eq:lem10-104}\\
        &\geq L(r)-\frac{r}{n}\sum_{i=1}^nH(X_i|\hat{X}_i)-\frac{1}{n}\sum_{i=1}^n H(Y_i|\hat{Y}_i)\label{eq:1em10-105}
    \end{align}
    where \eqref{eq:lem10-104} is from the Markov chain $(X^n,Y^n)\leftrightarrow(M_1,M_2)\leftrightarrow(\hat X^n,\hat Y^n)$ and $Y^n\leftrightarrow X^n\leftrightarrow M_1$.
    
    By Fano's inequality,
\begin{align}
    H(X_i|\hat{X}_i)
    &\leq h\big(\Pr\{X_i\neq\hat{X}_i\}\big)
    \notag\\
    &\quad+
    \Pr\{X_i\neq\hat{X}_i\}\log(|\mathcal{X}|-1).
\end{align}
Denote the average symbol error probability by
\begin{equation}
    \bar{e}_X:=
    \frac{1}{n}\sum_{i=1}^{n}
    \Pr\{X_i\neq\hat{X}_i\}.
\end{equation}
By the concavity of the binary entropy function,
\begin{align}
    \frac{1}{n}\sum_{i=1}^{n}H(X_i|\hat{X}_i)
    &\leq h(\bar{e}_X)
    +\bar{e}_X\log(|\mathcal{X}|-1).
\end{align}
Moreover, by the definition of $d_{X,-}$ and the
distortion constraint,
\begin{align}
    d_{X,-}\bar{e}_X
    &\leq \frac{1}{n}\sum_{i=1}^{n}
    \mathbb{E}[d_X(X_i,\hat{X}_i)]
    \notag\\
    &\leq D_X.
\end{align}
Consequently,
\begin{equation}
    0\leq\bar{e}_X
    \leq\min\left\{\frac{D_X}{d_{X,-}},1\right\}.
\end{equation}
Since the function
$h(t)+t\log(|\mathcal{X}|-1)$ is nondecreasing on
$[0,1-1/|\mathcal{X}|]$ and nonincreasing on
$[1-1/|\mathcal{X}|,1]$, we have
\begin{align}
    &\frac{1}{n}\sum_{i=1}^{n}H(X_i|\hat{X}_i)
    \notag\\
    &\leq
    \max_{0\leq t\leq
    \min\{D_X/d_{X,-},1\}}
    \big\{h(t)+t\log(|\mathcal{X}|-1)\big\}
    \notag\\
    &=h(t_X(D_X))
    +t_X(D_X)\log(|\mathcal{X}|-1)
    \notag\\
    &=\omega_X(D_X).
\end{align}
Similarly,
\begin{equation}
    \frac{1}{n}\sum_{i=1}^{n}H(Y_i|\hat{Y}_i)
    \leq\omega_Y(D_Y).
\end{equation}
Substituting the above two inequalities into
the lower bound on the weighted sum-rate yields
\begin{equation}
    rR_1+R_2
    \geq L(r)-r\omega_X(D_X)-\omega_Y(D_Y).
\end{equation}
Since $\omega_X(\cdot)$ and $\omega_Y(\cdot)$
are continuous, the above inequality holds for
every achievable rate-distortion tuple by taking
the closure of the set of strictly achievable
rate-distortion tuples. Therefore, by the
inclusion of the Berger-Tung inner bound in
the achievable rate region,
\begin{align}
    F_{\mathrm{BT}}(r;D_X,D_Y)
    &\geq F(r;D_X,D_Y)
    \notag\\
    &\geq L(r)-r\omega_X(D_X)-\omega_Y(D_Y).
    \label{eq:converse-fano}
\end{align}

    Next, we give upper bounds on $F_{\mathrm{BT}}(r;0,h)$ and $F_{\mathrm{BT}}(r;h,0)$ for small $h$ by constructing a Berger-Tung test channel satisfying the corresponding distortion constraints.

    For $F_{\mathrm{BT}}(r;0,h)$, fix $y_1,y_2\in\mathcal Y$, such that $d_Y(y_1,y_2)=d_{Y,-}$. Take $U=X$ and $V$ on alphabet $\mathcal Y$ with $P(V=Y|Y\neq y_1)=1$, $P(V=y_1|Y=y_1)=1-t_1$, $P(V=y_2|Y=y_1)=t_1$. Set $t_1=\frac{h}{p_Y(y_1)d_{Y,-}}$,
    \begin{align}
        &\mathbb E[d_X(X,U)]=0,\\
        &\mathbb E[d_Y(Y,V)]=p_Y(y_1)t_1d_{Y,-}=h,
    \end{align}
    so the distortion constraints are satisfied. The corresponding weighted sum-rate
    \begin{align}
        &rI(X;U)+I(Y;V|U)\\
        &=rH(X)+H(Y|X)-H(Y|V,X)\\
        &=L(r)-\sum_{v\in\mathcal Y,x\in\mathcal X}p_{VX}(v,x)H(Y|V=v,X=x)\\
        &=L(r)-\sum_{x\in\mathcal X}p_{VX}(y_2,x)H(Y|V=y_2,X=x)\\
        &=L(r)+\sum_{x\in\mathcal X}p_{VX}(y_2,x)\sum_{y\in\mathcal Y}p_{Y|VX}(y|y_2,x)\log p_{Y|VX}(y|y_2,x)\\
        &=L(r)+\sum_{x\in\mathcal X}p_{VX}(y_2,x)\left(p_{Y|VX}(y_1|y_2,x)\log p_{Y|VX}(y_1|y_2,x)+p_{Y|VX}(y_2|y_2,x)\log p_{Y|VX}(y_2|y_2,x)\right)\\
        &=L(r)+\sum_{x\in\mathcal X}\left(p_{YVX}(y_1,y_2,x)\log \frac{p_{YVX}(y_1,y_2,x)}{p_{VX}(y_2,x)}+p_{YVX}(y_2,y_2,x)\log \frac{p_{YVX}(y_2,y_2,x)}{p_{VX}(y_2,x)}\right)\\
        &=L(r)+\sum_{x\in\mathcal X}\left(p_{YX}(y_1,x)t_1\log \frac{p_{YX}(y_1,x)t_1}{p_{YX}(y_1,x)t_1+p_{YX}(y_2,x)}+p_{YX}(y_2,x)\log \frac{p_{YX}(y_2,x)}{p_{YX}(y_1,x)t_1+p_{YX}(y_2,x)}\right)\\
        &\leq L(r)+\sum_{x\in\mathcal X}\left(p_{YX}(y_1,x)t_1\log \frac{p_{YX}(y_1,x)t_1}{p_{YX}(y_2,x)}\right)\\
        &= L(r)+\sum_{x\in\mathcal X}\left(p_{YX}(y_1,x)t_1\log t_1+p_{YX}(y_1,x)t_1\log \frac{p_{YX}(y_1,x)}{p_{YX}(y_2,x)}\right)\\
        &\leq L(r)+p_{Y}(y_1)t_1\log t_1+\sum_{x\in\mathcal X}\left(p_{YX}(y_1,x)\log \frac{p_{YX}(y_1,x)}{p_{YX}(y_2,x)}\right)t_1\\
        &\leq L(r)+\frac{h}{d_{Y,-}}\log h-\frac{h}{d_{Y,-}}\log (p_Y(y_1)d_{Y,-})+\sum_{x\in\mathcal X}\left(p_{YX}(y_1,x)\log \frac{p_{YX}(y_1,x)}{p_{YX}(y_2,x)}\right)\frac{h}{p_Y(y_1)d_{Y,-}}\\
        &=L(r)+\frac{h}{d_{Y,-}}\log h+c_1h \label{eq:lem10-128}
    \end{align}
    where $c_1\coloneqq\frac{1}{p_Y(y_1)d_{Y,-}}\sum_{x\in\mathcal X}\left(p_{YX}(y_1,x)\log \frac{p_{YX}(y_1,x)}{p_{YX}(y_2,x)}\right)-\frac{\log (p_Y(y_1)d_{Y,-})}{d_{Y,-}}$, \eqref{eq:lem10-128} follows from the definition of $c_1$.
    Thus, we have
    \begin{align}
        F_{\mathrm{BT}}(r;0,h)\leq L(r)+\frac{h}{d_{Y,-}}\log h+c_1h.
    \end{align}
    
    For $F_{\mathrm{BT}}(r;h,0)$, fix $x_1,x_2\in\mathcal X$, such that $d_X(x_1,x_2)=d_{X,-}$. Take $V=Y$ and $U$ on alphabet $\mathcal X$ with $P(U=X|X\neq x_1)=1$, $P(U=x_1|X=x_1)=1-t_2$, $P(U=x_2|X=x_1)=t_2$. Set $t_2=\frac{h}{p_X(x_1)d_{X,-}}$.
    \begin{align}
        &\mathbb E[d_Y(Y,V)]=0,\\
        &\mathbb E[d_X(X,U)]=p_X(x_1)t_2d_{X,-}=h,
    \end{align}
    so the distortion constraints are satisfied. The corresponding weighted sum-rate
    \begin{align}
        &rI(X;U)+I(Y;V|U)\\
        &=rH(X)+H(Y|X)-rH(X|U)+I(X;Y|U)\\
        &=L(r)-r\sum_{u\in\mathcal X}p_{U}(u)H(X|U=u)+\sum_{u\in\mathcal X}p_U(u)I(X;Y|U=u)\\
        &=L(r)-rp_{U}(x_2)H(X|U=x_2)+p_U(x_2)I(X;Y|U=x_2)\\
        &=L(r)+rp_{U}(x_2)\sum_{x\in\mathcal X}p_{X|U}(x|x_2)\log p_{X|U}(x|x_2)+p_U(x_2)\sum_{x\in\mathcal X,y\in\mathcal Y}p_{XY|U}(x,y|x_2)\log\frac{p_{XY|U}(x,y|x_2)}{p_{X|U}(x|x_2)p_{Y|U}(y|x_2)}\\
        &=L(r)+r\left(p_{XU}(x_1,x_2)\log \frac{p_{XU}(x_1,x_2)}{p_U(x_2)}+p_{XU}(x_2,x_2)\log \frac{p_{XU}(x_2,x_2)}{p_U(x_2)}\right)\\
        &\quad+\sum_{y\in\mathcal Y}\left(p_{XYU}(x_1,y,x_2)\log\frac{p_{XYU}(x_1,y,x_2)p_U(x_2)}{p_{XU}(x_1,x_2)p_{YU}(y,x_2)}+p_{XYU}(x_2,y,x_2)\log\frac{p_{XYU}(x_2,y,x_2)p_U(x_2)}{p_{XU}(x_2,x_2)p_{YU}(y,x_2)}\right)\\
        &=L(r)+r\left(p_{X}(x_1)t_2\log \frac{p_{X}(x_1)t_2}{p_{X}(x_1)t_2+p_{X}(x_2)}+p_{X}(x_2)\log \frac{p_{X}(x_2)}{p_{X}(x_1)t_2+p_{X}(x_2)}\right)\\
        &\;+\sum_{y\in\mathcal Y}\left(p_{XY}(x_1,y)t_2\log\frac{p_{XY}(x_1,y)t_2(p_{X}(x_1)t_2+p_{X}(x_2))}{p_{X}(x_1)t_2(p_{XY}(x_1,y)t_2+p_{XY}(x_2,y))}+p_{XY}(x_2,y)\log\frac{p_{XY}(x_2,y)(p_{X}(x_1)t_2+p_{X}(x_2))}{p_{X}(x_2)(p_{XY}(x_1,y)t_2+p_{XY}(x_2,y))}\right)\\
        &\leq L(r)+rp_{X}(x_1)t_2\log \frac{t_2}{p_{X}(x_2)}+\sum_{y\in\mathcal Y}\left(t_2\log\frac{1}{p_{X}(x_1)p_{XY}(x_2,y)}+\frac{t_2}{p_{X}(x_2)}\right)\\
        &=L(r)+rp_{X}(x_1)t_2\log t_2+\left(rp_{X}(x_1)\log \frac{1}{p_{X}(x_2)}+\sum_{y\in\mathcal Y}\left(\log\frac{1}{p_{X}(x_1)p_{XY}(x_2,y)}+\frac{1}{p_{X}(x_2)}\right)\right)t_2\\
        &=L(r)+\frac{rh}{d_{X,-}}\log h-\frac{rh}{d_{X,-}}\log(p_X(x_1)d_{X,-})\\
        &\quad+\left(rp_{X}(x_1)\log \frac{1}{p_{X}(x_2)}+\sum_{y\in\mathcal Y}\left(\log\frac{1}{p_{X}(x_1)p_{XY}(x_2,y)}+\frac{1}{p_{X}(x_2)}\right)\right)\frac{h}{p_X(x_1)d_{X,-}}\\
        &=L(r)+\frac{rh}{d_{X,-}}\log h+c_2(r)h
    \end{align}
    where $c_2(r)\coloneqq\frac{1}{p_X(x_1)d_{X,-}}\left(rp_{X}(x_1)\log \frac{1}{p_{X}(x_2)}+\sum_{y\in\mathcal Y}\left(\log\frac{1}{p_{X}(x_1)p_{XY}(x_2,y)}+\frac{1}{p_{X}(x_2)}\right)\right)-\frac{r\log(p_X(x_1)d_{X,-})}{d_{X,-}}$.
    Denote $C_2=\max\{c_2(0),c_2(1)\}$. Thus, we have
    \begin{align}
        F_{\mathrm{BT}}(r;h,0)\leq L(r)+\frac{rh}{d_{X,-}}\log h+C_2h.
    \end{align}
    
    Based on the above bounds, we can demonstrate that the components of the subgradient of $F_{\mathrm{BT}}(r;D_X,D_Y)$ can be arbitrarily large when we choose sufficiently small $D_X$ and $D_Y$.
    At every strictly positive distortion pair, the finite convex nonincreasing function $F_{\mathrm{BT}}(r;\cdot,\cdot)$ has a subgradient $(-\lambda,-\mu)$ with $\lambda,\mu\geq0$. For $D_X,D_Y<h$, the convexity gives
    \begin{align}
        \lambda(h-D_X)\geq& F_{\mathrm{BT}}(r;D_X,D_Y)-F_{\mathrm{BT}}(r;h,0)+\mu D_Y\\
        \geq&\frac{rh}{d_{X,-}}\log\frac{1}{h}-C_2h-r\omega_X(D_X)-\omega_Y(D_Y)+\mu D_Y\\
        \geq&\frac{rh}{d_{X,-}}\log\frac{1}{h}-C_2h-r\omega_X(D_X)-\omega_Y(D_Y),
    \end{align}
    and
    \begin{align}
        \mu(h-D_Y)\geq& F_{\mathrm{BT}}(r;D_X,D_Y)-F_{\mathrm{BT}}(r;0,h)+\lambda D_X\\
        \geq&\frac{h}{d_{Y,-}}\log\frac{1}{h}-c_1h-r\omega_X(D_X)-\omega_Y(D_Y)+\lambda D_X\\
        \geq&\frac{h}{d_{Y,-}}\log\frac{1}{h}-c_1h-r\omega_X(D_X)-\omega_Y(D_Y).
    \end{align}
    Thus, $\lambda$ and $\mu$ can be lower bounded by
    \begin{align}
        \lambda\geq\frac{r}{d_{X,-}}\log\frac{1}{h}-C_2-\frac{r\omega_X(D_X)+\omega_Y(D_Y)}{h}\coloneqq g_\lambda(D_X,D_Y),
    \end{align}
    and
    \begin{align}
        \mu\geq\frac{1}{d_{Y,-}}\log\frac{1}{h}-c_1-\frac{r\omega_X(D_X)+\omega_Y(D_Y)}{h}\coloneqq g_\mu(D_X,D_Y).
    \end{align}

    For any $r_0\in(0,1]$, $\lambda_0>0$,
and $\mu_0>0$, choose
\begin{align}
    0<h<\min\Big\{&
    1,
    \exp\left\{
        -\frac{d_{X,-}}{r_0}
        (\lambda_0+C_2+1)
    \right\},
    \notag\\
    &\exp\left\{
        -d_{Y,-}(\mu_0+c_1+1)
    \right\},
    \notag\\
    &p_X(x_1)d_{X,-},
    p_Y(y_1)d_{Y,-}
    \Big\}.
\end{align}
Since $0<r\leq1$, we have
\begin{equation}
    r\omega_X(D_X)+\omega_Y(D_Y)
    \leq\omega_X(D_X)+\omega_Y(D_Y).
\end{equation}
Since $\omega_X(D_X)$ and $\omega_Y(D_Y)$
tend to zero as $D_X$ and $D_Y$ tend to zero,
respectively, there exists $D_0\in(0,h)$
such that
\begin{equation}
    \omega_X(D_X)+\omega_Y(D_Y)\leq h
\end{equation}
for every $D_X,D_Y\in(0,D_0)$.

Consequently, for every $r\in[r_0,1]$,
\begin{align}
    \lambda
    &\geq
    \frac{r_0}{d_{X,-}}\log\frac{1}{h}
    -C_2
    \notag\\
    &\quad-
    \frac{\omega_X(D_X)+\omega_Y(D_Y)}{h}
    \notag\\
    &>\lambda_0.
\end{align}
Similarly, for every $r\in(0,1]$,
\begin{align}
    \mu
    &\geq
    \frac{1}{d_{Y,-}}\log\frac{1}{h}
    -c_1
    \notag\\
    &\quad-
    \frac{\omega_X(D_X)+\omega_Y(D_Y)}{h}
    \notag\\
    &>\mu_0.
\end{align}
The choices of $h$ and $D_0$ are independent
of $r$ and of the selected subgradient.
In particular, the second assertion can be
established independently of $r_0$ and
$\lambda_0$ by retaining only the constraints
on $h$ associated with the lower bound on
$\mu$.
This completes the proof.
\end{proof}

\section{Proof of Lemma \ref{lem-ratio}}\label{app-lem-ratio}

The key observation is that symbols in the same conditional-law class
$T(X)$ cannot be distinguished using $Y$. We perturb a BT test channel
by resampling $X$ within its class before applying the first-terminal
channel. The joint law of the resampled source and $Y$ is preserved,
so the second-terminal information and $Y$-distortion are unchanged.
We compare the reduction in first-terminal information with the
increase in $X$-distortion to establish \eqref{eq:multiplier-ratio}.

To construct the perturbation, fix $0<\zeta<1$ and generate $X'$
conditionally on $X=x$, independently of $Y$, according to
\begin{equation}\label{eq:H10}
 P_\zeta(x'|x)=(1-\zeta)\mathbf1\{x'=x\}
              +\zeta p_{X|T}(x'|T(x)).
\end{equation}
Thus, with probability $1-\zeta$, we keep $X'=X$; otherwise, we draw
$X'$ from $p_{X|T}(\cdot|T(X))$. Since the kernel is supported on the
class of $X$,
\begin{equation*}
 T(X')=T(X)\quad\text{a.s.},\qquad X'-X-Y.
\end{equation*}

The kernel preserves the joint distribution with $Y$. To verify this,
fix $x'$ and $y$ and put $t'=T(x')$. By the definition of $T$,
$p_{Y|X}(y|x)=p_{Y|T}(y|t')$ whenever $T(x)=t'$. Hence
\begin{equation}\label{eq:H11}
\begin{aligned}
 p_{X'Y}(x',y)
 &=\sum_x p_{XY}(x,y)P_\zeta(x'|x)\\
 &=(1-\zeta)p_{XY}(x',y)
   +\zeta p_{X|T}(x'|t')\sum_{x:T(x)=t'}p_{XY}(x,y)\\
 &=(1-\zeta)p_{XY}(x',y)
   +\zeta p_{X|T}(x'|t')p_T(t')p_{Y|T}(y|t')\\
 &=(1-\zeta)p_{XY}(x',y)+\zeta p_{XY}(x',y)\\
 &=p_{XY}(x',y).
\end{aligned}
\end{equation}
Consequently, $(X',Y)$ has exactly the same joint distribution as
$(X,Y)$, although $X'$ need not equal $X$.

We next quantify the perturbation. Its mismatch probability follows
from \eqref{eq:H10}:
\begin{equation}\label{eq:H12}
\begin{aligned}
 \Pr\{X'\ne X\}
 &=\sum_xp_X(x)\sum_{x'\ne x}P_\zeta(x'|x)\\
 &=\zeta\sum_xp_X(x)\bigl[1-p_{X|T}(x|T(x))\bigr]\\
 &=\zeta\sum_t p_T(t)
   \left[1-\sum_{x:T(x)=t}p_{X|T}(x|t)^2\right]\\
 &=\kappa_X\zeta.
\end{aligned}
\end{equation}
For $x'\ne x$, we also have
$P_\zeta(x'|x)=\zeta p_{X|T}(x'|T(x))\le\zeta$.
The off-diagonal contributions to the conditional entropy are
nonnegative. Retaining only these contributions gives
\begin{equation}\label{eq:H13}
\begin{aligned}
 H(X'|X)
 &=\sum_xp_X(x)\sum_{x'}P_\zeta(x'|x)
   \log\frac1{P_\zeta(x'|x)}\\
 &\ge\sum_xp_X(x)\sum_{x'\ne x}P_\zeta(x'|x)
   \log\frac1{P_\zeta(x'|x)}\\
 &\ge\log\frac1\zeta
   \sum_xp_X(x)\sum_{x'\ne x}P_\zeta(x'|x)\\
 &=\kappa_X\zeta\log\frac1\zeta.
\end{aligned}
\end{equation}
We use the convention $0\log(1/0)=0$.

We now use the resampling kernel to modify an arbitrary feasible BT
product test channel. Denote its first source symbol by $X'$ to
distinguish it from the true symbol $X$ in the perturbed experiment:
\begin{equation*}
\begin{aligned}
 \Pold(x',y,q,u,v)
 &=p_{X'Y}(x',y)p_Q(q)p^{\mathrm{old}}_{U|X'Q}(u|x',q)p^{\mathrm{old}}_{V|YQ}(v|y,q).
\end{aligned}
\end{equation*}
Let $\hat X'=f(U,V,Q)$ and $\hat Y=g(U,V,Q)$ be the old
reconstructions, with expected distortions at most $(D_X,D_Y)$.
Because $p_{X'Y}=p_{XY}$, the old channel is a BT channel for the
original source law. Fano's inequality gives
\begin{equation*}
 \Hold(X'|U,V,Q)\le\omega_X(D_X).
\end{equation*}

Under the new experiment, the first terminal observes the true $X$,
generates $X'$ using \eqref{eq:H10}, and then applies the old channel
$p^{\mathrm{old}}_{U|X'Q}$. The second terminal and both reconstruction
functions are unchanged. Explicitly,
\begin{equation*}
\begin{aligned}
 \Pnew(x,y,x',q,u,v)
 &=p_{XY}(x,y)p_Q(q)P_\zeta(x'|x) p^{\mathrm{old}}_{U|X'Q}(u|x',q)
                  p^{\mathrm{old}}_{V|YQ}(v|y,q).
\end{aligned}
\end{equation*}
After marginalizing over $X'$, the effective first-terminal test
channel is
\begin{equation}\label{eq:H14}
 p^{\mathrm{new}}_{U|XQ}(u|x,q)
 =\sum_{x'}P_\zeta(x'|x)p^{\mathrm{old}}_{U|X'Q}(u|x',q).
\end{equation}
Together with
$p^{\mathrm{new}}_{V|YQ}=p^{\mathrm{old}}_{V|YQ}$, this yields the
BT product factorization
\begin{equation*}
 p_{XY}p_Qp^{\mathrm{new}}_{U|XQ}p^{\mathrm{new}}_{V|YQ}.
\end{equation*}
Thus the new channel is BT-admissible for the true source $(X,Y)$.

On the other hand, marginalizing the new experiment over $X$ and
using \eqref{eq:H11} gives
\begin{align*}
 \Pnew(x',y,q,u,v)
 &=\left[\sum_xp_{XY}(x,y)P_\zeta(x'|x)\right]p_Q(q) p^{\mathrm{old}}_{U|X'Q}(u|x',q)
   p^{\mathrm{old}}_{V|YQ}(v|y,q)\\
 &=\Pold(x',y,q,u,v).
\end{align*}
In particular,
\begin{align*}
 \Inew(Y;V|U,Q)&=\Iold(Y;V|U,Q),\\
 \Hnew(X'|U,V,Q)&=\Hold(X'|U,V,Q)\le\omega_X(D_X),\\
 \mathbb E_{\mathrm{new}}d_X(X',f(U,V,Q))&\le D_X,\\
 \mathbb E_{\mathrm{new}}d_Y(Y,g(U,V,Q))&\le D_Y.
\end{align*}
These identities distinguish the unchanged law of
$(X',Y,U,V,Q)$ from the changed law of the true symbol $X$.

It remains to assess the effect of the perturbation on the true-source
distortion and the weighted rate. The new $X$-distortion is measured
relative to $X$, not $X'$. Since $d_X\ge0$ and $d_{X,+}$ is its
maximum, for every $x,x',a\in\cX$,
\begin{equation}\label{eq:H18}
 d_X(x,a)\le d_X(x',a)+d_{X,+}\mathbf1\{x\ne x'\}.
\end{equation}
Taking expectations in the new experiment and using \eqref{eq:H12},
\begin{align*}
 \mathbb E_{\mathrm{new}}d_X(X,f(U,V,Q))
 &\le\mathbb E_{\mathrm{new}}d_X(X',f(U,V,Q))
      +d_{X,+}\Pr\{X\ne X'\}\\
 &\le D_X+d_{X,+}\kappa_X\zeta.
\end{align*}
The $Y$-distortion stays at most $D_Y$ because the
$(Y,U,V,Q)$ marginal is unchanged.

For the weighted rate, the second-terminal mutual information is also
unchanged. To compare the first-terminal terms, note that the new law
satisfies $X-(X',Q)-U$. Expanding the same mutual information in two orders,
\begin{align*}
 \Inew(X,X';U|Q)
 &=\Inew(X;U|Q)+\Inew(X';U|X,Q)\\
 &=\Inew(X';U|Q)+\Inew(X;U|X',Q)\\
 &=\Iold(X';U|Q).
\end{align*}
Therefore,
\begin{equation}\label{eq:H15}
 \Iold(X';U|Q)-\Inew(X;U|Q)=\Inew(X';U|X,Q).
\end{equation}

We next verify the conditional independence needed to adjoin $V$.
For supported $x,q$, the new joint law factors as
\begin{equation}\label{eq:H16}
\begin{aligned}
 p^{\mathrm{new}}_{X'UV|XQ}(x',u,v|x,q)
 &=P_\zeta(x'|x)p^{\mathrm{old}}_{U|X'Q}(u|x',q) \sum_y p_{Y|X}(y|x)p^{\mathrm{old}}_{V|YQ}(v|y,q).
\end{aligned}
\end{equation}
Hence $(X',U)-(X,Q)-V$ and
$\Inew(X';V|X,U,Q)=0$. Applying the chain rule and the independence
of $Q$ from $(X,X')$,
\begin{align*}
 \Iold(X';U|Q)-\Inew(X;U|Q)
 &=\Inew(X';U|X,Q)\\
 &=\Inew(X';U,V|X,Q)\\
 &=\Hnew(X'|X,Q)-\Hnew(X'|X,U,V,Q)\\
 &=H(X'|X)-\Hnew(X'|X,U,V,Q)\\
 &\ge H(X'|X)-\Hnew(X'|U,V,Q)\\
 &\ge\kappa_X\zeta\log\frac1\zeta-\omega_X(D_X),
\end{align*}
where the final inequality follows from \eqref{eq:H13} and the
preserved Fano bound for $X'$. We have proved
\begin{equation}\label{eq:H17}
 \Iold(X';U|Q)-\Inew(X;U|Q)
 \ge\kappa_X\zeta\log\frac1\zeta-\omega_X(D_X).
\end{equation}
Consequently, if
\begin{align*}
 C_{\mathrm{old}}&=r\Iold(X';U|Q)+\Iold(Y;V|U,Q),\\
 C_{\mathrm{new}}&=r\Inew(X;U|Q)+\Inew(Y;V|U,Q),
\end{align*}
then
\begin{align*}
 C_{\mathrm{new}}
 &=C_{\mathrm{old}}-r\bigl[\Iold(X';U|Q)-\Inew(X;U|Q)\bigr]\\
 &\le C_{\mathrm{old}}-r\left[\kappa_X\zeta\log\frac1\zeta
                             -\omega_X(D_X)\right].
\end{align*}

We now compare the perturbed BT cost
with the supporting hyperplane.
The preceding bounds show that the
perturbed BT test channel satisfies the
distortion constraints
$(D_X+d_{X,+}\kappa_X\zeta,D_Y)$,
and that its weighted corner cost is at most
\[
    C_{\mathrm{old}}
    -r\left[
        \kappa_X\zeta\log\frac{1}{\zeta}
        -\omega_X(D_X)
    \right].
\]

To account for the closure in the
definition of the Berger-Tung region,
take a sequence of BT test channels with
distortions at most
$(D_X+\epsilon_n,D_Y+\epsilon_n)$
and weighted corner costs
\[
    C_{\mathrm{old},n}
    \leq
    F_{\mathrm{BT}}(r;D_X,D_Y)
    +\epsilon_n,
\]
where $\epsilon_n\downarrow0$.
Applying the preceding construction
to each test channel gives
\begin{align}
    &F_{\mathrm{BT}}\big(
        r;D_X+\epsilon_n
        +d_{X,+}\kappa_X\zeta,
        D_Y+\epsilon_n
    \big)
    \notag\\
    &\quad\leq
    C_{\mathrm{old},n}
    -r\left[
        \kappa_X\zeta\log\frac{1}{\zeta}
        -\omega_X(D_X+\epsilon_n)
    \right].
\end{align}
By the continuity of
$F_{\mathrm{BT}}(r;\cdot,\cdot)$ on
$\mathbb{R}_+^2$ and that of
$\omega_X(\cdot)$, letting $n\to\infty$
yields
\begin{align}
    &F_{\mathrm{BT}}\big(
        r;D_X+d_{X,+}\kappa_X\zeta,D_Y
    \big)
    \notag\\
    &\quad\leq
    F_{\mathrm{BT}}(r;D_X,D_Y)
    \notag\\
    &\qquad-
    r\left[
        \kappa_X\zeta\log\frac{1}{\zeta}
        -\omega_X(D_X)
    \right].
    \label{eq:resampling-BT-cost}
\end{align}

Since $(-\lambda,-\mu)$ is a subgradient
of $F_{\mathrm{BT}}(r;\cdot,\cdot)$ at
$(D_X,D_Y)$ with respect to the entire
nonnegative distortion domain,
the subgradient inequality gives
\begin{align}
    &F_{\mathrm{BT}}\big(
        r;D_X+d_{X,+}\kappa_X\zeta,D_Y
    \big)
    \notag\\
    &\quad\geq
    F_{\mathrm{BT}}(r;D_X,D_Y)
    -\lambda d_{X,+}\kappa_X\zeta.
\end{align}
Combining this inequality with
\eqref{eq:resampling-BT-cost}, we obtain
\begin{equation}
    \lambda d_{X,+}\kappa_X\zeta
    \geq
    r\left[
        \kappa_X\zeta\log\frac{1}{\zeta}
        -\omega_X(D_X)
    \right].
\end{equation}
Since $r>0$, $\kappa_X>0$, and
$\zeta\in(0,1)$,
\begin{equation}
    \frac{\lambda}{r}
    \geq
    \frac{1}{d_{X,+}}
    \left[
        \log\frac{1}{\zeta}
        -
        \frac{\omega_X(D_X)}
        {\kappa_X\zeta}
    \right].
    \label{eq:resampling-multiplier-bound}
\end{equation}
Whenever $0<\omega_X(D_X)<\kappa_X$,
the choice
\[
    \zeta=
    \frac{\omega_X(D_X)}{\kappa_X}
    \in(0,1)
\]
is admissible. Substituting this choice
into \eqref{eq:resampling-multiplier-bound}
gives
\begin{equation}
    \frac{\lambda}{r}
    \geq
    \frac{1}{d_{X,+}}
    \left[
        \log\frac{\kappa_X}{\omega_X(D_X)}
        -1
    \right].
\end{equation}

Finally, $\omega_X(D_X)\to0$ as
$D_X\downarrow0$, whereas $\kappa_X>0$
and $d_{X,+}>0$ are fixed.
Given any $K>0$, choose $D_0>0$
sufficiently small that
\begin{equation}
    \omega_X(D_0)
    \leq
    \kappa_X\exp\{-1-Kd_{X,+}\}.
\end{equation}
Since $\omega_X(\cdot)$ is non-decreasing,
for every $D_X\in(0,D_0)$ we have
\begin{equation}
    \log\frac{\kappa_X}{\omega_X(D_X)}
    -1
    \geq Kd_{X,+}.
\end{equation}
Consequently,
\[
    \frac{\lambda}{r}\geq K
\]
for every $D_X\in(0,D_0)$, every $D_Y>0$,
every $r\in(0,1]$, and every corresponding
subgradient.
The threshold $D_0$ depends only on
$K$ and the fixed source and
$X$-distortion data.
This completes the proof.

\section*{Acknowledgment}
This work was supported in part by a grant of access to OpenAI models through the ChatGPT for Academic Researchers program. GPT-6 Astra was used to assist with the subgradient analysis underlying the uniform distortion threshold in Theorem~\ref{thm:main}, including the treatment of diminishing rate weights, and with manuscript editing. The authors take full responsibility for the problem formulation, the overall proof strategy, and the correctness of all results.

\color{black}

\bibliographystyle{IEEEtran}
\bibliography{IEEEabrv,ref}

\end{document}